%% file: main.tex
\documentclass[11pt,letterpaper]{article}
\input{macros}
\hypersetup{pdftitle={The One and the Many: Polynomial-Time Shadow Tomography},pdfauthor={Dantong Li},
  pdfsubject={Shadow tomography, gentle measurement and gradient estimation},
  pdfkeywords={quantum algorithms, shadow tomography, uncertainty relations, online learning},
  pdfdisplaydoctitle=true,
  bookmarksopen=true,bookmarksopenlevel=1,bookmarksnumbered=true}
\title{\bfseries The One and the Many:\\
Polynomial-Time Shadow Tomography}
\author{Dantong Li\\[2pt]
  \normalsize Department of Computer Science, Yale University}
\date{\normalsize December 2026}

\makeatletter
\patchcmd{\@maketitle}{\vskip 2em}{\vskip .25em}{}{}
\makeatother
\begin{document}
\maketitle
\vspace{-1.25em}
\pdfbookmark[1]{Abstract}{abstract}
\begin{abstract}
\normalsize\hyphenpenalty=10000\exhyphenpenalty=10000\relax
\noindent
Shadow tomography asks us to estimate the means of $M$ given
observables on an unknown $n$-qubit state. Our polynomial-time
algorithms estimate all $M$ observable means to additive error $\varepsilon$
with probability at least $2/3$. For arbitrary Pauli lists we use $O(\varepsilon^{-4}\log^2 M)$
samples, at most two copies at a time, and $2n$ qubits including
workspace. For general observables given by circuits we improve the
polynomial-time sample bound from $O(\varepsilon^{-2}\sqrt M)$ to
$O(\varepsilon^{-2}\log^5 M)$ in batches of $O(\varepsilon^{-2}\log^4 M)$.
At fixed accuracy and polylogarithmic sample complexity, our worst-case
batch sizes are optimal for Paulis and optimal up to logarithmic factors
in general. Both algorithms exploit the uncertainty principle.
The incompatibility that obstructs simultaneous measurement also
constrains how the observable means can move. Our measurement is \emph{gentle in one direction}.
As we weakly measure the list, we protect the expectation of a single
squared loss chosen by online learning from earlier readings. This limits the average squared drift across the list.
To catch individual errors the average can still hide, we use Bell comparisons
for Paulis and threshold tests for general observables. We apply both
algorithms to gradient estimation in ADAPT-VQE.
\end{abstract}

\begin{quote}
\pdfbookmark[1]{AI disclosure}{disclosure}
\phantomsection\label{sec:disclosure}
\small\hyphenpenalty=10000\exhyphenpenalty=10000\relax
\noindent\textbf{AI disclosure.} Building on several months of existing
progress by the author, Gemini~4~Neon contributed numerous technical
lemmas, which GPT-6.3~Astra quickly pieced together to complete the
proof for Pauli observables. The author then distilled the core
technical breakthrough into reusable insights, particularly the
interpretation of uncertainty as a computational resource, which
subsequently enabled the extension to general observables. For gradient
estimation, the main theorems apply directly, and AI helped fill in the
details of the comparison with prior state-of-the-art results. The
author designed the paper's narrative and logical structure, used AI to
draft the text, and used a custom AI revision skill to polish the
presentation. While the author is satisfied with the abstract and
introduction, readers may find it helpful to consult an AI assistant
when working through the remainder of this version. The results have been verified in Lean~4, with proofs at
{\urlstyle{same}\mbox{\url{https://github.com/dtlics/shadow-tomography}}}.
\end{quote}

% A short, linked table of contents on the first page.
\newcommand{\guide}[3]{\noindent\hyperref[#1]{%
  \makebox[2.25em][l]{#2}#3\enspace\dotfill\enspace\pageref*{#1}}\par}
\begin{center}
\begin{minipage}{\dimexpr\linewidth-2\leftmargini\relax}
\begin{minipage}[t]{.465\linewidth}
\textbf{Contents}\par\smallskip
\guide{sec:intro}{1}{Introduction and results}
\guide{sec:pauli-result}{1.1}{Pauli observables}
\guide{sec:general-result}{1.2}{General observables}
\guide{sec:overview}{2}{Learning what to protect}
\guide{sec:simultaneous}{3}{Simultaneous accuracy}
\guide{sec:applications}{4}{Gradient estimation}
\guide{sec:discussion}{5}{Discussion}
\noindent\hyperref[sec:references]{References\enspace\dotfill\enspace\pageref*{sec:references}}\par
\end{minipage}\hfill
\begin{minipage}[t]{.465\linewidth}
\textbf{Appendices}\par\smallskip
\guide{sec:feedback}{A--B}{Weak measurements}
\guide{sec:estimator}{C--D}{Fresh inputs and feedback}
\guide{sec:pauli-core}{E--G}{Pauli signs and space}
\guide{sec:general-st}{H}{General observables}
\guide{app:causal-lb}{I}{Samples and batch size}
\guide{app:gradients}{J}{Circuit gradients}
\guide{app:pool}{K}{The excitation pool}
\guide{app:extensions}{L}{Coherent access}
\end{minipage}
\end{minipage}
\end{center}
\clearpage

\input{sec_intro}
\input{sec_overview}
\input{sec_reductions}
\input{sec_applications}
\input{sec_discussion}

\clearpage
\appendix
\phantomsection\hypertarget{proofsindex}{}
\pagestyle{proofs}\thispagestyle{plain}

\input{app_measurement}
\input{app_keep}
\input{sec_estimator}
\input{sec_information}
\input{sec_pauli_core}

\input{sec_pauli_sharp}
\input{app_pauli_gates}
\input{sec_general_st}
\input{app_causal_lb}

\input{app_gradients}

\input{app_pool}

\input{app_extensions}

\clearpage
\pagestyle{plain}
{\raggedright\interlinepenalty=10000
\pdfbookmark[1]{References}{references}
\phantomsection\label[section]{sec:references}
\bibliographystyle{unsrt}
\bibliography{refs}
}

\end{document}

%% file: macros.tex
\usepackage{amsmath,amsthm}
\usepackage{stix2}
\usepackage[factor=620]{microtype}
\usepackage[margin=1in]{geometry}
\allowdisplaybreaks[2]
\AtBeginDocument{\setlength{\abovedisplayskip}{8pt plus 2pt minus 3pt}
\setlength{\belowdisplayskip}{8pt plus 2pt minus 3pt}
\setlength{\abovedisplayshortskip}{2pt plus 2pt}
\setlength{\belowdisplayshortskip}{5pt plus 2pt minus 2pt}}
\usepackage{booktabs,array}
\usepackage{needspace,etoolbox}

\usepackage{enumitem}
\setlist{leftmargin=2em,itemsep=2pt,topsep=3pt}
\usepackage{graphicx}
\usepackage{caption}
\usepackage[colorlinks=true,allcolors=blue]{hyperref}
\usepackage[capitalize,nameinlink,noabbrev]{cleveref}

\newtheoremstyle{result}{5pt plus 2pt minus 1pt}{5pt plus 2pt minus 1pt}%
  {\itshape}{}{\bfseries}{.}{.5em}{}
\theoremstyle{result}
\newtheorem{mainthm}{Theorem}
\crefname{mainthm}{Theorem}{Theorems}
\Crefname{mainthm}{Theorem}{Theorems}
\newcommand{\mainmark}[1]{%
  \addcontentsline{toc}{subsubsection}{Theorem \themainthm\space\textendash\space #1}}
\newtheorem{theorem}{Theorem}[section]
\newtheorem{lemma}[theorem]{Lemma}
\newtheorem{proposition}[theorem]{Proposition}
\newtheorem{corollary}[theorem]{Corollary}

\theoremstyle{definition}
\newtheorem{definition}[theorem]{Definition}

\newcommand{\allowstatementspace}[1]{%
  \BeforeBeginEnvironment{#1}{\Needspace{2\baselineskip}}}
\forcsvlist{\allowstatementspace}{mainthm,theorem,lemma,proposition,corollary,definition}

\newenvironment{protocolbox}[1]{%
  \par\medskip\noindent\begin{minipage}{\linewidth}
  \hrule height .75pt\relax\vspace{5pt}
  {\normalfont\bfseries #1\par}\smallskip
  \setlength{\parindent}{1.4em}\noindent\ignorespaces
}{%
  \par\vspace{5pt}\hrule height .4pt\relax
  \end{minipage}\par\medskip}

\newcommand{\poly}{\operatorname{poly}}
\newcommand{\polylog}{\operatorname{polylog}}

\newcommand{\R}{\mathbb{R}}
\newcommand{\Tr}{\operatorname{Tr}}
\newcommand{\bra}[1]{\langle #1 \rvert}
\newcommand{\ket}[1]{\lvert #1 \rangle}

\newcommand{\proj}[1]{\lvert #1 \rangle\langle #1 \rvert}
\newcommand{\opnorm}[1]{\lVert#1\rVert_{\infty}}
\newcommand{\trnorm}[1]{\lVert#1\rVert_{1}}

\newcommand{\E}{\mathbb{E}}
\newcommand{\Var}{\operatorname{Var}}
\newcommand{\calF}{\mathcal{F}}

\newcommand{\Ot}{\widetilde{O}}

\newcommand{\Bcal}{B^{\mathrm{cal}}}
\newcommand{\Yout}{Y^{\mathrm{out}}}

\newcommand{\lamH}{\lambda_H}
\newcommand{\DelH}{\Delta_H}

\newcommand{\colhead}{\bfseries}
\newcommand{\resultrow}{\bfseries}
\newenvironment{comparison}{\par\medskip\noindent\begin{minipage}{\linewidth}\centering\setlength{\tabcolsep}{4pt}}{\end{minipage}\par\medskip}
\makeatletter
\newcommand{\tablehere}{\captionsetup{type=table}}
\newcommand{\figurehere}{\captionsetup{type=figure}}

\renewcommand\section{\carryproofmark\@startsection{section}{1}{\z@}%
  {-2.7ex \@plus -.6ex \@minus -.3ex}{1.35ex \@plus .15ex}%
  {\normalfont\Large\bfseries}}
\renewcommand\subsection{\carryproofmark\@startsection{subsection}{2}{\z@}%
  {-2.05ex \@plus -.4ex \@minus -.25ex}{.84ex \@plus .16ex}%
  {\normalfont\large\bfseries}}
\renewcommand\paragraph{\@startsection{paragraph}{4}{\z@}%
  {1.5ex \@plus .35ex \@minus .2ex}{-.65em}%
  {\normalfont\bfseries}}

\let\carryproofmark\@empty
\def\proofheading#1{%
  \gdef\carryproofmark{\par\begingroup
    \skip@=\lastskip
    \ifdim\skip@=\z@\else\vskip-\skip@\fi
    \ifdim\pagetotal>\z@\markright{#1}\fi
    \ifdim\skip@=\z@\else\nobreak\vskip\skip@\fi
  \endgroup}%
  \markright{#1}}
\def\ps@proofs{%
  \let\@mkboth\markboth
  \def\sectionmark##1{\proofheading{\thesection\quad ##1}}%
  \def\subsectionmark##1{\proofheading{\thesubsection\quad ##1}}%
  \def\@oddhead{\normalfont\footnotesize\itshape%
    \rightmark\hfil\hyperlink{Doc-Start}{The One and the Many}}%
  \let\@evenhead\@oddhead
  \def\@oddfoot{\normalfont\hfil\thepage\hfil}%
  \let\@evenfoot\@oddfoot}
\makeatother

\newcommand{\resultmark}[3][subsubsection]{%
  \addcontentsline{toc}{#1}{#2 \thetheorem\space\textendash\space #3}}

%% file: sec_intro.tex
\begingroup
\hyphenpenalty=2400
\section{Introduction}\label{sec:intro}

Estimating one expectation value typically takes many runs of a quantum
circuit. If we want thousands of such estimates, how many runs can we
share? Reconstructing the whole output state would answer every question,
but an arbitrary $n$-qubit state takes $4^n-1$ real parameters to describe.
In 2007 Aaronson~\cite{Aar07} showed how much we can learn without doing
so. For any list of observables with outcomes in $[-1,1]$, $O(n)$ samples
suffice to predict all but a small fraction of the observable means at fixed accuracy
and confidence. Fitting a state can still take exponential time, and we might miss the only large signal.

\paragraph{Shadow tomography.}
Commuting observables share an eigenbasis, so measuring in that basis
samples them all at once~\cite{Crawford21}. The difficulty is that for
incompatible observables, measuring one can disturb the others.
Shadow tomography~\cite{Aar18} asks us to estimate \emph{every} observable mean
even in this case. We are given independent copies of an unknown
$n$-qubit state $\rho$ and a list of $M\ge2$ Hermitian observables
$O_i$ of norm at most one. For $0<\varepsilon<1$ and $0<\delta<1/2$,
we seek estimates $\widehat\mu_i$ satisfying
\[
 \Pr\!\left[\max_{i\le M}|\widehat\mu_i-\mu_i|\le\varepsilon\right]\ge1-\delta ,
 \qquad \mu_i=\Tr(\rho O_i).
\]

A decade after his first result, Aaronson~\cite{Aar18} proved that
$\Ot(n\log^4 M)$ samples suffice for this simultaneous guarantee at fixed
accuracy and confidence. His algorithm measures many copies jointly
and can take exponential time to update a hypothesis state.
Classical shadows~\cite{HKP20} simplify both steps. They measure one
copy at a time and reuse the classical record. For low-weight Pauli strings
or low-rank observables, $O(\log M)$ samples suffice when the weight or
rank is constant. Can we achieve low sample complexity with efficient
quantum circuits and efficient classical processing for \emph{every} list?

To see what stands in the way, count total samples $N$ and
the \emph{batch size} $B$, the largest number of copies measured jointly.
A probe can link successive copies into one batch. Only classical data
pass between batches. Our algorithms cap both costs on every run.
Unless stated otherwise, sample lower bounds hold even in worst-case
expectation. We average over runs before taking the worst input.
For some Pauli lists, $B=1$ costs $\Omega(M)$ samples. Allowing $B=2$
brings this down to $O(\log M)$, but recovering signs can take
exponential time~\cite{CCHL22,CGY24,KGKB24}. For general lists no
polynomial-time algorithm was known to use $\polylog M$ samples even
with unrestricted batch size. We do so with $B=2$ for Paulis and
\mbox{$B=\polylog M$} for general observables. At this sample cost
some general lists require $B=\Omega(\log M)$.

\paragraph{Gentle measurement and the uncertainty principle.}
A gentle measurement extracts information while barely disturbing the state.
For example, we can read a single, nearly certain bit computed from a whole
batch~\cite{Aar18,AR19}. For shadow tomography it suffices to preserve the
observable means we seek~\cite{Sin25}. In this spirit we use a measurement that is
\emph{gentle in one direction}. We weakly measure the whole list in one
pulse while keeping the time average of one chosen expectation close to
its initial value.

How can protecting one expectation help with the others? Take $X$ and $Z$.
Anticommutation forces their means $x=\langle X\rangle$ and $z=\langle Z\rangle$
to satisfy $x^2+z^2\le1$~\cite{WW08}.
Since $\Var(X)=1-x^2$ and $\Var(Z)=1-z^2$, the disk is exactly the additive uncertainty relation
$\Var(X)+\Var(Z)\ge1$. The line $x+z=\sqrt2$ touches the disk at one
point. There, protecting $X+Z$ fixes both $x$ and $z$. At $x-z=\sqrt2$
we would protect $X-Z$ instead. The very incompatibility that obstructs
simultaneous measurement lets us protect many observable means by protecting one.

But the right choice depends on the very expectations we seek. We break this
circularity through \emph{online learning}. A reading can tell us what
to protect long before it is accurate enough to report. We predict
the observable means from past readings and protect one squared loss.
Its expectation sums each observable's variance and squared prediction
error. At fixed loss, uncertainty bounds variance from below and hence
prediction error from above. Feedback then limits the average squared
drift from the input values. Yet a small average can still hide a large
error in one observable mean.

\newpage
\subsection{Two copies at a time for arbitrary Pauli lists}\label{sec:pauli-result}

A Pauli string has one factor $I,X,Y$ or $Z$ per qubit. Its weight counts
the nonidentity factors. For low-weight strings, classical shadows need
only one copy at a time~\cite{HKP20}.
For arbitrary lists even adaptive single-copy measurements can cost
$\Omega(M)$ samples at fixed accuracy and confidence~\cite{CCHL22,CGY24,KGKB24}.
With pairs, King et al.~\cite{KGKB24} learn all $4^n$ Pauli means from
$O(n\log n)$ samples in time polynomial in $4^n$. We want $\polylog M$
samples for any list length $M$, which may be far smaller than $4^n$.
Take $M=n^2$. The full-list bound still gives $O(n\log n)$ samples.
Here we also want time polynomial in $n$, which would be too little
even to write down a density matrix. Can we achieve \emph{triple efficiency}~\cite{KGKB24}
for every list, with $\poly(\log M,1/\varepsilon)$ samples, polynomial
time and constant batch size?

\begin{mainthm}[Triply efficient shadow tomography for arbitrary Pauli lists]\label{thm:main-pauli}
\mainmark{Triply efficient Pauli tomography}
Given any list of $M$ Pauli strings on $n$ qubits, shadow tomography
takes time $\poly(n,M,1/\varepsilon,\log(1/\delta))$ and
\[
 O\!\left(\frac{\log M\log(M/\delta)}{\varepsilon^4}\right)
 \quad\text{total samples}.
\]
Each measurement uses at most two fresh copies and $2n$ qubits including workspace.
\end{mainthm}

\begin{comparison}\tablehere
\begin{tabular*}{\linewidth}{@{\extracolsep{\fill}}llcl@{}}
\toprule
\colhead Method & \colhead Total samples $N$ & \colhead Batch size $B$ & \colhead Implementation\\
\midrule
Local shadows~\cite{HKP20} & $O(3^w\varepsilon^{-2}\log M)$ & $1$ & Polynomial per copy\\
Gentle tests~\cite{HKP21} & $O(\varepsilon^{-4}\log M)$ & $O(\varepsilon^{-2}\log M)$ & Polynomial\\
State search~\cite{CGY24,KGKB24} & $O(\varepsilon^{-4}\log M)$ & $2$ & $4^n$ entries per state\\
Coloring~\cite{KGKB24} & $(2n+1)^{O(1/\varepsilon^2)}\log M$ & $2$ & Polynomial for fixed $\varepsilon$\\
\midrule
\resultrow This work & \resultrow $O(\varepsilon^{-4}\log^2 M)$ & \resultrow $2$ &
\resultrow Polynomial\\
\bottomrule
\end{tabular*}
\caption{Pauli lists of maximum weight $w$ at constant confidence. For the full list,
our proof of \cref{thm:main-pauli} in \cref{subsec:pauli-proof}
recovers $O(\varepsilon^{-4}n\log(2n))$ samples.}
\label{tab:sota-pauli}
\end{comparison}

Why do pairs help? Two Pauli strings commute or anticommute.
Swapping $P_i\otimes P_i$ past $P_j\otimes P_j$ gives the same sign twice,
so all the tensor squares commute. A Bell measurement on a pair thus
samples every squared Pauli mean at once~\cite{HKP21}. We lose the signs.
To recover them we can search for a reference state with known, large
Pauli means wherever the input signals are large~\cite{CGY24,KGKB24}.
The search can involve $4^n$ entries per state. Graph coloring instead
groups strings into commuting sets~\cite{KGKB24}. Can we sample such sets so that each
$P_i$ with $|\langle P_i\rangle|\ge\tau$ appears with probability
$\Omega(\tau^2)$? Stempin et~al.~\cite{SLH26} recently disproved this conjecture
by amplifying a set of seven strings with graph products.

We prepare a reference state \emph{without knowing its Pauli means}.
Write $b_i$ for the input mean of $P_i$ and $m_i$ for its time average
during a pulse. We get a noisy signed reading of $m_i$. Protecting one
squared loss limits average squared drift over the large signals found
by Bell sampling. Which signals survived? Repeat the pulse on a fresh
copy, stop at a uniformly random time and discard the probes. Forgetting
the time leaves the time-averaged state $\sigma$, with $\Tr(\sigma P_i)=m_i$.
A Bell comparison with an untouched copy estimates $b_i m_i$. For $b_i\ne0$, dividing
by $b_i^2$ gives the fraction $m_i/b_i$ that survived. We divide the
signed reading by this fraction, even if it is negative. If too little
survives, we retry that string. The drift bound limits how many strings
can lose their signal at once (\cref{subsec:common-pauli}).

As an aside, what do we gain if we allow adaptive measurements?
We give a list of $n^2$ strings for which adaptive pairs take
$\Theta(\log n)$ samples at constant accuracy and confidence. Measuring
singly or fixing all one- and two-copy measurements in advance takes
$\Omega(n)$. For \mbox{$M\ge\varepsilon^{-2}$}, $\varepsilon\le1/4$ and unrestricted $n$,
even adaptive pairs can require $\Omega(\varepsilon^{-4}\log(M/\delta))$
samples with all Pauli magnitudes given. Thus \cref{thm:main-pauli} is
worst-case optimal up to one logarithmic factor (\cref{subsec:pauli-lower}).

\newpage
\subsection{Polynomial time for general observables}\label{sec:general-result}

Do pairs still suffice? Even commuting Paulis can require
$\Theta(\varepsilon^{-2}\log M)$ total samples at error $\varepsilon\le1/4$
and success probability $2/3$, but we can measure them singly.
The Weyl construction of N\"oller et al.~\cite{NTGK25} gives a different
answer for general lists. We show that on these lists $\polylog M$
samples at constant error and the same confidence force $B=\Omega(\log M)$ (\cref{subsec:weyl}). Minimax arguments approach
both limits without giving efficient circuits~\cite{JHL26,GPSTW26}.
In the polynomial-time regime, Sinha~\cite{Sin25} uses $O(\varepsilon^{-2}\sqrt M\log M)$
samples. Chen et al.~\cite{COPW26} remove the logarithm even for online
observable queries that depend on earlier answers. We focus on the case
where we know the list in advance. Even then, writing out one observable
can take $4^n$ entries, so we specify it by a circuit. We use a block encoding~\cite{GSLW19,vAG19}
$O_i=\bra{0^{a_i}}U_i\ket{0^{a_i}}$ with at most $S$ ancillas and
$S$ one- or two-qubit gates, including their phases.

\begin{mainthm}[Polynomial-time shadow tomography]\label{thm:main-general}
\mainmark{Polynomial-time shadow tomography}
Given these efficiently specified circuits, shadow tomography takes time
$\poly(n,M,S,1/\varepsilon,\log(1/\delta))$. Retaining a batch for successive readings uses
\[
 O\!\left(\frac{\log^4 M\log(M/\delta)}{\varepsilon^2}\right)
 \quad\text{total samples in batches of size } O(\varepsilon^{-2}\log^4 M).
\]
Alternatively, using a fresh batch per reading takes
$O(\varepsilon^{-2}\log^5 M\log(M/\delta))$ total samples in batches of
size $O(\varepsilon^{-2}\log^2 M)$ and uses $O(S+n\varepsilon^{-2}\log^2 M)$ live qubits.
\end{mainthm}

\begin{comparison}\tablehere
\begin{tabular*}{\linewidth}{@{\extracolsep{\fill}}llccl@{}}
\toprule
\colhead Method & \colhead Total samples $N$ & \colhead Batch size $B$ &
\colhead List & \colhead Implementation\\
\midrule
Weak rotations~\cite{Sin25} & $O(\varepsilon^{-2}\sqrt M\log M)$ & $N$ & Fixed & Polynomial circuit\\
Noisy averages~\cite{COPW26} & $O(\varepsilon^{-2}\sqrt M)$ & $N$ & Online & Polynomial if fixed\\
Online updates~\cite{COPW26} & $\Ot(\varepsilon^{-3}\sqrt n\log M)$ & $N$ & Online & Gibbs state, $4^n$ entries\\
Minimax~\cite{JHL26,GPSTW26} & $O(\varepsilon^{-2}\log^2 M)$ &
$O(\varepsilon^{-2}\log M)$ & Fixed & Existence proof\\
\midrule
\resultrow Fresh batches & \resultrow $O(\varepsilon^{-2}\log^6 M)$ &
\resultrow $O(\varepsilon^{-2}\log^2 M)$ & \resultrow Fixed & \resultrow Polynomial circuit\\
\resultrow Retained batch & \resultrow $O(\varepsilon^{-2}\log^5 M)$ &
\resultrow $O(\varepsilon^{-2}\log^4 M)$ & \resultrow Fixed & \resultrow Polynomial circuit\\
\bottomrule
\end{tabular*}
\caption{General observables at constant confidence. For noisy averages on fixed lists see
\cref{app:subsec-classical}. The minimax batch bound is from~\cite{JHL26}.
Here $\Ot$ hides logarithms in $n$ and $1/\varepsilon$.}
\label{tab:sota-general}
\end{comparison}

Without Bell comparisons, how can we catch one large error?
We choose between two overlapping intervals for each observable mean~\cite{JHL26}.
An alarm warns us if our choice might exclude the true value.
The overlap lets us move the cutoff to silence harmless alarms while
keeping mistakes detectable. Each alarm is a bit, so its variance is at
most its probability. As alarms grow rare, the error bound shrinks until
even one mistake would keep the expected alarm count too high
(\cref{subsec:qsvt-single-pass}, \hyperref[proof:main-general]{Appendix~\ref*{sec:general-st}}).

\paragraph{Gradient estimation in ADAPT-VQE.}
For a parametrized quantum circuit, estimating the gradient at given
angles leads to a fixed list of observables~\cite{Abbas23,Li25FHT}.
ADAPT-VQE compares derivatives, appends one gate and reoptimizes all
angles~\cite{Grimsley19,LLY21}. If we can measure copies in pairs,
\cref{thm:main-pauli} uses $\polylog M$ samples for $M$ Pauli
directions at fixed confidence and small normalized error
(\cref{sec:applications}). For fermionic singles and doubles,
earlier methods already give logarithmic scaling. For even objectives
of at most two-body order we improve the accuracy dependence and show
that choosing one gate on single copies can cost more than estimating
all derivatives with two-copy measurements. During reoptimization, later gates can turn
Paulis into general observables. For one gradient at $p$ fixed angles,
one per excitation, \cref{thm:main-general} improves the $O(\sqrt p)$
sample bound~\cite{COPW26} to $O(\log^5(2p))$.
\par\endgroup

%% file: sec_overview.tex
\Needspace{6\baselineskip}
\section{Learning what to protect}\label{sec:overview}

Return to $X$ and $Z$ on a single qubit. Measuring $X$ sharply erases
the $Z$ mean if we forget the outcome. What if we measure both weakly?
Attach two probe qubits, one for each observable, and prepare each in
$\ket+=(\ket0+\ket1)/\sqrt2$. Let both interact with the data, then read
$Y$ on each probe. We obtain two signs in one shot. To use them, we need
to know how much of the original signal survives the interaction.

\subsection{What the probes sense}\label{subsec:probe}

For $M$ observables of norm at most one, we want their input
expectations $b_i=\Tr(\omega O_i)$. The input $\omega$ may itself be a block of copies.
Give each observable a probe and run a pulse of unit duration under
$H_0=(u/2)\sum_i Z_i\otimes O_i$. Here $u$ controls the coupling strength.
Turning it up need not help. For pairwise anticommuting Paulis $P_i$,
$H_0^2=Mu^2I/4$, so expanding $e^{-\mathrm iH_0}$ gives
$\E Y_i=b_i\sin(u\sqrt M)/\sqrt M$. Even for $b_i=1$ the signal never
exceeds $1/\sqrt M$, the joint measurement limit~\cite{KHF14}.

Earlier readings give us another option. We can use them to choose
a Hermitian \emph{field} $F$ that steers the data during the next pulse.
Holding $F$ fixed for $0\le t\le1$, we have
\begin{equation}\label{eq:core-H}
 H=I\otimes F+\frac u2\sum_i Z_i\otimes O_i,
 \qquad \frac{d}{dt}Y_i(t)=\mathrm i[H,Y_i(t)]=uX_i(t)O_i(t).
\end{equation}
Here $X_i,Y_i,Z_i$ act on probe $i$ and $A(t)=e^{\mathrm itH}Ae^{-\mathrm itH}$.
Initially $\langle Y_i\rangle=0$ and $X_i=+1$ with certainty.
If $X_i$ stayed at $+1$, integrating would give
$\E Y_i/u=\int_0^1\langle O_i(t)\rangle\,dt$.
So a probe read at the end senses the entire trajectory.

Let $\omega_t$ be the data state after tracing out the probes.
The time-averaged state $\sigma=\int_0^1\omega_t\,dt$ can differ from
both the input $\omega$ and the endpoint $\omega_1$ (\cref{fig:half-turn}).
By linearity, $m_i=\Tr(\sigma O_i)$ is the time average of $\langle O_i\rangle$.
The probe reading $Y_i/u$ has expectation $h_i$. Its sample average
$y_i$ over independent shots at fixed settings satisfies
\[
 y_i-b_i=\underbrace{y_i-h_i}_{\text{sampling noise}}
       +\underbrace{h_i-m_i}_{\text{readout bias}}
       +\underbrace{m_i-b_i}_{\text{drift}} .
\]
More shots reduce sampling noise. A smaller $u$ reduces bias but
amplifies the noise in $Y_i/u$. The field lets us control drift.
Although we read only the probes, \cref{lem:conservation} gives
\begin{equation}\label{eq:one-direction}
 |h_i-m_i|\le\tfrac{u^2}4\Tr(\sigma O_i^2),\qquad
 |\Tr((\sigma-\omega)F)|\le\tfrac{u^2}4\sum_i\Var_\sigma(O_i).
\end{equation}

\begin{comparison}\figurehere
\includegraphics[width=.38\linewidth]{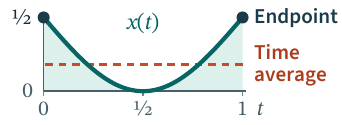}
\caption{A half-turn about $X+Z$. Start at $(x,\langle Y\rangle,z)=(1/2,1/\sqrt2,1/2)$
and set $F=\pi(X+Z)/(2\sqrt2)$. At $u=0$ we have $x+z=1$ and
$x(t)=\tfrac12-\tfrac12\sin(\pi t)$. The $X$ mean returns to $1/2$ but
averages $1/2-1/\pi\approx0.182$. For $u>0$ the coupling has norm $u/\sqrt2$,
changing $x(t)$ by at most $\sqrt2\,tu$ and the average by at most $u/\sqrt2$.}
\label{fig:half-turn}
\end{comparison}

Why are both errors quadratic in $u$? Only the coupling to $O_i$
can flip probe $i$ out of $\ket+$, with amplitude $O(u)$.
In the integrand for $h_i$, replacing $X_i$ by $I$ costs at most twice
the flip probability. For the second bound, $H$ commutes with its own
evolution and the coupling has zero initial expectation. Thus the change in
$\langle F\rangle$ equals $-(u/2)\sum_i\langle Z_i O_i\rangle_t$.
Each correlation is $O(u)$ since $Z_i$ exchanges the two $X_i$ states.
Subtracting $m_iI$ from $O_i$ only adds a commuting probe rotation.
It leaves the data unchanged and turns the integrated second moments
in the field bound into variances.

\Needspace{6\baselineskip}
\subsection{Protecting many expectations with one observable}\label{sec:uniform-overview}

Which direction should the field protect? Return to the pairwise
anticommuting Paulis that suppressed the signal. For them, $(\sum_i c_iP_i)^2=\|c\|^2I$ for every real $c$.
Hence $c\cdot m\le\|c\|$ for all $c$, so $\|m\|^2\le1$~\cite{WW08}.
This uncertainty relation holds for \emph{any} state. Expanding the squared drift gives
\begin{equation}\label{eq:disk-drift}
 \|m-b\|^2\le 1-\|b\|^2+
   2\underbrace{b\cdot(b-m)}_{\text{drop in the mean of }\sum_i b_iP_i}.
\end{equation}
Near the boundary this singles out a direction to protect.
For $X,Z$ at $b=(1,1)/\sqrt2$, a drop of $\xi$ in the mean of
$X+Z$ allows squared drift at most $\sqrt2\,\xi$.
Away from the tangent, preserving $X+Z$ still lets us move along
a chord (\cref{fig:geometry}).

\input{fig_geometry}

The direction in~\eqref{eq:disk-drift} uses the very Pauli means $b_i$
we seek. Suppose we predict them by $c_i$. For Paulis, protecting
$\sum_i c_iP_i$ then looks promising. What plays its role for a
general list? We would like to protect $\|m-c\|^2$, but this is
nonlinear in the state. Even $\langle Z\rangle^2$ is one on either
eigenstate and zero on their equal mixture. Instead we score an
\emph{outcome} $a$ of $O_i$ by $(a-c_i)^2$. The expected score is
linear in the state, so all the predictions contribute to one observable,
$Q(c)=\sum_i(O_i-c_i I)^2$, \emph{all for one}.

For Paulis this gives $(M+\|c\|^2)I-2\sum_i c_iP_i$, just the
direction we wanted up to shift and scale. For example, predicting
$1/2$ for both $X,Z$ gives $Q(c)=\tfrac52 I-X-Z$. We set
$F=-4u^2Q(c)$ before the pulse, keeping $c$ fixed throughout.
Write $V_\tau=\sum_i\Var_\tau(O_i)$. To see what we have protected,
evaluate $Q(c)$ on the input and on the time-averaged state of this pulse,
\begin{equation}\label{eq:loss}
 \begin{aligned}
 \text{input}\qquad &\ell_\omega(c)=\Tr(\omega Q(c))&&=V_\omega+\|b-c\|^2,\\
 \text{time-averaged state}\qquad &\ell_\sigma(c)=\Tr(\sigma Q(c))&&=V_\sigma+\|m-c\|^2.
 \end{aligned}
\end{equation}
We never measure either loss. Each variance is taken in the state
of its row and is independent of the prediction for that fixed state.
Changing $c$ changes the field and hence can change $\sigma$.
Subtract the rows and put $\Delta(c)=\ell_\sigma(c)-\ell_\omega(c)$.
The factor $4u^2$ was chosen so that~\eqref{eq:one-direction} gives
\begin{equation}\label{eq:movement}
 \|m-c\|^2-\|b-c\|^2=V_\omega-V_\sigma+\Delta(c),\qquad
 |\Delta(c)|\le V_\sigma/16 .
\end{equation}
If $c=b$ and protection were exact, squared drift would equal
the drop in variance. Any lower bound $v$ on total variance would
then limit drift to $V_\omega-v$. For pairwise anticommuting Paulis,
$v=M-1$. At the tangent there is no variance to spare. In the interior
there is, and on a general list we may know only $v=0$. Worse, when
$c\ne b$ we have controlled distance to our prediction. We still need
to control distance to the input.

\Needspace{6\baselineskip}
\subsection{Why the next prediction should correct the past}\label{subsec:accumulate}

Suppose we know $b$, see the observable means $r_j$ after each move
and can require each move to preserve one chosen loss exactly.
We remove these assumptions in \cref{subsec:readout-guarantee}.

Start at $b=(1/2,1/2)$ and predict $c=b$ to protect $X+Z$.
Stop halfway through the rotation in \cref{fig:half-turn} at
$r_1=(0,1)$ (\cref{fig:geometry}). The variance sum drops from $3/2$
to $1$, paying for squared drift $1/2$. What should we predict next?
If we retain this qubit, the next move starts at $r_1$. Predicting
$r_1$ protects $Z$ and fixes the point we reached. A fresh qubit starts
back at $b$, so we want to discourage the same move. Subtract its drift
and predict $c=b-(r_1-b)=(1,0)$. This protects $X$, so repeating
the move would raise the loss by $2\|r_1-b\|^2=1$.

Why subtract the drift? On fresh inputs our target is the average
of the endpoint vectors. Its error after $T$ steps is $T^{-1}\sum_j d_j$,
where $d_j=r_j-b$. If the sum so far is $G=\sum_{k<j}d_k$, we want
to bound the increase in its squared norm. Choosing $c=b-G$ makes
this increase exactly the left side of~\eqref{eq:movement},
\[
 \|r_j-c\|^2-\|b-c\|^2
 =\|G+d_j\|^2-\|G\|^2\le V_\omega-v .
\]
As in Blackwell approachability~\cite{ABH11}, past errors set the
direction. On retained data, predicting $r_{j-1}$ with $r_0=b$
makes the variance drops telescope instead. Summing gives
\begin{equation}\label{eq:toy}
 \underbrace{\left\|\sum_{j=1}^T(r_j-b)\right\|^2}_{\text{fresh inputs}}
 \le T(V_\omega-v),\qquad
 \underbrace{\sum_{j=1}^T\|r_j-r_{j-1}\|^2}_{\text{retained input}}
 \le V_\omega-v .
\end{equation}
Divide by $T^2$ \emph{after} summing to get squared drift at most
$(V_\omega-v)/T$ for the fresh average. This does not require the predictions
to converge to $b$, or even to stay in the disk. A half-turn about $X$ on the next fresh qubit gives
$r_2=(1/2,-1/2)$ and hence $c_3=(1,1)$. Even this impossible prediction sets a valid field.

Averaging too early can fail. Dividing $G$ by $j-1$ before the
update weakens the cross term $2G\cdot d_j$. Keep $r_1=(0,1)$ but
take $r_2=b$. Subtracting average drift predicts $c_3=(3/4,1/4)$. A rotation about $3X+Z$ can reach
$r=(2/5,4/5)$ since $3x+z=2$ at both $b$ and $r$. Repeat this move.
Each later prediction is a convex combination of $(3/4,1/4)$ and
$2b-r=(3/5,1/5)$, still pointing along $3X+Z$. So the average tends to $r$ and misses $b$.

\subsection{Learning from readings too noisy to report}\label{subsec:readout-guarantee}

In a real experiment we know neither $b$ nor the endpoints. On fresh
inputs we can repeat a pulse at fixed settings. Each step $j$ then
gives noisy readings $y_j$ of the observable means $m_j$ on the
time-averaged state $\sigma_j$.
Here $j$ labels a step, $i$ an observable and $t$ time within one pulse.

We first need a substitute for $b$. Start with zero field and tiny
strength $u_0$. Then $|h_i-b_i|=O(Mu_0^2)$ even including drift
(\cref{lem:start-pulse}). The first reading $y_0$ has little bias but
can be very noisy. For feedback only, add an independent centered
offset to each probe sign before dividing by strength and averaging.
Double the strength to $u=2u_0$, predict $c_1=y_0$ and record $y_1$
under the field $-4u^2Q(c_1)$. Our next choice is
\[
 c_2=y_0-\lambda_{21}(y_1-y_0),\qquad F_2=-4u^2 Q(c_2).
\]
If one entry falls from $0.5$ to $0.2$, we raise its prediction
to $0.5+0.3\lambda_{21}$. We can push back against apparent drift
long before we know whether the drop was real.

There is a limit to how long we can rely on $y_0$. Substituting it
for $b$ in $b-G=jb-\sum_{0<k<j}r_k$ would multiply its noise by $j$.
We therefore group steps at one strength into a \emph{turn}. Within
a turn predict $c_j=a-\sum_{k<j}\lambda_{jk}(y_k-a)$, using only
earlier steps of that turn and fixed positive weights. Initially
$a=y_0$. At each doubling replace $a$ by a weighted average of the
previous turn's readings. A reading thus corrects its own turn and
helps set the next baseline. Its direct role ends there. The weights
make the drift bounds telescope across turns
(\cref{subsec:signed-lag}, \cref{fig:prediction}).

Why can we use such noisy predictions? Hold both states in~\eqref{eq:loss}
fixed and perturb $c$ by $e$. The $\|e\|^2$ terms cancel, leaving
just $-2e\cdot(m-b)$ in the change of loss difference. If later drift
were independent of earlier centered noise, this term would average
to zero. But earlier noise helps choose the next field.

To bound this correlation, the proof compares the noise to independent
fair signs. A probe sign of conditional mean $\mu$ must disagree with
any fair sign with probability at least $|\mu|/2$. This explains the
offset. Adding uniform noise in $[-1,1]$ lets us pair the sum with a
uniform variable on $[-2,2]$ at distance at most $2|\mu|$ before
rounding (\cref{fig:offset}). Write $\chi$ for the latter's fair sign.

If later drift reveals $\chi$, we should be able to guess it from the
time-averaged state the probes sensed. To prepare this state, \emph{replay} the
later pulse at its saved settings on a fresh input. Stop at a uniform
time, then discard the probes and forget the time. This gives exactly
$\sigma=\int_0^1\omega_t\,dt$. An observer who knows $b$ can measure
$O_i$ and turn outcome $x$ into a guess of mean $(x-b_i)/2$.
The success probability is $1/2+\E[\chi(m_i-b_i)]/4$.
Only the proof uses this observer. \Cref{sec:information} bounds how
much a replay can improve guesses across all signs. The $u^2$ in the field
compensates for the $1/u^2$ reading variance.

The algorithm uses replay, too. Average the last turn's readings
\emph{without} offsets, with weights $\pi_j$, to get $\widehat m$. To prepare the
corresponding state, choose step $j$ with probability $\pi_j$ and
replay its pulse. The mixture
$\bar\sigma=\sum_j\pi_j\sigma_j$ has observable means $\bar m=\sum_j\pi_jm_j$.
This is the reference state we will use for Bell comparisons.

For $0<\eta\le1$ take $s=\Theta(\eta^{-1}\log M)$, $\Theta(s^2)$
shots at step zero and $\Theta(\log M)$ turns of $s$ steps with
$\Theta(s)$ shots each. Even at the last strength $u^2\asymp1/s$,
one step can have constant error. Averaging with $\pi_j=O(1/s)$
reduces the sampling variance to $O(1/s)$. With one probe per observable
and $O(\eta^{-2}\log^3 M)$ fresh inputs used singly, \cref{thm:l2-engine}
gives
\[
 \E\|\bar m-b\|^2\le\eta\sum_i\Tr(\omega O_i^2)+M^{-2},\qquad
 \Pr\!\left[\max_i|\widehat m_i-\bar m_i|>\sqrt\eta/32\right]\le M^{-2}.
\]
We estimate \emph{every} observable mean on the mixture accurately. For the
original input we control only the sum of squared drifts.
This form suffices for both main theorems. Splitting each coupling
among $L\asymp M^4$ probes improves the second moment sum to $V_\omega$
in the standalone guarantee (\cref{subsec:l2-engine}).

\paragraph{Retaining a batch.}
Keeping the input changes what we can learn. In the ideal model,
\eqref{eq:toy} and Cauchy--Schwarz bound
squared endpoint drift by $T(V_\omega-v)$. First averaging each
observable over $h$ inputs divides its initial variance by $h$.
But the next pulse starts at the endpoint and our probes sense a
running average. Does updating to this average still reduce the loss?

Let $a(t)$ denote the instantaneous observable means, $m(t)$ their running average
and $d(t)=\|m(t)-c\|^2$. When we update the prediction to $m(t)$,
the old loss minus the new loss at the endpoint is
\[
 \|a(t)-c\|^2-\|a(t)-m(t)\|^2=(t d(t))',
 \qquad a(t)=m(t)+t m'(t).
\]
A uniform stop therefore saves $d(1)$ on average. This may vanish
even when the prediction changes substantially at the stopping time. Instead take $t=U^2$ for uniform $U$.
Integrating against $1/(2\sqrt t)$ gives $\tfrac12d(1)+\tfrac12\E d(t)$,
so the expected decrease covers half the expected squared update.
We use quantum counters as probes. Each layer controls the next
pulse, and we read only the final counts. \Cref{lem:update,subsec:keep-pulses} apply the
identity to operator averages and bound the counter errors.

For $T=O(\log M)$ pulses use $O(T)$ registers of $h\asymp T/\eta$
inputs each. Averaging across registers suppresses the extra disturbance from using
the counters as controls.
The $O(\eta^{-1}\log^2 M)$ inputs in one batch give
$\E\|\widehat b-b\|^2\le\eta V_\omega+M^{-2}$ (\cref{thm:l2-engine}).
One protected expectation per step controls drift across the list,
\emph{one for all} in aggregate.

%% file: fig_geometry.tex
\begin{comparison}\figurehere
\includegraphics[width=\linewidth]{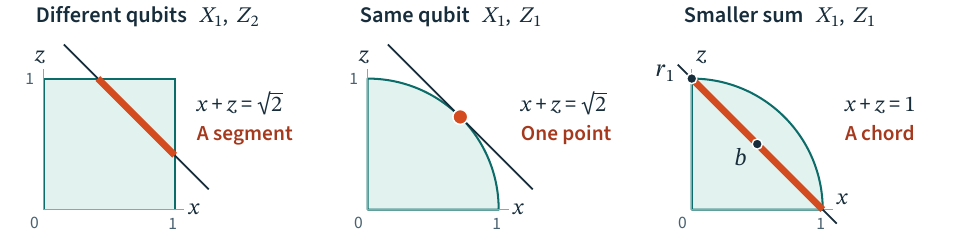}
\caption{What does the sum determine? For different qubits the pairs
$(x,z)$ with $x+z=\sqrt2$ form a segment. On one qubit the sum fixes both Pauli means.
At $x+z=1$ the half-turn in \cref{fig:half-turn} can move from
$b=(1/2,1/2)$ to $r_1=(0,1)$ by time $1/2$.}
\label{fig:geometry}
\end{comparison}

%% file: sec_reductions.tex
\section{From a sum of errors to every answer}\label{sec:simultaneous}

The drift bound in \cref{sec:overview} gets smaller as we take
more samples. At the scale we can afford, it can still hide the loss
of an entire signal, even with perfect predictions.
Take $x=-z=a=1/\sqrt2$ on the first qubit. Add qubits in $\ket0$
and replace $Z$ by $k$ distinct strings $P_j=Z_1\prod_{s\in S_j}Z_s$
using those qubits. Write $x,z_j$ for the means of $X_1,P_j$.
Each pair saturates $x-z_j=\sqrt2$, but fixing the loss at
the input Pauli means preserves only $x-\sum_jz_j$. For $k\ge3$ this permits
\[
 (a,-a,\ldots,-a)\ \longrightarrow\
 \big(0,-a(1+1/k),\ldots,-a(1+1/k)\big).
\]
Both configurations fit in the first qubit's disk. The average squared drift is $1/(2k)$,
yet the $X_1$ mean is gone. One pulse can bring the time average of $\langle X_1\rangle$ close to zero
(\cref{subsec:readout}). Repeating $X_1$ itself $k$ times would protect
$\sum_j(x-z_j)=k\sqrt2$, fixing every pair. Which observable needs this extra weight?

\subsection{Correcting Pauli readings before they reveal the sign}\label{subsec:common-pauli}\label{sec:signs}

The drift bound limits \emph{how many} large signals can disappear.
A Bell comparison tells us \emph{which} ones did. On each qubit pair
a Bell measurement reads $X\otimes X$ and $Z\otimes Z$. Their product
is $-Y\otimes Y$, so we sample every $P_i\otimes P_i$~\cite{HKP21}.
On two untouched copies the Bell outcome has expectation $b_i^2$. Replacing one by
$\bar\sigma$ from \cref{subsec:readout-guarantee} gives $b_i\bar m_i$.
For $b_i\ne0$ the ratio $\bar m_i/b_i$ is the signed fraction of signal
that survived. Neither Bell experiment alone gives the original sign.
For that we need the weak reading.

\input{fig_shots}

For the correction to work, both experiments must see the same
$\bar m_i$. In the last two rows of \cref{fig:shots}, draw $j$ afresh
with probability $\pi_j$. To read, run the full pulse. To compare,
replay to a uniform stop and forget both $j$ and the stop.
Running to the end could mislead us. In \cref{fig:half-turn} at $u=1/16$
the $X$ mean ends above $1/4$ but its time average is below $1/4$.
Replay needs no probes. Since $H$ commutes with each $Z_i$, we may
measure the $Z_i$ at the start. Independent fair signs then replace them,
freeing $n$ qubits for the untouched copy (\cref{lem:unread}).

Let $p_i$ estimate $b_i^2$. We report zero for small signals.
For the rest we must choose between $+\sqrt{p_i}$ and $-\sqrt{p_i}$.
Estimate $b_i\bar m_i$ by $z_i$. If $|z_i|\ge p_i/2$, multiply
new readings by $p_i/z_i$. A negative multiplier undoes a sign reversal. Otherwise record a
\emph{miss}. In our example all squares are $1/2$, but the products
are zero for $X_1$ and $(1+1/k)/2$ for $P_j$. We retry $X_1$ and scale
the other readings by $k/(k+1)$. On a pass, $|p_i/z_i|\le2$ and
\[
 b_i\big((p_i/z_i)\bar m_i-b_i\big)
       =(p_i-b_i^2)+(p_i/z_i)(b_i\bar m_i-z_i).
\]
If both product errors are at most $\tau$, the corrected reading has
bias at most $3\tau/|b_i|+O(u^2)$. With $N_0=\Theta(\varepsilon^{-4})$
pairs we reach $\tau=c\varepsilon^2$ for a small constant $c$ at
constant confidence per label. Yet the average of $N_0$ readings can
have standard error of order $\varepsilon^2/u$. When $u\ll\varepsilon$
the corrected reading is useful for feedback long before we can trust
its sign.

We use corrected readings to train a stronger pulse. Screen once
with $O(N_0\log M)$ pairs and call each survivor a \emph{label}.
Repeating a label gives it more influence on the loss.
Each \emph{position} gets a probe, but all occurrences share one
Bell comparison and cast at most one vote together per round.

Start each round with a tiny pulse at zero field. Save the positions
that pass, their settings and their multipliers as a \emph{group}.
To double the strength, rerun each needed group on $N_0$ fresh copies.
Keep all its couplings, since dropping even one can change the others'
readings. Add offsets, correct and average the selected entries to form
$y_0$. Train these positions together for one turn at the new strength
on $N_0$ fresh copies (\cref{subsec:readout-guarantee}).
Compare the resulting mixture. Passes form one new group. Misses
keep their old assignments, so we can retry just those positions.

How many positions can miss? With exact products each miss costs
$|b_i-\bar m_i|^2>b_i^2/4$. Feedback keeps expected squared drift
well below $m\varepsilon^2$ on $m$ positions, while a screened
signal has $b_i^2=\Omega(\varepsilon^2)$. Thus few can miss. With estimated
products, a retry might select precisely the positions where comparison
errors bias $y_0$. To account for this, charge each saved position
$((|z_i-b_i\bar m_i|/\tau)^2-1)_+$ in the proof. Selection can
concentrate this charge but cannot increase its total $\mathcal D$. Given accurate squares, \cref{prop:one-transition}
bounds the expected miss count at a doubling by
\mbox{$(m+\mathcal D)/32$} conditional on the past. Among $32$
uncharged positions $X_1$ could always miss. Retry it alone and the
bound falls to $1/32$.

We need $H=O(\log M)$ transitions to reach strength $\Theta(\varepsilon)$.
Why not retry at each one? With $R$ attempts the passes may split
into $R$ groups, each needed in all $R$ attempts at the next strength.
We can reuse settings, but reusing the shots
that selected these groups could bias the predictions. Fresh shots at this one boundary can cost $R^2N_0$ copies.
Instead retry a whole stretch on its misses, using the assignments
from its start. Ignore charges for now. If a stretch misses at most a
fraction $f$ in conditional expectation, its retry misses at most $f$
of \emph{those}. The expected fraction still missing falls to $f^2$.

\Needspace{5\baselineskip}
We apply this idea recursively. Split the stretch into quarters.
Retry each quarter once on its misses and forward successes from
either attempt. If each quarter has miss rate at most $f$, the
whole stretch has rate at most $4f^2$. Why quarters? Each level can
double the attempts at either end. Splitting in halves would allow
$H^2$ pairs of attempts at the middle boundary. With quarters,
$h^2$ transitions have at most $h$ attempts per end, and the miss
rate falls exponentially in $h$ for $4f<1$. At each of the three
interior boundaries spend $O(hN_0)$ pairs per incoming group to
make new charge exponentially small. Joining the groups and paying
for eight recursive calls gives
\[
 C_h\le8C_{h/2}+O(h^2N_0),\qquad C_h=O(h^3N_0).
\]
Take $h=\sqrt H$. Given the past and accurate squares, a round
misses at most a fraction $\alpha=2^{-2h}$ of its positions in
expectation (\cref{lem:retry-tree}). The same label could still miss every time. To give it more
positions next round, start all label weights $w_i$ at one.
On a pass, vote the sign of a fresh corrected average without offsets
and multiply $w_i$ by $\alpha$. On a miss, abstain and keep $w_i$. If only $X_1$ misses among $256$ equally
weighted labels and $\alpha=1/256$, it now outweighs all the others
combined. We rebuild groups each round to clear old charges.

Let $W=\sum_i w_i$ and let $M_0$ count the original strings.
At the start of each round give label $i$
$\lceil M_0 w_i/W\rceil$ positions with separate probes. There are
at most $2M_0$, each carrying weight at most $W/M_0$. The expected
abstaining weight is at most $2\alpha W$, so
$\E[W_{\rm next}\mid\text{past}]\le3\alpha W$. Fewer than $T/2$
votes leave weight above $\alpha^{T/2}$. With $O(hN_0)$ final shots
per group the probability given the past that a label votes and errs
is at most $\alpha^{50}$. Thus in $T=O(\log M/h)$ rounds every label
votes in at least half and errs in fewer than a quarter with high
probability. Taking majorities recovers all signs. Multiplying by $C_h$ cancels
one factor of $h$, giving $O(N_0H\log M)$ total samples
(\cref{subsec:pauli-rank}). In fact, if the matrix recording anticommuting
pairs has binary rank $2d$, we can skip doublings and use just
$H=O(\log(2+d))$ transitions. This gives the full-list bound
in \cref{tab:sota-pauli} (\cref{subsec:common-state,sec:retry-tree}).

\subsection{Testing interval choices for general observables}\label{subsec:qsvt-single-pass}

How much can we change the list before Bell comparisons fail?
Keep $X_1$ but replace $P_j$ by $A_j=(X_1+P_j)/\sqrt2$.
These are still binary observables since $A_j^2=I$. Yet $X_1$
and $A_j$ neither commute nor anticommute, so their tensor squares
no longer commute. A Pauli expansion would solve this example, but
on a general circuit input it can have exponentially many terms.

How can we detect a single missed observable mean? Following~\cite{JHL26},
give each observable two possible intervals, $[-1,1/2]$ and $[-1/2,1]$.
To see the difficulty, take a million such $A_j$ on 21 qubits.
Each has $\langle A_j\rangle=0$.
Suppose we propose the lower interval for every observable. Only
$\langle X_1\rangle=1/\sqrt2$ would be excluded. An alarm when the sample average
exceeds zero can catch it. But an odd number of signs from any
$A_j$ averages above zero half the time. How do we silence half
a million harmless alarms without losing sight of the one mistake?

The overlap gives us room to move. Raise the cutoff toward $1/2$
to silence the crowd while every excluded observable mean stays beyond it
(\cref{fig:alarm}). Why not start higher? For any fixed $0<c<1/2$,
the observables $cI+(1-c)A_j$ all have expectation $c$.
Their sample averages exceed $c$ just as often as the original averages
exceeded zero. We must learn which interval to keep as we move.

For instance, test above $1/8$. If the estimated alarm probability
is at most $1/2$, keep the lower proposal and next test above $1/4$.
Otherwise switch to the upper proposal and test \emph{below} $-1/4$.
At width $w$ measure cutoffs from the midpoint $p_i$. Start with lower proposals
and set $\Delta=w/(4(L+1))$. At stage $r=0,\ldots,L-1$ test above
$r\Delta$ for lower or below $-r\Delta$ for upper. Reverse proposals
whose estimated alarm probability exceeds $1/2$. Commit after $L$ stages.

\input{fig_alarm}

We now apply the loss to the alarms themselves. On a block
$\omega=\rho^{\otimes K}$ let $E_i$ be the alarm effect and
$\alpha_i=\Tr(\omega E_i)$. Pay $1/2$ for an alarm and zero for silence.
Predicting zero incurs squared loss $1/4$ exactly when the alarm rings.
Thus the expected alarm count in separate tests is
\[
 \Phi_r=\sum_i\alpha_i=4\underbrace{\ell_\omega(0)}_{\text{loss on binary payoffs}}.
\]
The payoff has first moment operator $E_i/2$ and second moment operator $E_i/4$
(\cref{sec:feedback}). For the retained algorithm the observable $E_i/2$
itself has square $E_i^2/4\preceq E_i/4$. Either way total variance
is at most $\Phi_r/4$. We use zero to count alarms and learned predictions
to set the field. At each stage estimate the payoff means on new blocks
and double them to get $\widehat\alpha_i$. If $|\widehat\alpha_i-\alpha_i|\ge7/16$,
we incur a constant squared error or, if the reading tracks the replay,
a constant squared drift. With small constant $\eta$ and precision $X\ge M$,
\cref{thm:l2-engine} gives at most $\Phi_r/4+O(M/X)$ such errors in expectation.

On the other labels we need a \emph{factor} decrease. Even a small
additive error per label could swamp the last mistake. Imagine
repeating the current test. Keeping predicts silence and reversing
predicts an alarm. Error below $7/16$ gives a correct prediction with
probability at least $1/16$. The failure probability is $\alpha_i$ on
a keep and $1-\alpha_i$ on a reversal. Either is at most $15\alpha_i$,
since reversal requires $\alpha_i>1/16$.

The next alarm is a more extreme version of the same failure.
For a lower proposal, a keep moves the cutoff up by $\Delta$.
If we reverse, we had predicted an alarm above $r\Delta$, so failure
means a reading at or below $r\Delta$. The next alarm requires a
reading below $-(r+1)\Delta$, farther into that same tail.

\begin{comparison}\figurehere
\includegraphics[width=.94\linewidth]{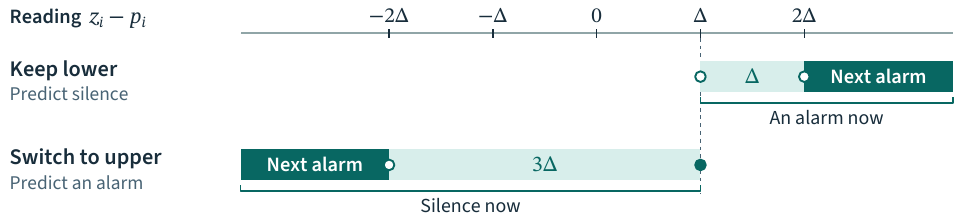}
\caption{Starting from a lower proposal at stage $r=1$, the bracket
marks readings that contradict the prediction. The next alarm lies
$\Delta$ deeper in the right tail after a keep and $3\Delta$ deeper
in the left tail after a switch. The axis shows the sample average $z_i$ relative to
the midpoint $p_i$.}
\label{fig:gap}
\end{comparison}

To compare the two tails, reveal the $K$ ideal outcomes one by one
and follow the conditional mean of their final average.
Place a mark $\Delta/2$ beyond the old cutoff toward the next alarm.
For $K=\Theta(\Delta^{-2})$ with a large constant, we must start
short of that mark or a correct prediction would be too unlikely.
Every path to the farther tail crosses it. At the first crossing the
overshoot is at most $2/K$, and the remaining outcomes are independent.
Conditional on crossing, the old prediction is almost certain to fail and the
next alarm is at most $1/60$ as likely as this failure. Both events
are therefore compared through the same crossing probability,
however small. This gives the factor we need without an extra
$\log M$ in the block size. Up to circuit error, the next alarm
has probability at most $15\alpha_i/60=\alpha_i/4$.
Charging one for each inaccurate estimate, \cref{subsec:alarm-proof} gives
\[
 \E[\Phi_{r+1}\mid\text{past}]
 \le \underbrace{\Phi_r/4}_{\text{deeper tails}}
    +\underbrace{\Phi_r/4}_{\text{inaccurate estimates}}+O(M/X).
\]
Starting at $\Phi_0\le M$, after $L=\lceil\log_2 X\rceil$ stages we
have $\E\Phi_L=O(M/X)$. The last test is only for the proof.
Any excluded observable mean lies at least $\Delta$ beyond its cutoff and
would ring with probability near one. Thus the probability of
excluding even one true value is $O(M/X)$. Repeat at three quarters the width
until $w\le2\varepsilon$ and report midpoints.

At the finest width $X\asymp M^3$. Each of $O(\log M)$ stages
uses $O(\log^2 M)$ blocks jointly or $O(\log^3 M)$ singly, each
of $O(\varepsilon^{-2}\log^2 M)$ copies. This gives the sample and
batch bounds of \cref{thm:main-general}. We double $X$ at each coarser
level. The geometric savings in block size absorb the extra precision
(\cref{subsec:levels}).

\paragraph{Fitting the probes alongside the data.}
One final obstacle is space. A Pauli reading on one copy leaves
just $n$ of our $2n$ qubits for probes, yet the list can have $4^n$
strings. In a short pulse few probes flip from $\ket+$ to $\ket-$,
so we store the parity of the flips in random bins.
Counters let us correct for collisions (\cref{fig:bins}).
We reset the bins between short slots and draw fresh signs in each
slot for replay (\cref{sec:pauli-sharp}). For fresh batches of general
observables, few alarms on the input need not mean few during the
pulse. We filter out subspaces where many can ring. This costs more
gates but lets us use the same bins, saving $M$ probe qubits
(\cref{thm:probe-space}).

%% file: fig_shots.tex
\begin{comparison}\figurehere
\includegraphics[width=\linewidth]{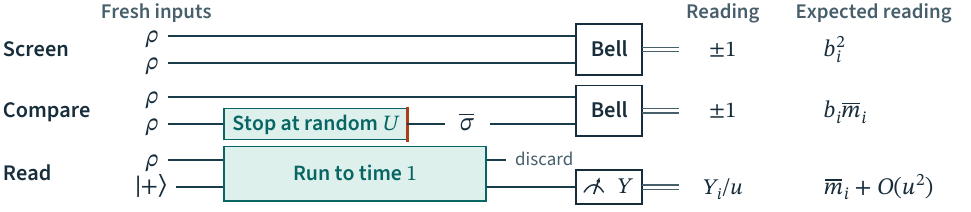}
\caption{Three kinds of shot. Screening finds large magnitudes.
Comparison checks what survived. Only the full pulse gives a signed
reading. The last two rows draw fresh settings from the same weights
$\pi_j$. Double lines carry classical outcomes.}
\label{fig:shots}
\end{comparison}

%% file: fig_alarm.tex
\smallskip\begin{comparison}\figurehere
\includegraphics[width=.96\linewidth]{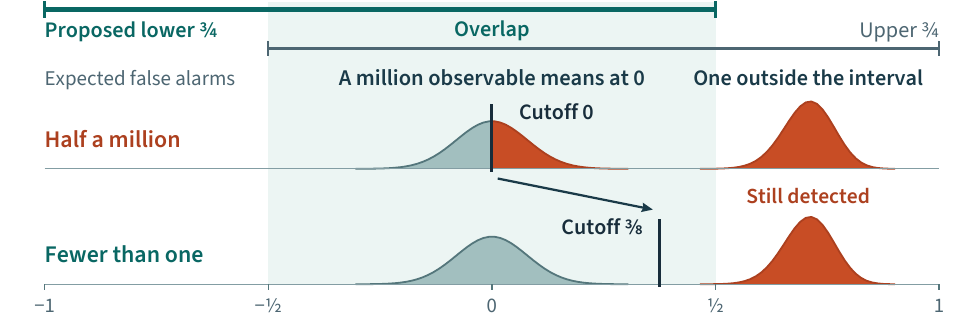}
\caption{Fix the lower proposal and raise the cutoff from $0$ to $3/8$.
Orange marks alarms for averages of 161 independent ideal signs.
For $\langle X_1\rangle=1/\sqrt2$ detection stays above $99.99\%$.}
\label{fig:alarm}
\end{comparison}

%% file: sec_applications.tex
\begingroup\hyphenpenalty=3200
\Needspace{13\baselineskip}
\section{Gradient estimation by shadow tomography}\label{sec:applications}

Can the same circuit runs tell us all the derivatives of an objective?
Return to the qubit in \cref{fig:geometry}. Rotate about $Z$ and
$-X$ by two adjustable angles and read $Y$. At zero angles the
derivatives of $E=\langle Y\rangle$ are the means of
$\tfrac{\mathrm i}2[Z,Y]=X$ and $-\tfrac{\mathrm i}2[X,Y]=Z$.
Thus $\nabla E=(x,z)$. In fact \emph{any} Pauli list can occur as a gradient.
Add a qubit in $\ket0$, append rotations $e^{-\mathrm i\theta_j Y_0\otimes P_j/2}$
and read $X_0$. At the origin the $j$th derivative is $\langle P_j\rangle$,
since $\tfrac{\mathrm i}2[Y_0\otimes P_j,X_0]=Z_0\otimes P_j$.

This realizes a list of Pauli means as a gradient. We need the other
direction of the equivalence in Abbas et al.~\cite{Abbas23}.
Their controlled test writes each derivative as a scaled expectation
on the same output state. Applying \cref{thm:main-general} to this list
avoids an exponential-size classical hypothesis, though we lose their
near-linear quantum gate count in the number of layers (\cref{subsec:abbas}).
Can we also use \cref{thm:main-pauli}? Reversing the parameter
shift~\cite{Li25FHT} reveals a common preparation on which the readout
can be a single Pauli. What matters is where the varied gate sits.

\subsection{One preparation for many derivatives}\label{sec:two-queries}

Fix the parameters of a known circuit acting on an unknown input.
We receive independent copies of its output, the trial state $\rho$,
and count these copies for one gradient query. Write the objective as
$E=\Tr(\rho H)$ with $H=h_0 I+\sum_a h_aP_a$ for distinct nonidentity
Paulis $P_a$. Put $\lamH=\sum_a|h_a|>0$ and $L=\lamH/\varepsilon$.
For a Hermitian direction $D$, appending a rotation gives
\begin{equation}\label{eq:grad-swap}
 g(D)=\left.\frac{d}{dt}\Tr(He^{-\mathrm itD/2}\rho e^{\mathrm itD/2})\right|_{t=0}
     =\tfrac{\mathrm i}2\Tr(\rho[D,H]).
\end{equation}
A candidate gate $e^{tA_j}$ may have several Pauli components.
Write $A_j=-\tfrac{\mathrm i}2\sum_l\beta_{jl}Q_{jl}$ with real
$\beta_{jl}$ and Pauli strings $Q_{jl}$.
Its derivative at zero is $\langle[H,A_j]\rangle=\sum_l\beta_{jl}g(Q_{jl})$.
These commutators already share a trial state. But expanding them can
give a different Pauli product for \emph{every} term of $H$ and every
component. The reversed shift moves the dependence on $H$ into the
preparation. A sampled term of $H$ supplies the rotation, leaving
just $Q_{jl}$ to measure.

Follow one copy through \cref{fig:gradient}. Draw $a$ with probability $|h_a|/\lamH$ and a fair,
independent sign $b$. Apply $R_{a,b}=e^{\mathrm i b\,\operatorname{sgn}(h_a)\pi P_a/4}$
to the data. Store $b$ on a flag qubit in $(\ket0-\mathrm i b\ket1)/\sqrt2$,
an eigenstate of $-Y$ with eigenvalue $b$. Call this mixture of flag and
data $\Sigma$. Read $D$ on the data and multiply by $b$. The two signs
cancel the terms even in the shift, leaving
\begin{equation}\label{eq:gradient-flag}
 \Tr\big(\Sigma(-Y\otimes D)\big)
 =\E_{a,b}\,b\Tr(D R_{a,b}\rho R_{a,b}^\dagger)
 =g(D)/\lamH .
\end{equation}
Every direction shares the \emph{rule} for preparing $\Sigma$.
To prepare $\Sigma\otimes\Sigma$ we redraw $a,b$ independently on
each copy. Sharing a draw can give the average of conditional squares.
Bell sampling needs the square of the average (\cref{subsec:common-gradient}).

What changes if we vary a gate \emph{inside} $U=G_p\cdots G_1$? Suppose only
$G_j=e^{\theta_j A_j}$ depends on $\theta_j$. The gates that follow it,
its suffix $W_j=G_p\cdots G_{j+1}$, carry the rotation to the output.
Since $\partial_j G_j=A_jG_j$,
\[
 (\partial_j U)U^\dagger=W_j A_j W_j^\dagger,\qquad
 \partial_j E=\sum_l\beta_{jl}g(W_j Q_{jl}W_j^\dagger).
\]
The preparation of $\Sigma$ stays the same. We read $-Y\otimes Q_{jl}$
for an appended gate. For an internal gate, undo the suffix with
$W_j^\dagger$ first. This measures $-Y\otimes W_jQ_{jl}W_j^\dagger$.
Clifford suffixes preserve Paulis. Other suffixes can turn even one
Pauli into a general observable.
The circuit fixes the readouts. Feedback chooses $c$ in the loss
$Q(c)$ for the surviving Paulis or the alarms of \cref{sec:simultaneous}.

\input{fig_gradient}

Let
$m\ge2$ count component readouts and $\beta=\max_j\sum_l|\beta_{jl}|$.
If $\beta L\le1$ return zero. Otherwise, estimating each readout mean within
$1/(\beta L)$ gives every signed derivative within $\varepsilon$.
At confidence $1-\delta$, \cref{thm:main-pauli,thm:main-general} give
\begin{align*}
 &O((\beta L)^4\log m\,\log(m/\delta))
       &&\text{trial copies in pairs for Pauli readouts},\\
 &O((\beta L)^2\log^4 m\,\log(m/\delta))
       &&\text{trial copies in batches of }O((\beta L)^2\log^4 m)
         \text{ in general}.
\end{align*}
Both algorithms run in polynomial time given efficient suffix circuits
and inverses. \Cref{subsec:common-gradient} counts gates and treats shared parameters.

\subsection{Does a second copy help select a gate?}\label{sec:pool}

Both settings arise in each round of ADAPT-VQE~\cite{Grimsley19,LLY21}.
First we compare derivative magnitudes to \emph{select} a gate to
append. We then \emph{reoptimize} all angles in the enlarged circuit.
The second task involves internal gates. For $p$ fermionic single
or double excitations with one angle each, $m\le8p$ and $\beta=2$.
At constant confidence, applying the online algorithm~\cite{COPW26}
to this list gives $O(L^2\sqrt p)$ trial copies. On the same list
\cref{thm:main-general} gives $O(L^2\log^5(2p))$. Both are polynomial-time
upper bounds for one gradient. A new parameter point generally
requires new copies.

For selection, all candidates sit at the end. Earlier work reuses
energy measurements~\cite{Nyk25}, estimates reduced density matrices~\cite{LLY21}
or uses local shadows for related rules~\cite{EK26}. For qubit excitations the $O(n^5)$ bound in~\cite{Anastasiou23}
counts measurement settings (\cref{app:qubit-pool}). Qubit singles and doubles have Pauli words of
weight $w\le4$. Random local Pauli
measurements~\cite{HKP20} on a shifted copy read each word with probability
at least $3^{-w}$. Thus $O(3^w(\beta L)^2\log(m/\delta))$ single copies
suffice even for a nonlocal $H$. A large pool alone gives us
little reason to use pairs.

What changes for fermionic excitations? Fix a reference with $n/2$
of $n$ modes occupied. This reference specifies the pool, while we
evaluate the derivatives on the trial state. A single excitation $F$
moves one particle from an occupied to a vacant mode. A double moves two.
Take one $F-F^\dagger$ per choice of occupied and vacant sets, $K=\Theta(n^4)$
in all. Singles have two Pauli words, doubles eight. Under the
Jordan--Wigner encoding their signs depend on intervening occupations,
so a word can span the register. Yet up to
phase each is a product of two or four \emph{Majorana operators},
pairwise anticommuting strings of $Z$'s ending in $X$ or $Y$.

The short Majorana description already gives logarithmic scaling
in pairs. Run Bell screening~\cite{KGKB24} and coloring~\cite{JJSW25}
separately for each shift sign, redrawing $a$ per copy. Half the
difference estimates the normalized derivatives at a total cost of
$O(L^6\log(n/\delta))$ copies (\cref{app:pool-pairs}).

Can single copies do as well if we only want one good gate?
We answer this for even objectives of at most two-body order.
Apart from the identity, each term is a product of two or four
Majoranas up to phase. We allow adaptive choices of measurements.

\begin{comparison}\tablehere
\begin{tabular*}{\linewidth}{@{\extracolsep{\fill}}lcc@{}}
\toprule
\colhead Copies measured jointly & \colhead All signed derivatives & \colhead Select one gate\\
\midrule
One & $\Theta(n^2)$ & $\Theta(n^2)$\\
At most two & $\Theta(\log n)$ & $\Theta(\log n)$\\
\bottomrule
\end{tabular*}
\caption{Full fermionic pool at fixed $L=\lamH/\varepsilon\ge192$
and success probability $2/3$. Worst-case expected copies over
unknown trial states and known even objectives of at most two-body
order. Estimate each derivative to error $\varepsilon$, or select
a gate within $\varepsilon$ of the largest magnitude.}
\label{tab:pool}
\end{comparison}

Selecting \emph{one gate} on single copies can cost more than estimating
\emph{all derivatives} in pairs (\cref{tab:pool}). At fixed
$\varepsilon/\lamH$, the $\log\min(n,L)$ factor from adaptive
single-copy screening is constant as $n$ grows.

At constant confidence \cref{thm:main-pauli} uses $O(L^4\log^2 n)$
copies for the full list. A separate argument using fermionic commutators
gives $O(L^4\log n)$ for $192\le L\le n$, saving one logarithm here
and a factor $L^2$ over coloring. The advantage of pairs narrows as
precision increases. For $n\le L\le n^{O(1)}$ both models take
$\Theta(n^2L^2\log n)$ samples for all derivatives and $\Theta(n^2L^2)$
for selection (\cref{tab:pool-detail}).

\subsection{How uncertainty enters again}\label{sec:pool-insight}

Why is one gate hard to find? Take $H=\lamH Z_0$ with mode $0$ occupied in the reference. For the $r=\Theta(n^3)$
doubles emptying it put $G_j=F_j+F_j^\dagger$. Their derivatives satisfy
\[
 g_j=2\lamH\langle G_j\rangle,\qquad
 \sum_{j=1}^r(g_j/\lamH)^2=O(n)
 \quad\text{on every state}.
\]
Group the words by their Majorana at mode zero. Deleting it leaves
triples. Distinct words in a group commute exactly when their triples
meet in one vertex. Fix that vertex and match disjoint pairs of remaining
indices. By \cref{lem:triple} the sum of squared Pauli means per group is
at most six times the largest matching size, hence at most $6n$.
This still leaves room for one large derivative.

To see why it is hard to find, apply uncertainty to the \emph{measurement} itself.
In the half-filled sector of dimension $D$, compare the null state
$I/D$ with $(I+uG_j)/D$ for $u=24/L$. Different excitations flip
different occupation patterns, so only derivative $j$ becomes
nonzero, with magnitude at least $6\varepsilon$. Even approximate
selection must identify $j$. Restrict any single-copy effect $A$
to this sector. If nonzero, normalize it to a state $\sigma=A/\Tr A$.
The outcome likelihood ratio is $1+u\Tr(\sigma G_j)$. By uncertainty,
its squared deviation from one averages $O(u^2/n^2)$ over $j$.

Null histories reveal nothing about $j$, so the bound holds at
every adaptive step. Averaging over null outcomes cancels the linear
term in the log likelihood ratio. Thus divergence from null to alternative
averages $O(u^2/n^2)$ per copy. Identifying $j$ costs constant divergence,
hence $\Omega(n^2)$ copies at fixed $L$. Some label has null probability at most $1/r$ but constant probability
on its alternative. This requires $\Omega(\log r)$ reverse divergence.
Even joint measurements gain only $O(u^2)$ per copy (\cref{app:pool-lower}).

With pairs the same uncertainty bound forces a large matching
when many signals survive Bell screening. What replaces mode zero?
A contributing objective term overlaps the pool word in an odd
number of indices. Assign the pair to one shared index $i$, leaving
at most three others in the word. Shift by a random term containing $i$
and record zero unless the pair was assigned to $i$. In a Bell shot
both draws must qualify.

Averaging with these zeros preserves \cref{lem:triple}. Let $l_i$ be
the absolute coefficient sum at $i$ divided by $\varepsilon$.
Survivors have magnitude $\Omega(1/l_i)$, so a matching captures
an $\Omega(1/l_i^2)$ fraction of any weights on them. Read its words
together and halve their weights to favor those still short of readings
(\cref{fig:matching}). The cost is $O(l_i^4\log n)$ per index, hence $O(L^4\log n)$
in all since $\sum_i l_i^4\le4L^4$ (\cref{app:pool-pairs}).
\par\endgroup

%% file: fig_gradient.tex
\begin{comparison}\figurehere
\includegraphics[width=.94\linewidth]{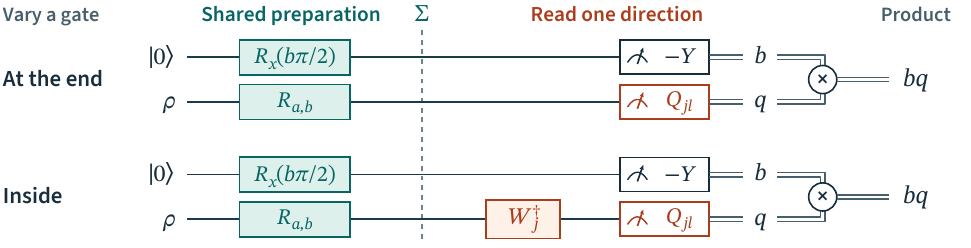}
\caption{Redraw $a,b$ on each copy. Both rows prepare $\Sigma$.
To read an internal direction, undo the suffix before measuring.
To implement the observable as a gate, apply $W_j^\dagger,Q_{jl},W_j$
in that order and $-Y$ on the flag.}
\label{fig:gradient}
\end{comparison}

%% file: sec_discussion.tex
\Needspace{13\baselineskip}
\section{Discussion}\label{sec:discussion}

The same incompatibility that makes it hard to share samples also lets
us protect many observable means at once.

\medskip
\noindent\textbf{The obstacle.}\enspace
Measuring one observable can erase the signal we hope to read next.
On a qubit, a sharp measurement of $X$ leaves the $Z$ mean at zero,
whatever its initial value.

\medskip
\noindent\textbf{The opportunity.}\enspace
Uncertainty confines the $X$ and $Z$ means $(x,z)$ to the unit disk.
Keeping $x+z$ near its maximum $\sqrt2$ therefore keeps both means
near $1/\sqrt2$ (\cref{fig:geometry}). For a general list, the expected
loss $\langle Q(c)\rangle$ sums the variances and the squared errors
in our predictions $c$. If we hold this one expectation fixed, any
increase in total squared error requires an equal drop in total variance.

\bigskip
\noindent
We can learn what to protect before we know the answers. Even readings
too noisy to report can tell us how to adjust $c$ for the next pulse.
This feedback limits the average squared drift, but a few large errors
can still hide in that average. How much of the cost of finding and
correcting them is unavoidable?

\begin{enumerate}[label=\textbf{\arabic*.},leftmargin=1.6em,labelsep=.5em,
  topsep=.7\baselineskip,itemsep=.7\baselineskip,parsep=0pt,partopsep=0pt]
\item \textbf{Can we remove the extra logarithm for Paulis in polynomial time?}\par\nobreak
With unlimited computation, adaptive measurements on pairs need
\[
 \Theta\!\left(\varepsilon^{-2}\min\{M,\varepsilon^{-2}\}\log(M/\delta)\right)
 \qquad (0<\varepsilon\le1/4)
\]
samples in the worst case over all widths (\cref{cor:pair-benchmark}).
Measuring each Pauli separately is optimal for $M\le\varepsilon^{-2}$.
For longer lists, learning signs through successively stronger pulses
costs us an extra factor $O(\log(2+d))$, where $2d$ is the binary rank
of the anticommutation matrix (\cref{subsec:pauli-rank}).
After Bell screening, can each round of reweighting in
\cref{subsec:common-pauli} use just $O(\varepsilon^{-4})$ samples?

\item \textbf{Can we efficiently minimize batch size and sample count for general observables?}\par\nobreak
At constant confidence, a first goal is to match the minimax upper bounds~\cite{JHL26,GPSTW26}
\[
 B=O(\varepsilon^{-2}\log M)\quad\text{copies per batch},\qquad
 N=O(\varepsilon^{-2}\log^2 M)\quad\text{samples in total}.
\]
Fix $0<\nu<1$ and $M^{-(1-\nu)/2}\le\varepsilon\le1/4$.
Among protocols using $\varepsilon^{-2}\polylog M$ samples, this batch
size is optimal up to constants depending on $\nu$
(\cref{prop:weyl} and~\cite{JHL26}, see \cref{app:subsec-classical}).
Our polynomial-time algorithm comes within a factor $O(\log M/\log\log M)$
in batch size but uses more samples (\cref{thm:probe-space}).
Is the second logarithm in $N$ necessary? At $\varepsilon=O(2^{-n})$,
unrestricted measurements need only $O(\varepsilon^{-2}\log M)$ samples~\cite{PSW26,CLL24}.

\item \textbf{How do batch size and circuit structure affect the cost of estimating a gradient?}\par\nobreak
For the full fermionic pool, pairs are optimal at fixed
$L=\lamH/\varepsilon\ge192$, using $\Theta(\log n)$ trial copies
at constant confidence (\cref{tab:pool}). For $192\le L\le n$,
even selecting one gate with $L^2\polylog n$ trial copies requires
$B\ge L^2/\polylog n$ (\cref{prop:pool-batches}).
How much do intermediate batch sizes save?

\smallskip
\noindent
Consider unitary coupled cluster with singles and doubles (UCCSD)~\cite{Romero19}.
We can differentiate a single exponential by inserting a generator at
a random time~\cite{BC21shift}. At that time all directions share the
remaining evolution. In an ordered product, the remaining gates depend
on which angle we vary. For $p$ excitation gates with one angle each,
\cref{sec:pool} estimates the product's gradient with $\polylog p$
trial copies at fixed~$L$. Which orderings let us match this bound with pairs?
\end{enumerate}

\noindent
No qubit can have $x=z=1$. Yet in \cref{subsec:accumulate} that
impossible prediction tells us to protect $X+Z$. The first thing
a measurement teaches us may be what the next one should protect.

%% file: app_measurement.tex
\section{A weak measurement with feedback}\label[appendix]{sec:feedback}\label[appendix]{subsec:joint-proof}

For Pauli signs, the Bell comparison must use the very state the
probes sensed. We therefore give a fresh-input procedure that returns
both estimates and a recipe to prepare that state. For the interval
decisions, estimates alone suffice. Keeping a batch then saves samples.
One input $\omega$ can be a block $\rho^{\otimes K}$, so $h$ such
inputs cost $hK$ samples.
We use $\log x=\max\{1,\log_2 x\}$ and round accuracy parameters down
to powers of two. For other encodings add the cost of reading the input.

\subsection{The two guarantees}\label[subappendix]{subsec:feedback-result}

To use one normalization for signs and alarm payoffs, halve the
outcomes, predictions and readings of \cref{sec:overview}. Thus
$R_i=O_i/2$ and $c_i$ here is half the prediction there. The loss is
a quarter as large, so $F=-16u^2Q(c)$ gives the same field.

More generally, allow a measurement with outcomes $a$ and effects
$E_{ia}\succeq0$, $\sum_a E_{ia}=I$. Write
$R_i=\sum_a a E_{ia}$ and $D_i=\sum_a a^2 E_{ia}$ for the moment
operators. Spectral measurements give $D_i=R_i^2$. In general
$D_i-R_i^2=\sum_a(aI-R_i)E_{ia}(aI-R_i)\succeq0$.
The mean of measurement $i$ on $\tau$ is $m_{\tau,i}=\Tr(\tau R_i)$.
Set $b=m_\omega$ and
$V_\tau=\sum_i\Tr(\tau D_i)-\|m_\tau\|^2$. Then~\eqref{eq:loss} reads
\begin{equation}\label{eq:loss-operator}
 Q(c)=\sum_i (D_i-2c_iR_i+c_i^2I),\qquad
 \ell_\tau(c)=\Tr(\tau Q(c))=V_\tau+\|m_\tau-c\|^2 .
\end{equation}
Minimizing in either order gives the uncertainty bound
$v=\min_\tau V_\tau=\min_c\lambda_{\min}(Q(c))$~\cite{SDW17}.
At $c=b$ we get
$\|m_\tau-b\|^2\le V_\omega-v+\ell_\tau(b)-\ell_\omega(b)$.
We can always use the weaker bound $v=0$. In the algorithm $\gamma$
controls the allowed change in loss and $X$ sets the failure probability
or additive slack.

\Needspace{14\baselineskip}
\begin{theorem}[Two forms of feedback]\label{thm:l2-engine}\label{thm:keep}
\resultmark{Theorem}{Fresh and retained data}
Suppose $\opnorm{R_i}\le1/2$, $X\ge\max\{M,2\}$ and $0<\eta,\gamma\le1$.

{\upshape\bfseries Fresh inputs.} From $O((\gamma\eta)^{-2}\log^3 X)$
samples used singly we obtain estimates $\hat m$ and a classical record
specifying a randomized circuit on one more input. Given the record,
let $\sigma$ be the average output state and $m=m_\sigma$ its vector of
measurement means. Then
\begin{equation}\label{eq:replay-guarantee}
 \E\|m-b\|^2\le\eta\left[V_\omega-v+\gamma(V_\omega+M/X)\right],
 \qquad \Pr[|\hat m_i-m_i|>\sqrt\eta/32]\le1/X
\end{equation}
for each $i$. Both bounds average over training. With one probe per
test the same holds with $\sum_i\Tr(\omega D_i)$ in place of $V_\omega$
in the term multiplied by $\gamma$.

{\upshape\bfseries Retained data.} Let $\bar R_i$ average $R_i$ over $h$ copies,
$V=\sum_i\Var_\omega(R_i)$ and $v_h=\min_\tau\sum_i\Var_\tau(\bar R_i)$
on one such register. Here variance uses $R_i^2$ in place of $D_i$.
In one batch of $O(h\gamma^{-1}\log X)$ copies we obtain
\begin{equation}\label{eq:keep-risk}
 \E\|\widehat b-b\|^2
 \le O(\log X)\left[\frac{V}{h}-v_h+\gamma\frac{V}{h}\right]+\frac1X .
\end{equation}
At $\gamma=1$, taking $h=\Theta(\eta^{-1}\log X)$ gives risk
at most $\eta V+1/X$ with $O(\eta^{-1}\log^2 X)$ copies.
For nonnegative $R_i$ the same batch also allows a lower final strength
$b_*=\Theta(\min\{1/\eta,MX\})$ with risk at most
$\eta V/2+(\eta/4)\sum_i b_i+1/X$.
\end{theorem}

We prove the retained bounds in \cref{subsec:keep}. The last bound,
\eqref{eq:fast-positive}, permits constant strength in the alarm tests
at constant $\eta$. We prove the fresh bound in \hyperref[subsec:full-proof]{Appendix~\ref*{subsec:shared-estimates}}
using \cref{sec:information}. For \cref{subsec:readout-guarantee} take
$\gamma=1$, $X=2M^4$, accuracy parameter $\eta/8$ and a union bound,
then rescale. On fresh inputs, replay mixes unitary images. Concavity
thus allows us to minimize variance just on the input's unitary orbit.
On retained inputs the averaging within a register matters. For $X/2,Z/2$
we have $v_1=1/4$, but a singlet gives $v_2=0$.

\Needspace{7\baselineskip}
\subsection{Readout and disturbance}\label[subappendix]{subsec:readout}

Use~\eqref{eq:core-H} with $\|R_i\|\le1/2$, probes in
$\ket+^{\otimes M}$ and $H=I\otimes F+u\sum_i Z_i\otimes R_i$.
Write $m=m_\sigma$ for the measurement means on the time-averaged state
and $h_i=\E Y_i/(2u)$ for the expected reading at $u>0$. We also bound how
well the other signs in a shot predict $Y_i$ (\cref{subsec:reuse-certificate}).

\begin{lemma}[Readout and replay]\label[lemma]{lem:conservation}\label[lemma]{lem:unread}
\resultmark{Lemma}{Readout and replay}
To prepare $\sigma$, replace each $Z_i$ by an independent fair
sign, stop uniformly on $[0,1]$ and forget the signs and time.
For the readings $Y_i$, run a separate shot to $t=1$ with the
same field and strength. For any Hermitian $F$ and real $c_i$,
\begin{equation}\label{eq:lem-conservation}
 \begin{aligned}
 |h_i-m_i|&\le\tfrac12u^2 \Tr(\sigma R_i^2),\qquad
 |\Tr((\sigma-\omega)F)|\le u^2\sum_i\Var_\sigma(R_i),\\
 \E\big[(\E(Y_i\mid Y_{-i})-\sin(2uc_i))^2\big]
 &\le4u^2\Tr\big(\sigma(R_i-c_iI)^2\big).
 \end{aligned}
\end{equation}
\end{lemma}

\begin{proof}
Tracing out the probes averages conjugations by
$\exp[-\mathrm it(F+u\sum_i z_i R_i)]$ over independent fair signs $z_i$.
Indeed the equally weighted $Z$ blocks never mix~\cite{Sin25}.
Averaging this channel over time gives the replay.

For the full shot we will bound both the disturbance and the readout
error by how far each probe moves from $\ket+$. For one probe write $\mathcal Y=Y+\mathrm iZ=Y(I-X)$.
Then $\mathcal Y^\dagger\mathcal Y/4=\proj{-}$ detects a flip and
$\mathcal Y\psi=0$ on an initial purification $\psi$.
Thus $\langle(Y-\mathrm iZ)Q\rangle=0$ for every joint Hermitian $Q$, so
\begin{equation}\label{eq:amplitude}
 \operatorname{Re}\langle ZQ\rangle=\operatorname{Im}\langle YQ\rangle,
 \qquad
 \operatorname{Re}\langle YQ\rangle=-\operatorname{Im}\langle ZQ\rangle .
\end{equation}
More generally suppose $\nu\psi=\mathrm iP(0)\psi$ for Hermitian
$\nu,P(0)$, as for $(\nu,P)=(Z,Y)$ or $(Y,-Z)$.
If $[P(t),A(t)]=0$ then $\langle P(t)A(t)\rangle$ is real, giving
\begin{equation}\label{eq:keep-conserve}
 \operatorname{Re}\langle\nu A(t)\rangle
 =\operatorname{Im}\langle P(0)A(t)\rangle
 =-\int_0^t\operatorname{Im}\langle\dot P(s) A(t)\rangle\,ds .
\end{equation}

To see where variance enters, replace $R_i$ by $A_i=R_i-c_i I$ in
the coupling. This adds a commuting probe rotation, leaving the data
state $\omega_t$ unchanged. In this frame $Z_i$ is fixed and
$\dot{\mathcal Y}_i=\dot Y_i=2uX_i A_i$. The generator commutes with
its exponential and the coupling has zero initial expectation. Thus
\eqref{eq:keep-conserve} with $(\nu,P)=(Z_i,Y_i)$ gives
\[
 \langle F\rangle_t-\langle F\rangle_0
 =-u\sum_i\langle Z_i A_i(t)\rangle
 =2u^2\int_0^t\sum_i\operatorname{Im}
   \langle X_i(s)A_i(s)A_i(t)\rangle\,ds .
\]
Cauchy--Schwarz bounds the sum by $a(s)a(t)$ for
$a(t)^2=\sum_i\langle A_i(t)^2\rangle$. For any nonincreasing
stopping density $w$ (uniform here, squared uniform draw in
\cref{subsec:keep}), $w(t)\le\sqrt{w(s)w(t)}$ for $s\le t$, giving
\begin{equation}\label{eq:stop-work}
 2\E_w\left[a(t)\int_0^t a(s)\,ds\right]
 \le\left(\int_0^1\sqrt{w(t)}\,a(t)\,dt\right)^2
 \le\E_w a(t)^2 .
\end{equation}
A uniform stop and $c_i=m_i$ give the field bound.

Integrating the same derivative from $\mathcal Y_i(0)\psi=0$ bounds
the flip probability $p_-(t)$ in this frame,
\begin{equation}\label{eq:frame-flip}
 \sqrt{p_-(t)}=\tfrac12\|\mathcal Y_i(t)\psi\|
 \le u\int_0^t\!\sqrt{\langle A_i(s)^2\rangle}\,ds
 \le u\sqrt{t\Tr\big(\sigma(R_i-c_iI)^2\big)} .
\end{equation}
At $c=0$, $h_i=\int_0^1\langle X_iR_i\rangle_t\,dt$ differs from
$m_i$ by at most $\int_0^1p_-(t)\,dt$ since $\opnorm{R_i}\le1/2$.
For general $c$ the physical readout is
$Y_i\cos(2uc_i)+X_i\sin(2uc_i)$ in this frame. Given the other
physical readings, the squared deviation of its conditional mean from $\sin(2uc_i)$
is at most $\langle Y_i\rangle^2+(1-\langle X_i\rangle)^2
\le2(1-\langle X_i\rangle)$ by the Bloch disk.
Average and use~\eqref{eq:frame-flip} at $t=1$.
\end{proof}

\Needspace{7\baselineskip}
The example in \cref{sec:simultaneous} describes a move allowed by
the loss constraint. Can the pulse itself nearly erase $X_1$?
 Use the unscaled notation of \cref{subsec:probe},
$c=b$, $a=1/\sqrt2$ and $u=a/4$, so $8au=1$. The extra qubits
stay in $\ket0$. Up to a scalar, each sign choice gives the first
qubit the generator
\[
 u(v_x X+v_z Z),\qquad v_x=1+z_0/2,\qquad
 v_z=-k+\tfrac12\sum_{j=1}^k z_j .
\]
Since $|v_z|\ge k/2$, the rotation axis has $X$ component at most
$3/k$ in magnitude. The input vector $(a,0,-a)$ and the axis both
lie in the $XZ$ plane. The perpendicular component in that plane
therefore oscillates as $\cos(2u\|v\|t)$ and contributes at most
$1/(uk)$ to the time average of $\langle X_1\rangle$. Hence $|m_X|\le(3+1/u)/k$.
In each branch $v_x x+v_z z$ stays fixed, so $|m_Z+a|\le6/k$.
Thus even at $c=b$ both $|m_X|$ and the average squared drift are
$O(1/k)$ after averaging over signs.

\subsection{How the loss changes during a pulse}\label[subappendix]{subsec:stop}

The loss identity survives when a prediction is stored in a quantum
register. This lets us compare the noisy control the circuit uses with
the prediction we would like to use. Absorb the new probe and any old
reading into the control. Up to a scalar both pulses use $H=\kappa\sum_i(2C_iA_i-D_i)$, with commuting
Hermitian probe controls $C_i$ fixed during the pulse and data
moments $A_i,D_i$. For lists of Heisenberg operators use
$(U,V)=\sum_i\operatorname{Re}\langle U_i\psi,V_i\psi\rangle$.
Keep the physical controls $C$ fixed. Score this evolution at any
fixed prediction $c$, possibly operator valued. Put
\begin{equation}\label{eq:register-loss}
 L(t,c)=J(t)+\|A(t)-c\|^2,\qquad
 J(t)=\sum_i\langle D_i(t)-A_i(t)^2\rangle .
\end{equation}
At $c=C$ this is $\|C\|^2-\langle H\rangle/\kappa$ up to a fixed
scalar. Both $C$ and $H$ commute with the evolution, so
$L(t,C)=L(0,C)$. Subtracting this identity gives
\begin{equation}\label{eq:control-work}
 L(t,c)-L(0,c)=2(C-c,A(t)-A(0)).
\end{equation}
Thus even with a noisy control $C$, we can track the loss at our
preferred prediction $c$. Only the correlation of the mismatch
$C-c$ with the movement matters.

\begin{lemma}[Loss after a pulse]\label[lemma]{lem:update}
\resultmark{Lemma}{Loss after a pulse}
For scalar predictions put $x(t)=\langle A(t)\rangle I$, and for
operator predictions put $x(t)=A(t)$. Let $m_t=t^{-1}\int_0^t x(s)\,ds$.
Draw $U$ independently and uniformly on $[0,1]$. At
$t=U^{1/\lambda}$ for $0<\lambda\le1$,
\begin{equation}\label{eq:loss-update}
 \E L(t,m_t)+\lambda\|m_1-c\|^2+(1-\lambda)\E\|m_t-c\|^2
 = L(0,c)+2\E(C-c,A(t)-A(0)).
\end{equation}
\end{lemma}
\begin{proof}
Since $tm_t'=x(t)-m_t$ and $(A(t),m_t-c)=(x(t),m_t-c)$, the saving
$L(t,c)-L(t,m_t)$ is $(t\|m_t-c\|^2)'$. Integrate by parts against
$\lambda t^{\lambda-1}$ and use~\eqref{eq:control-work}.
\end{proof}

On fresh inputs use prediction $\hat c$ to set $F=-16u^2Q(\hat c)/\gamma$.
We are free to score the trajectory at any $c$. The control parameters are
$A_i=R_i$, $\kappa=16u^2/\gamma$ and
$C_i=\hat c_i I+\gamma Z_i/(32u)$.
For binary outcomes $a_i\pm d_i$, $D_i=2a_iR_i+(d_i^2-a_i^2)I$, giving
\begin{equation}\label{eq:binary-overview}
 H=u\sum_i [Z_i+32u(\hat c_i-a_i)I/\gamma]R_i
 \qquad\text{up to a scalar.}
\end{equation}
A uniform stop gives $\E L(t,c)=\ell_\sigma(c)$ for scalar $c$.
At $\hat c$ the change $\Delta(\hat c)=\ell_\sigma(\hat c)-\ell_\omega(\hat c)$
has magnitude at most $\gamma V_\sigma/16$ by \cref{lem:conservation}.
Changing the prediction to $c$ on both states adds just a cross term,
\begin{equation}\label{eq:fresh-move}
 V_\sigma+\|m-c\|^2=V_\omega+\|b-c\|^2+
 \Delta(\hat c)+2\langle\hat c-c,m-b\rangle .
\end{equation}

On retained data we must carry the loss $L(t,m_t)$ at the actual
stop into the next pulse. A uniform stop in~\eqref{eq:loss-update} pays for movement
only to $m_1$. Taking $\lambda=1/2$ instead pays for half the squared
move to $m_t$ at the actual stop $t=U^2$.

\subsection{Two bounds for short pulses}\label[subappendix]{subsec:initial}\label[subappendix]{subsec:occupation}

At the first step we have no prediction. Sign symmetry~\cite{Sin25}
lets us average the squared generator \emph{before} taking its norm.
The second lemma controls how far a counter can move during one pulse.
We use it for both the retained readings and the space bound for Paulis.

\begin{lemma}[Starting without a prediction]\label[lemma]{lem:start-pulse}
Let $G$ be a random Hermitian matrix with the same law as $-G$.
For $U=\exp[-\mathrm it(\kappa G+\kappa^2F)]$, Hermitian $F,A$ and
$0\le t\le1$,
\begin{equation}\label{eq:cold-start}
 \opnorm{\E[U^\dagger A U]-A}\le
 2\kappa^2(\opnorm{\E G^2}+\opnorm F)\opnorm A .
\end{equation}
\end{lemma}
\begin{proof}
Dropping the field costs at most $2\kappa^2\opnorm F\opnorm A$ by
Duhamel. Write $L=e^{-\mathrm it\kappa G}-I$. By symmetry and unitarity,
$-2\E L=\E L^\dagger L\preceq\kappa^2\E G^2$.
Expand $(I+L)^\dagger A(I+L)$, using
$\opnorm{\E L^\dagger A L}\le\opnorm A\opnorm{\E L^\dagger L}$.
\end{proof}

\begin{lemma}[Occupation bound]\label[lemma]{lem:occupation}
A state starts at level zero. Suppose its Hamiltonian only connects
equal or consecutive levels, with the block from $m-1$ to $m$ of
norm at most $a\sqrt m$ throughout. Then at time $t$ the norm on
levels at least $m$ is at most $(at)^m/\sqrt{m!}$.
\end{lemma}
\begin{proof}
Write this norm as $D_m(t)$. Within the upper levels the restricted
Hamiltonian generates a unitary. The only source is level $m-1$, so
Duhamel gives $D_m(t)\le a\sqrt m\int_0^tD_{m-1}(s)\,ds$.
Iterating from $D_0=1$ gives the bound.
\end{proof}

%% file: app_keep.tex
\Needspace{8\baselineskip}
\section{Feedback on a retained batch}\label[appendix]{subsec:keep}\label[appendix]{sec:reuse-batch}

To reuse a batch, we have to update our prediction without learning
all the observable means at each step. We keep the previous probes
and let them control the next pulse. Two layers of probes suffice.
One records the current pulse while the other controls it.
We measure only the final layer. The random stop in \cref{lem:update}
accounts for movement between predictions. Averaging over registers
limits the disturbance from using a noisy reading as a control.

\subsection{From one reading to the next}\label[subappendix]{subsec:keep-pulses}

In this appendix $B$ counts registers of $h$ inputs, so the batch
size is $Bh$. Shift $\bar R_i$ by $I/2$ if needed to obtain
$0\preceq S_i\preceq I$ on each register. Write
$s_i$ for the input expectation of $S_i$, $W=V/h$ for the variance sum and
$v=v_h$ for its minimum. Use $A_i=B^{-1}\sum_k S_i^{(k)}$ and
$D_i=B^{-1}\sum_k(S_i^{(k)})^2$. The difference $D_i-A_i^2$ measures
disagreement between registers. We use it to pay for control noise.

On a qubit probe a flip reverses the sign of $X$ in $\dot{\mathcal Y}$.
To keep this coefficient constant over many levels, replace the qubit
by a counter. Start at $\ket0$ on
levels $0,\ldots,N$ and set
\[
 a\ket m=\sqrt{rm}\ket{m-1}\ (m>0),\quad a\ket0=0,\qquad
 Z=a+a^\dagger,\qquad Y=\mathrm i(a-a^\dagger).
\]
At $N=r=1$ this is the spin of~\eqref{eq:amplitude} with
$\ket0=\ket+$. In general $\mathcal Y=Y+\mathrm i Z=2\mathrm i a$
annihilates $\ket0$, and $[Y,Z]=2\mathrm i r(I-\Pi)$ with
$\Pi=(N+1)\proj N$. Thus under $\beta ZA$,
$\dot{\mathcal Y}=2r\beta(I-\Pi)A$. Up to the correction at $N$,
$\langle Y(t)\rangle$ is $2rt\beta$ times the time average of $\langle A\rangle$ over $[0,t]$.
Choosing $rt\beta$ as the next strength puts that reading on the right
scale for the next control. For the final estimate we can read the count,
initially zero, whereas $Y$ starts with variance $r$. Counting loses
the sign, hence the shift to $S_i\succeq0$.

The strength can go down on a single draw. We choose $r$ large enough
that it grows rapidly over a sequence of draws. Set $r=4096$,
$T=\lceil c\log X\rceil$ for a large constant $c$, and
$B=1+\lceil16rT/\gamma\rceil$. The target $1\le b_*\le2\sqrt r MX$
will set the final readout error. Use $N=N_1$ where
$N_d=\lceil64rb_*^2d\rceil+16T$.

\begin{protocolbox}{One batch, with each reading driving the next pulse}
Set $\beta_1=16^{-T}$ and $Y_{0i}=0$. At each step $j=1,\ldots,T$,
attach a fresh layer of $M$ probes. For $t_j=U_j^2$ with independent
uniform $U_j\in(0,1)$ evolve under
\begin{equation}\label{eq:keep-pulse}
 H_j=\beta_j\sum_i(Z_{ji}+Y_{j-1,i})A_i-\beta_j^2\sum_iD_i .
\end{equation}
Discard the old probes, keep the data and set $\beta_{j+1}=rt_j\beta_j$.
At the first $\beta_{j+1}\ge b_*$ measure the new counts $m_i$
and return $\widehat s_i=\sqrt{rm_i}/\beta_{j+1}$ clipped to $[0,1]$.
Return zero on invalid code or no crossing.
\end{protocolbox}

Fix the durations and include all initially empty probes in the input
purification $\psi$. Leave discarded probes idle. Work in Heisenberg
coordinates including all earlier pulses. In~\eqref{eq:register-loss}
take $\kappa=\beta_j^2$ and $C=(Z_j+Y_{j-1})/(2\beta_j)$. At local
time $t$ write $x_k(t)=(S_i^{(k)}(t))_i$, so $A(t)=B^{-1}\sum_k x_k(t)$.
For $\mathcal J=\sum_i(D_i-A_i^2)$,
\[
 J(t)=\langle\mathcal J\rangle_t=B^{-1}\sum_k\|x_k(t)-A(t)\|^2,
 \qquad L(t,y)=B^{-1}\sum_k\|x_k(t)-y\|^2 .
\]
The circuit carries $Y_{j-1}$. Only the proof uses
$y_1=sI$, $L_1=W$ and the operator predictions
$y_{j+1}=t_j^{-1}\int_0^{t_j}A(u)\,du$, $L_{j+1}=L(t_j,y_{j+1})$.

To compare $Y_j$ to $y_{j+1}$ we first control the only place
where the counter ceases to track the integral, its top level. On any $d$
counters of one layer the block raising their total from $m-1$ to $m$
has norm at most $b_*\sqrt{rmd}$. The row $(a_i^\dagger)_i$ onto
level $m$ has norm $\sqrt{rm}$ and the column $(A_i)_i$ norm at most
$\sqrt d$. A layer evolves from zero during at most two pulses, each of duration
at most one. By \cref{lem:occupation}
and $m!\ge(m/\mathrm e)^m$, the amplitude at totals at least $m=N_d$
is at most $(2b_*\sqrt{rd})^m/\sqrt{m!}\le2^{-m}$.
At equal times $\Pi_{ji}$ on counter $i$ of layer $j$ commutes with
$A_i$, so $\|\Pi_{ji}A_i\psi\|\le(N+1)2^{-N}\le\delta:=256^{-T}$.
Since $Z_j$ is fixed on the new layer, integrating $\dot{\mathcal Y}_{ji}$ gives
\begin{equation}\label{eq:keep-split}
 z_{j+1}:=\frac{Y_j(t_j)+\mathrm i Z_j}{2\beta_{j+1}},\qquad
 z_{j+1}\psi=(y_{j+1}+e_{j+1})\psi,\qquad
 \|e_{j+1}\|\le\sqrt M\,\delta ,
\end{equation}
where $e_{j+1,i}$ is minus the time average of $\Pi_{ji}A_i$.

\paragraph{The cost of noisy feedback.}
For $j\ge2$ we know $z_j\psi$, but the control uses only the real
part $Y_{j-1}/(2\beta_j)$. To supply the missing term add
$-\mathrm i\mathcal Y_j$, which annihilates the fresh layer at entry.
This gives
\[
 \mathcal Y_{j-1}-\mathrm i\mathcal Y_j
 =Y_{j-1}+Z_j-\mathrm i(Y_j-Z_{j-1})
 =2\beta_j(C-\mathrm iP),\qquad P=\frac{Y_j-Z_{j-1}}{2\beta_j}.
\]
Thus $(C-\mathrm iP(0))\psi=z_j\psi=(y_j+e_j)\psi$.
Apply~\eqref{eq:keep-conserve} with $\nu=C-y_j-e_j$.
Indeed $[P_i(t),A_i(t)]=0$ and $\dot P_i=r(2I-\Pi_{ji}-\Pi_{j-1,i})A_i$.
Using $\|A\|\le\sqrt M$ in~\eqref{eq:control-work} gives
\[
 L(t,y_j)-L_j=2(C-y_j,A(t)-A(0))
 =-4r\int_0^t\sum_i\operatorname{Im}\langle A_i(u)A_i(t)\rangle\,du
 +O(M\delta).
\]
A direct bound on the integral would be too large. This is where
the $B$ registers help. Conditional on a joint eigenvalue of the
commuting controls, the pulse factors over registers~\cite{Sin25}. Hence
$x_{ki}(u)$ and $x_{li}(t)$ commute for $k\ne l$, even at different
times in this pulse. Earlier pulses conjugate both by the same unitary.
Only diagonal terms contribute to the imaginary part, giving
\begin{equation}\label{eq:register-work}
 (B-1)\left|\sum_i\operatorname{Im}\langle A_i(u)A_i(t)\rangle\right|
 =\left|\frac1B\sum_{k,i}\operatorname{Im}
 \langle(x_k(u)-A(u))_i(x_k(t)-A(t))_i\rangle\right|
 \le\sqrt{J(u)J(t)} .
\end{equation}
By~\eqref{eq:stop-work} the expected cost of the integral including
$4r$ is at most $2r\E J(t_j)/(B-1)$. Apply \cref{lem:update} at $\lambda=1/2$
and use $J(t_j)\le L_{j+1}$. For $\theta=1-2r/(B-1)$, given the past,
\begin{equation}\label{eq:keep-step}
 \theta\,\E L_{j+1}+\tfrac12\E\|y_{j+1}-y_j\|^2\le L_j+O(M^2\delta).
\end{equation}
At $j=1$ the unread $Z_i$ are independent, symmetric by count
parity and of variance $r$. Apply \cref{lem:start-pulse} with
$\beta_1^2=\delta$, $G=\sum_i Z_iA_i$ and $F=-\sum_iD_i$.
Since $\E G^2\preceq rMI$ and both $F$ and the loss observable at
$sI$ have norm at most $M$, $L(t,sI)\le W+O(M^2\delta)$.
This bounds the right side of~\eqref{eq:loss-update} directly,
giving~\eqref{eq:keep-step} also at the first pulse.

\subsection{From movement to squared error}\label[subappendix]{subsec:keep-risk}

How low can the disagreement $J(t)$ fall? The worst-case analysis
needs only $L(t,y)\ge J(t)\ge0$, and for two registers zero is
possible. The Bell state $(\ket{00}+\ket{11})/\sqrt2$ gives identical
outcomes on the two qubits in either the $X$ or the $Z$ basis. At
$B=2$, $\mathcal J$ is the operator in~\cite{GMR19} up to scale.
For larger $B$, disagreement retains almost the whole single-register
uncertainty bound.

\begin{lemma}[Uncertainty across registers]\label[lemma]{lem:spread-floor}
For any Hermitian $S_i$ and $B\ge2$,
\[
  \left(1-\frac2B\right)v I\preceq
  \mathcal J,
  \qquad
  \lambda_{\min}(\mathcal J)\le\left(1-\frac1B\right)v .
\]
\end{lemma}
\begin{proof}
We adapt the product-vector argument of~\cite[Lemma~3.3]{JWX26},
keeping the variance at the maximizer to obtain a relative bound.
For a ground state $\psi$ of $\mathcal J$ choose a unit product vector
$\Phi=\bigotimes_a\phi_a$ maximizing $c=\operatorname{Re}\langle\Phi,\psi\rangle>0$.
Put $L(K)=\operatorname{Re}\langle\Phi,K\psi\rangle/c$.
If $H$ is a sum of one-register Hermitian operators, $e^{tH}\Phi$
is still a product vector, so $L(e^{tH})\le\langle e^{2tH}\rangle_\Phi^{1/2}$
with equality at zero. Comparing the first two derivatives there gives
\[
 L(H)=\langle H\rangle_\Phi,\qquad
 L(H^2)\le\langle H^2\rangle_\Phi+\Var_\Phi(H).
\]
Apply these to $D_i$ and $A_i$ respectively. Put
$s_{ai}=\langle S_i\rangle_{\phi_a}$ and $\bar s=B^{-1}\sum_a s_a$.
Independence in $\Phi$ gives
\[
 \lambda_{\min}(\mathcal J)=L(\mathcal J)
 \ge\langle\mathcal J\rangle_\Phi-\sum_i\Var_\Phi(A_i)
 =\frac{B-2}{B^2}\sum_{a,i}\Var_{\phi_a}(S_i)
   +\frac1B\sum_a\|s_a-\bar s\|^2 .
\]
For the upper bound evaluate $\mathcal J$ in $\tau^{\otimes B}$
for a minimizing $\tau$.
\end{proof}

We now sum the movement costs up to the random stopping step.
Freeze $y,L,e$ after stopping. We decide whether to run each pulse
before drawing its duration, so~\eqref{eq:keep-step} still holds. Sum with weights
$\theta^{j-1}$ and use $\theta^T\ge1-\gamma/8$ and \cref{lem:spread-floor} to get
\begin{equation}\label{eq:keep-displacement}
 \frac{7}{16T}\E\|y_{T+1}-sI\|^2
 \le\tfrac7{16}\sum_j\E\|y_{j+1}-y_j\|^2
 \le W-\theta^T(1-2/B)v+O(TM^2\delta).
\end{equation}

To turn this movement bound into a measurement, suppose the strength
first crosses the target at $\beta$. We cannot read $z_i=\mathrm i a_i/\beta$
as an observable, but the count $a_i^\dagger a_i/r$ gives
$|z_i|=\sqrt{a_i^\dagger a_i}/\beta$.
On each edge $2xy\le x^2+y^2$ gives
$z_i+z_i^\dagger\preceq |z_i|+|z_i^\dagger|
\preceq 2|z_i|+\sqrt r\,I/\beta$ since $\sqrt{m+1}-\sqrt m\le1$.
Replacing $z_i$ by $|z_i|$ in the squared error preserves
$z_i^\dagger z_i$ and costs at most $s_i\sqrt r/\beta$ in the cross term
since $s_i\ge0$. Clipping can only help. By~\eqref{eq:keep-split},
given the durations the expected squared error is at most
$\|(y_{T+1,i}+e_{T+1,i}-s_i I)\psi\|^2+s_i\sqrt r/\beta$.

The remaining risk is that we never cross. Without stopping,
$\E\beta_{T+1}^{-1/4}=2^T(2r^{-1/4})^T=2^{-T}$ since
$\E U^{-1/2}=2$.
No crossing implies $\beta_{T+1}<b_*$, so returning zero costs at
most $Mb_*^{1/4}2^{-T}$ by Markov's inequality. Allow $1/(4X)$ for
this and the counter tail by taking $c$ large, and $1/(4X)$ for finite
precision (\cref{par:counter-cost}). Summing and using~\eqref{eq:keep-displacement} gives
\begin{equation}\label{eq:count-risk}
 \E\|\widehat s-s\|^2\le O(T)(W-v+\gamma W)
 +\frac{\sqrt r}{b_*}\sum_i s_i+\frac1{2X}.
\end{equation}
For \cref{thm:keep} use $S_i=\bar R_i+I/2$ and undo the shift.
Then
$b_*=2\sqrt r MX$ bounds the readout term by $1/(2X)$.
At $\gamma=1$, $h=\lceil CT/\eta\rceil$ for large absolute $C$
gives risk at most $\eta V+1/X$ since $W=V/h$.
For $R_i\succeq0$ use $S_i=\bar R_i$ directly with the same $h,\gamma$
and $b_*=\min\{4\sqrt r/\eta,2\sqrt r MX\}$. Then
\begin{equation}\label{eq:fast-positive}
 \E\|\widehat b-b\|^2\le
 \tfrac{\eta}{2}V+\tfrac{\eta}{4}\sum_i b_i+1/X.
\end{equation}
Thus constant accuracy allows constant strength in the interval search.

\subsection{Circuits for retained measurements}\label[subappendix]{par:counter-cost}
For~\eqref{eq:keep-pulse} encode $a/\sqrt{rN}$ by a decrement
with amplitude $\sqrt{m/N}$, zero at zero and on invalid codes.
Add the adjoint with suitable phases for $Z,Y$. Select a register
uniformly, using two independent copy indices within it for $D_i$.
Pad the simulation normalization to a power of two by a controlled
amplitude. By \cref{lem:reusable-product,lem:clean-sim} this keeps it
$O(M(b_*\sqrt{rN}+b_*^2))$ and makes the scaled dyadic durations rational.
Two layers use $O(M\log(N+1)+\log(h/\gamma))$ qubits beyond data
and encoding space.

Round $U_j$ to dyadic cell midpoints. Before rounding,
$\beta_{j+1}=16^{-T}r^j\prod_{l\le j}U_l^2$ has partial derivatives
bounded by $2\cdot256^T$ and conditional density at most $1/(2x)$
at $x>0$ given the past. Thus the chance of coming within $\epsilon<b_*/2$
of the threshold at any step is $O(T\epsilon/b_*)$.
On matching schedules the integrated generators and estimates are
polynomially Lipschitz. By \cref{app:subsec-classical} inverse-polynomial
precision suffices. Allow $1/(16MX)$ for a stop or count mismatch
from rounding and simulation, and as much again for compression
below. On a match allow $1/(16MX)$ error per estimate.
Clipped squared errors are at most one and $2$-Lipschitz, costing
at most $1/(4X)$ in total.

\paragraph{Linear space for the probes.}
For the alarm tests in \cref{sec:general-st} at constant $\eta$, it
would be wasteful to reserve the maximum number of bits for every
counter. Compress each layer to totals below $P=N_M$ \emph{only in
the simulation}.
Let $Q$ project onto these totals in all layers.
The source $QH_j(I-Q)\psi(t)$ comes only from level $P$ in at most
two active layers. By the tail bound at $d=M$ and Duhamel, using
$QH_jQ$ costs vector error at most $T(1+2b_*\sqrt{rPM})2^{-P}$
including the omitted final tail, within the mismatch budget.
Store each layer as runs $1^{m_i}0$ padded with zeros to $M+P$ bits.
Scan reversibly for the indexed run and its length. On success
shift its first one out, appending a zero. The new length recovers
the old one for uncomputation. The adjoint raises in the projected
space. With $b_*$ constant, $N=O(\log X)$ and $P=O(M+\log X)$.
The scan, validity checks and shift use $\Ot(M)$ gates.
By~\eqref{eq:keep-pulse} simulation at inverse-polynomial error
uses $\Ot(M)$ indexed calls per pulse.

\subsection{A common uncertainty bound for mixed inputs}\label[subappendix]{subsec:interior}
Return to the chord through $b=(1/2,1/2)$ in \cref{fig:geometry}.
The pure state in \cref{fig:half-turn} can reach $(0,1)$ by a rotation.
A mixed qubit at the same point cannot, since rotations preserve
purity. At $h=1$ we can capture this difference in both feedback
bounds without estimating the spectrum. The example will also show
that the factor $1-2/B$ in \cref{lem:spread-floor} is sharp.

For spectral tests $S_i=R_i$, replace both $v$ and $v_1$ in
\cref{thm:l2-engine} by $v_*$ whenever for each $B\ge2$ a Hermitian
$K_B$ satisfies
\[
 K_B\preceq\mathcal J,\qquad [K_B,A_i]=[K_B,D_i]=0,\qquad
 \Tr(\omega^{\otimes B}K_B)\ge(1-2/B)v_* .
\]
Each retained pulse commutes with $K_B$, so $J(t)\ge(1-2/B)v_*$
at fixed durations even after entanglement. Shifts preserve
$\mathcal J$ and both commutations. On fresh inputs $S_i,S_i^2$
generate each replay unitary $U$, so $U^{\otimes B}$ commutes with
$K_B$. Thus $\tau=U\omega U^\dagger$ satisfies
$(1-1/B)V_\tau=\Tr(\tau^{\otimes B}\mathcal J)\ge(1-2/B)v_*$.
Let $B\to\infty$ and use concavity for mixtures.

Take all $N=d(d+1)/2$ real Pauli strings in dimension $d=2^n$,
scaled by $1/2$. These have an even number of $Y$ factors and
include the identity. At purity $p=\Tr(\omega^2)$ take
\[
 v_*=(N-dp)/4,\qquad V_\omega-v_*=
 \tfrac14\sum_{P\ \mathrm{nonreal}}\Tr(\omega P)^2 .
\]
Parseval gives $\sum_P\Tr(\omega P)^2=dp$. With
$A_P=B^{-1}\sum_aP^{(a)}$, sum over all Paulis to get
\[
 K_B=\tfrac14\Big(NI-\sum_P A_P^2\Big)\preceq\mathcal J,\qquad
 \Tr(\omega^{\otimes B}K_B)=v_*-\frac{d^2-dp}{4B}\ge(1-2/B)v_* .
\]
Indeed $\sum_P P\otimes P=d\,\mathrm{SWAP}$ gives
$B^2\sum_P A_P^2=Bd^2 I+d\sum_{a\ne b}\mathrm{SWAP}_{ab}$.
Each swap commutes with the register averages and has expectation $p$.
Diagonalizing $\omega$ makes every nonreal Pauli mean
zero, so $v_*$ is the exact minimum on the unitary orbit.
For $X/2,Z/2$ the excess is $\langle Y\rangle^2/4$.
At $b$ it vanishes for the mixed state with $\langle Y\rangle=0$.
For the pure state it is $1/8$, exactly the squared displacement
to $(0,1)$ after rescaling the observables.

The factor $1-2/B$ in \cref{lem:spread-floor} is sharp for these
lists at every even $B$. Symmetrize $B/2$ copies of $\sum_j\ket{jj}$.
The result is nonzero, every swap fixes it and every collective
nonreal Pauli annihilates it since $P^\top=-P$ for those strings.
Thus $\mathcal J$ has eigenvalue $(1-2/B)(N-d)/4$ there.
For $X,Z$ this is the collective-spin extremum of T\'oth~\cite[Thm.~2]{Toth07}.

%% file: sec_estimator.tex
\Needspace{8\baselineskip}
\section{Feedback on fresh inputs}\label[appendix]{sec:estimator}

With fresh inputs only the classical record connects one step to
the next. We can use a saved reading as often as we like, but every
use steers another measurement with the \emph{same} sampling error. Why not use each reading once and discard it? Even with exact
readings, the loss identity alone would then leave a constant error.

\begin{proposition}[How much reuse the loss argument needs]\label[proposition]{prop:reuse}
\resultmark[subsection]{Proposition}{Reuse in the ideal loss model}
In the fresh endpoint model~\eqref{eq:toy}, predict by linear combinations
of $b$ and past endpoints with fixed scalar coefficients. Let each endpoint
enter at most $d$ later predictions after expansion. For some unscaled
Paulis with $V_\omega-v=1$, there are moves preserving the chosen loss
at each step such that every endpoint average has squared drift at least $1/(d+1)$.
\end{proposition}
\begin{proof}
Color the steps backwards with $d+1$ colors, avoiding at each step
the colors of its at most $d$ later uses. Take pairwise anticommuting
$P_0,\ldots,P_{d+1}$ as in~\eqref{eq:sign-anticomm}. Test all but
$P_0$ on $\omega=(I+P_0)/2^n$, so $b=0$. At color $i$ rotate by
$\exp(\pi P_iP_0/4)$, replacing $P_0$ by $P_i$ in $\omega$ and giving
the Pauli mean vector $e_i$. By coloring the prediction has zero $i$th coordinate.
The rotation commutes with every other test, hence with the loss.
The maximum squared norm of the Pauli means is one by~\eqref{eq:sign-anticomm},
giving $V_\omega-v=1$.
Every average lies in the probability simplex on $d+1$ colors and
has squared norm at least $1/(d+1)$.
\end{proof}

For $d=1$ the two tests can be $X,Z$. Conversely, on $d+1$ steps
the ideal rule~\eqref{eq:toy} attains the bound, using the first
vector $d$ times. This is a limitation of the loss argument in the
endpoint model. We now allow reuse but limit its duration.

\Needspace{6\baselineskip}
\subsection{How to forget the first reading}\label[subappendix]{subsec:signed-lag}\label[subappendix]{lem:signed-lag}

We would like to retire the reading at the weakest coupling as we double
the strength. Why not start a new sum of drifts at each doubling,
using the previous average $a$ in place of $b$? The ideal prediction
at step $j$ of this new turn would be $ja-\sum_{0<k<j}r_k$.
Even if the first $s-1$ endpoints equal $b$, the last prediction
is $b+s(a-b)$. The same error has entered $s$ times.

In fact successive restarts can nearly double the error each time.
In the unscaled $X,Z$ disk put $v(t)=(\cos t,\sin t)$.
Take $b=v(0)$ and seed the first restart with a perturbed
baseline $a=b+(v(t)-b)/s$.
In the ideal endpoint model, after $s-1$ stationary
steps the last prediction is $v(t)$. A half-turn about this axis
preserves the loss and sends $b$ to $v(2t)$. The new average is
$b+(v(2t)-b)/s$, the same formula with twice the angle. The error ratio
$\|v(2t)-b\|/\|v(t)-b\|=2\cos(t/2)$ stays near two for any fixed
number of restarts if the initial angle is small enough.

We need to forget a reading without losing the progress made under
its influence. In place of the one sum of drifts in
\cref{subsec:accumulate}, keep several weighted sums. A sum can stop
changing and still count in the bound.
For $m$ positions let $m^{(j)}=m_{\sigma_j}$ be the measurement means
at step $j$ and $f_j=m^{(j)}-b$. Set $m^{(0)}=b$ and $f_0=0$, charging
all initial error to $y_0-b$. Give reading $k$ a column $p_k$ of weights.
Row $q$ of $\calF_j=\sum_{k\le j}p_k\otimes f_k$ then records one
weighted sum. The squared Frobenius norm of $\calF_j$ grows by
$2\langle p_j^\top\calF_{j-1},f_j\rangle+\|p_j\|^2\|f_j\|^2$.
To cancel the cross term using $w_j$ times~\eqref{eq:fresh-move}
at $c=b$, we want $w_j(\hat c_j-b)=-p_j^\top\calF_{j-1}$.
Replace $f_k$ by $y_k-b$ and choose $w_j$ to cancel the unknown $b$.
\begin{equation}\label{eq:affine-path}
 P_j=\sum_{k\le j}p_k,\quad K_{jk}=p_j^\top p_k,\quad
 w_j=-p_j^\top P_{j-1},\quad a_{jk}=-K_{jk}/w_j,\quad
 \hat c_j=\sum_{k<j}a_{jk}y_k .
\end{equation}
Since $\sum_{0\le k<j}a_{jk}=1$, constant readings give the same prediction.
Put $\Delta_j=\ell_{\sigma_j}(\hat c_j)-\ell_\omega(\hat c_j)$.
Only a cross term between reading error and later drift remains.
\begin{equation}\label{eq:unified-bound}
 \begin{aligned}
 \|\calF_j\|^2-\|\calF_{j-1}\|^2+(w_j-\|p_j\|^2)\|f_j\|^2
 &=w_j(V_\omega-V_{\sigma_j}+\Delta_j)\\
 &\quad-2\sum_{k<j}K_{jk}\langle f_j,y_k-m^{(k)}\rangle .
 \end{aligned}
\end{equation}

Two requirements now determine how we move $P$. To forget $y_0$,
we want $p_j\perp p_0$ after the first turn. To control the new drift
in~\eqref{eq:unified-bound}, we need $w_j>\|p_j\|^2$. Thus $P$ must
move from one coordinate to the next while losing squared length,
since
\[
 \|P_{j-1}\|^2-\|P_j\|^2=2w_j-\|p_j\|^2 .
\]
A straight segment between axes at equal radii starts losing length
but gains it back. A circle about the origin loses none. Instead,
starting at $(R,0)$, let the squared length fall by two for every
unit we move left or up. At $(x,y)$ this requires
\[
 R^2-x^2-y^2=2(R-x+y)
 \qquad\Longleftrightarrow\qquad
 (x-1)^2+(y+1)^2=(R-1)^2+1.
\]
Stop at $(2,R-2)$ and start the next arc on the next pair of axes.
The old coordinate stays frozen, so the proof keeps its drift
even after it ceases to affect the predictions.

This arc is the \emph{turn} of \cref{subsec:readout-guarantee}. For integers
$r\ge g\ge1$ and $0<\gamma\le1$ use $g$ turns of $s=256\lceil r/\gamma\rceil$ steps,
$T=gs$. Set $p_0=P_0=4r\mathbf e_0$.
Turn $q+1$ moves coordinates $q,q+1$ of $P$ from $(R,0)$ to
$(2,R-2)$ for $R=4r-2q$, leaving all others fixed. For
$qs<j\le(q+1)s$ put $p_j=P_j-P_{j-1}$ and
\begin{equation}\label{eq:rotation}
 \binom{(P_j)_q}{(P_j)_{q+1}}=
 \binom{1}{-1}
 +\frac1{1+t^2}
 \begin{pmatrix}1-t^2&-2t\\2t&1-t^2\end{pmatrix}
 \binom{R-1}{1},
 \qquad t=\frac{R-2}{R}\left(\frac js-q\right).
\end{equation}
The radius turns from $(R-1,1)$ to $(1,R-1)$ in angular steps
of $1/(2s)$ to $2/s$. Each increment moves left and up. The loss
in squared length is $2\|p_j\|_1$, so
\[
 w_j=\|p_j\|_1+\tfrac12\|p_j\|^2,\qquad
 r/s\lesssim\|p_j\|\le 2R/s\le1/32 .
\]
Thus $w_j\asymp\gamma$ and $\|p_j\|^2\le w_j/32$.

Now follow one reading down a column of $a$ (\cref{fig:prediction}).
In turn $q+1$, write $p_j=-h_j\mathbf e_q+l_j\mathbf e_{q+1}$ with
$h_j,l_j>0$. By~\eqref{eq:affine-path}, for $0<k<j$,
\[
 a_{jk}=\frac{1}{w_j}
 \begin{cases}
 -(h_jh_k+l_jl_k) & \text{if $k$ is in the same turn},\\
 h_j l_k          & \text{if $k$ is in the preceding turn},\\
 0                & \text{if $k$ is older}.
 \end{cases}
\]
Thus the sign changes once. A reading corrects its own turn, then
helps set the next baseline. The previous turn's $l_k$ sum to $R$. Only the factor $h_j/w_j$
changes with $j$, so all predictions in this turn use the \emph{same}
baseline. Starting at $\bar y_0=y_0$, the sum-to-one identity gives
\[
 \hat c_j=\bar y_q-\sum_{qs<k<j}\frac{K_{jk}}{w_j}(y_k-\bar y_q),
 \qquad
 \bar y_{q+1}=\sum_{qs<k\le(q+1)s}\frac{(p_k)_{q+1}}{R-2}y_k .
\]
This is the update in \cref{subsec:readout-guarantee}. Within a turn
$\lambda_{jk}=K_{jk}/w_j$ is positive and $O(\gamma)$, so
$\sum_{k<j}|a_{jk}|=1+2\sum_{qs<k<j}K_{jk}/w_j=O(s)$.

\input{fig_prediction}

The last row of $\calF_T$ receives only positive weights, all from
the final turn. Normalizing them gives the distribution we report and replay,
\begin{equation}\label{eq:rotation-sums}
 L=(P_T)_g=4r-2g\asymp r,\qquad
 \pi_j=(p_j)_g/L=O(1/s).
\end{equation}

With exact readings, $\Delta_j=0$ and $V_{\sigma_j}\ge v$, sum~\eqref{eq:unified-bound}
and keep just this row to get
\[
 L^2\left\|\sum_{j>0}\pi_j m^{(j)}-b\right\|^2
 \le \|\calF_T\|^2\le (V_\omega-v)\sum_{j>0}w_j
 \lesssim gr(V_\omega-v).
\]
Dividing by $L^2$ gives squared drift $O(g/r)(V_\omega-v)$.
Doublings contribute additively. For actual readings we must also bound the last
sum in~\eqref{eq:unified-bound}. Noise from step $k$ costs a factor
$1/u_k^2$ while the field at step $j$ supplies $u_j^2$. The zero
coefficients in \cref{fig:prediction} ensure $u_j^2/u_k^2\le4$ for
every term that remains when we double between turns.

\subsection{The experiment}\label[subappendix]{subsec:l2-engine}

Here and in \cref{sec:information} $m$ counts positions, $N$ counts probes
per position and $B$ counts independent shots at each positive step.
Parallel probes have strength $u/\sqrt N$ each, leaving the field fixed.
Write $Y_i$ for their sign sum divided by $\sqrt N$. The noise bound uses
\begin{equation}\label{eq:W-spins}
 W=V_\omega+\|b\|^2/N+m/X .
\end{equation}
With one spin, $V_\omega+\|b\|^2$ is the sum of second moments.
More probes bring $W$ closer to the variance, with slack $m/X$
for rounding. Only the proof uses a variance lower bound $v$ for
the input and all replays. For parallel probes the minimum over the
input's unitary orbit suffices.

\begin{protocolbox}{One run on fresh inputs}
Let $B=\lceil\Lambda s\rceil$, $B_0=sB$ and $B_j=B$ for $j>0$.
Let $u_j=2^{\lceil j/s\rceil}u_0$, so $u_*=2^g u_0$ on the final turn.
At each step take $B_j$ independent shots given the earlier record.
Use zero field or a saved readout (\cref{sec:sharp-training}) at $j=0$.
For $j>0$ use
\eqref{eq:affine-path} and field $-16u_j^2 Q(\hat c_j)/\gamma$
for one unit of time. With the observed sign vector $Y_{jl}$ on shot $l$ form
\[
 y_{ji}=\frac{d_{ji}}{2u_j B_j}\sum_{l=1}^{B_j}(Y_{jli}+D_{jli}'),
 \qquad
 \hat h=\sum_{j>0}\frac{\pi_j}{2u_* B}\sum_{l=1}^{B}Y_{jl}.
\]
Use $y_j$ for feedback and return $\hat h$ with the settings and
probabilities $\pi_j$ for replay. Set $d_{ji}=1$ except for initial
corrections $|d_{0i}|\le2$. Allow $N_{ji}$ signs at position $i$,
step $j$, fixed at entry. For each sign independently draw a uniform
cell midpoint in $[-1,1]$. Sum these and divide by $\sqrt{N_{ji}}$
to form $D'_{jli}$. Use mesh $2\tau_j/\sqrt{N_{ji}}$ with
$m\tau_j^2\le u_j^2 W$.
\end{protocolbox}

Only feedback uses offsets. They cut the squared cost of coupling a
sign of mean $\mu$ to common noise from order $|\mu|$ to $O(\mu^2)$,
up to rounding (\cref{subsec:reuse-certificate}). Given earlier steps,
the expected value of $y_j$ is $h^{(j)}=m^{(j)}+\beta_j$. At entry
$\beta_0=\E y_0-b$ includes any initial correction. Later $\beta_j$
is readout bias. The estimate $\hat h$ targets $\bar h=\sum_j\pi_j h^{(j)}$.
On the replay state the measurement means are $\bar m=\sum_j\pi_jm^{(j)}$.

\begin{proposition}[A run from an arbitrary first reading]\label[proposition]{cor:full-path}\label[proposition]{prop:feedback-rates}
\resultmark{Proposition}{Feedback from an arbitrary first reading}
Suppose the initial shots obey~\eqref{eq:noise-condition} with the
stated offsets and multipliers. Use parallel probes or a variant meeting
the requirements of \cref{subsec:shared-estimates}. Fix an absolute
constant in the bias bound~\eqref{eq:fresh-properties}. The noise and
replay constants must be independent of $u_*,r,g,\Lambda$.
Take $u_*^2\le c\gamma/r$ for a sufficiently small absolute $c$.
Then for $\Lambda$ sufficiently large in terms of the noise and
replay constants,
\begin{align}
 \max\{\E\|\bar m-b\|^2,\E\|\bar h-b\|^2\}
 &\lesssim (g/r)\big(V_\omega-v+\gamma W\big)+\|\beta_0\|^2 ,
 \label{eq:engine-guarantee}\\
 \Pr[|\hat h_i-\bar h_i|>\theta]
 &\le2\exp\big(-\Omega(Bs u_*^2\theta^2)\big).\label{eq:path-tail}
\end{align}
The implicit constant in~\eqref{eq:engine-guarantee} is absolute.
\end{proposition}

\Needspace{7\baselineskip}
\subsection{What the measurement must supply}\label[subappendix]{subsec:shared-estimates}

For $j>0$ put $e_j=V_{\sigma_j}-v+\|f_j\|^2$,
$E_j=W+\E e_j$ and $E_0=W$. Expectations include the preceding steps.
We isolate the assumptions here so we can change the probe
implementation later. First we need bounds on loss and bias, with $\|Z\|_{L^2}^2=\E\|Z\|^2$,
\begin{equation}\label{eq:fresh-properties}
 \Delta_j\le\gamma(W+e_j)/8,\qquad
 \|\beta_j\|_{L^2}^2\lesssim u_j^4 E_j .
\end{equation}
For parallel probes apply \cref{lem:conservation} to $N$ repetitions of each $R_i$ at
$u_j/\sqrt N$. The $N$ variances cancel the factor $1/N$ in the
field bound, giving $|\Delta_j|\le\gamma V_{\sigma_j}/16$.
Averaging the individually normalized readings gives
$|\beta_{ji}|\le u_j^2 q_i/(2N)$, where
$q_i=\Tr(\sigma_jR_i^2)\le1/4$ and
$\sum_i q_i\le V_{\sigma_j}+\|b+f_j\|^2$.

The next condition concerns dependence within one shot.
At each step including zero set $N_i=N_{ji}$. Let $\mu_{it}$ be
the mean of sign $t$ at position $i$ given the past and all other
signs in the shot. We require fixed numbers $d'_{it}$ such that
\begin{equation}\label{eq:noise-condition}
 \sum_{i,t}\E\big[(\mu_{it}-d_{it}')^2+\mu_{it}^2/N_i\big]\lesssim u_j^2 E_j .
\end{equation}
For one sign $d'=0$ suffices. With $N$ parallel spins take
$d_{it}'=\sin(2u_jb_i/\sqrt N)$. Apply \cref{lem:conservation}
at $u_j/\sqrt N$ with centers $b_i$ and zero, respectively.
After summing over spins the two terms use
$\sum_i\Tr(\sigma_j(R_i-b_iI)^2)\le v+e_j$ and $\sum_i q_i/N$ for $j>0$.

To substitute another measurement, verify~\eqref{eq:fresh-properties}
for $j>0$, \eqref{eq:noise-condition} for $j\ge0$, a uniform sub-Gaussian
bound on final $Y_i$ given the past, and the hypotheses of \cref{lem:feedback-noise}.
Shots are independent given earlier steps. Each $j>0$ uses
\eqref{eq:fresh-move} with its own loss and replay but common
$b,W,v$ and input variance bound $V_\omega$. Subject to
\cref{lem:feedback-noise}, allow any strength per turn up to $u_*$,
equal to $u_*$ on the last, including a jump after the first reading.

\begin{proof}[Proof of \cref{cor:full-path}]
Let $\epsilon_j=\sum_{k<j}a_{jk}(y_k-h^{(k)})$ be the sampling error
in the prediction. Set $A=\E\|\calF_T\|^2$, $D=sW+\sum_{j>0}E_j$.
For any fixed $\delta_0>0$, \cref{sec:information} gives, for $C$ large enough,
\begin{equation}\label{eq:row-noise}
 \mathcal N:=2\Big|\sum_{j>0} w_j\E\langle f_j,\epsilon_j\rangle\Big|
 \le\delta_0(A+\gamma^2 D).
\end{equation}
This avoids a factor $1/u_0$ from the first reading.
To finish, separate the bias from the centered noise in
\eqref{eq:unified-bound}. The initial bias contributes $-2\langle\E \calF_T,p_0\otimes\beta_0\rangle
\le A/4+64r^2\|\beta_0\|^2$. For $j>k>0$ the bias costs
$O(\gamma^2u_*^2(E_j+E_k))$ per pair by Cauchy--Schwarz and
\eqref{eq:fresh-properties}. Each index has $O(s)$ neighbors.
Sum~\eqref{eq:unified-bound} using $\|p_j\|^2\le w_j/32$ to obtain
\[
 \tfrac34\Big(A+\sum_{j>0}w_j\E e_j\Big)
 \le\sum_{j>0}w_j(V_\omega-v+\gamma W/8)
   +\mathcal N+64r^2\|\beta_0\|^2+O(\gamma^2s u_*^2D).
\]
Since $D=(s+T)W+\sum_{j>0}\E e_j$, $w_j\asymp\gamma$ and
$s u_*^2=O(c)$, small $c,\delta_0$ let us absorb the terms in
$A$ and $\sum_j\E e_j$. Since $\gamma^2(s+T)W=O(gr\gamma W)$, we get
\[
 A+\gamma\sum_{j>0}\E e_j+\gamma^2D\lesssim
 gr(V_\omega-v+\gamma W)+r^2\|\beta_0\|^2 .
\]
The last row gives $L^2\E\|\bar m-b\|^2\le A$. Jensen,
\eqref{eq:rotation-sums} and~\eqref{eq:fresh-properties} give
$r^2\E\|\bar h-\bar m\|^2\lesssim r^2u_*^4D/s\lesssim\gamma^2 D$,
which also controls the expected readout as required in~\eqref{eq:engine-guarantee}.

For~\eqref{eq:path-tail} center each shot given its past. The weighted
conditional means sum to $\bar h_i$, itself random, and the squared weights sum
to $O(1/(Bsu_*^2))$. Thus we can iterate conditional moment bounds and apply Chernoff
once $Y_i$ is uniformly sub-Gaussian. For one spin this follows from boundedness.
For~$N$~spins put $Y^\circ=\sum Y/\sqrt N$
and $M_t=\langle e^{aY^\circ}\rangle_t$. Differentiating and conjugating
$H$ by $e^{aY^\circ/2}$ gives
$|\dot M_t|\le u\sqrt N\,|\sinh(a/\sqrt N)| M_t$, since only these
$N$ couplings fail to commute. With $M_0\le e^{a^2/2}$ and $a=\pm x/2$
for $1\le x\le\sqrt N$ this gives
$\Pr[|Y_i|>x]\le 2e^{-3x^2/8+u x}$, hence the bound after centering.
\end{proof}

\begin{proof}[Proof of the fresh bound in \cref{thm:l2-engine}]\phantomsection\label[subappendix]{subsec:full-proof}
Use~\eqref{eq:W-spins} with $m=M$ and $N=1$ or the least power of
four at least $X$. Set $g=\lceil2\log_2 X\rceil$,
$r=\lceil C' g/\eta\rceil$ with $C',\Lambda$ large constants,
$u_*$ a power of two with $u_*^2\asymp\gamma/r$ as above and
$\tau_j=u_j/2^{\lceil\log_2 X\rceil}$.

Start with zero field. By \cref{lem:unread} the replay generator
is $u_0G$ with independent normalized sums of fair signs as
coefficients of $R_i$. Thus $\E G^2=\sum_iR_i^2\preceq MI/4$.
By~\eqref{eq:cold-start} the actual initial replay satisfies
$|\Tr((\sigma_0-\omega)A)|\le Mu_0^2\opnorm A/2$.
Apply this to $(R_i-b_i I)^2$ and $R_i$. Since $u_0\le u_*/X^2$,
the centered second moments sum to at most $V_\omega+O(M^2u_0^2)=O(W)$,
giving~\eqref{eq:noise-condition}.
Including the readout bias gives
$\|\beta_0\|^2\lesssim M^3u_0^4\lesssim\gamma W/r$.

The $sB$ initial and $gsB$ subsequent shots use
$O(gs^2)=O((\gamma\eta)^{-2}\log^3 X)$ copies.
Apply~\eqref{eq:engine-guarantee} and~\eqref{eq:path-tail} with
$Bs u_*^2\eta=\Omega(r\eta/\gamma)$, allowing $O(u_*^2)$ per
coordinate for $\bar h-\bar m$. This gives~\eqref{eq:replay-guarantee}
with $\hat m=\hat h$. Replay a draw from $\pi$ as in \cref{lem:unread}
and forget the setting.
\end{proof}

%% file: fig_prediction.tex
\begin{comparison}\figurehere
\includegraphics[width=.94\linewidth]{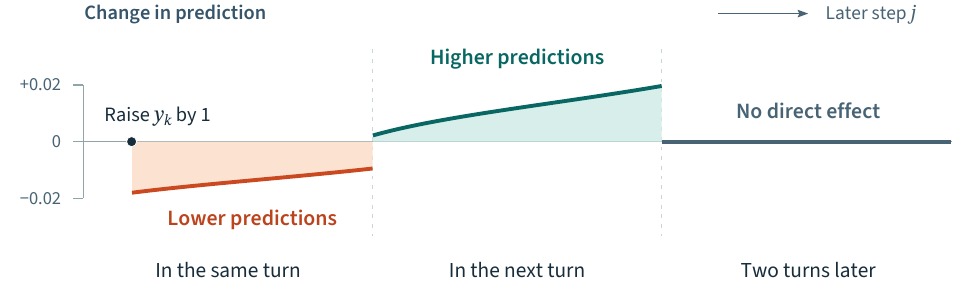}
\caption{Raise one entry of $y_k$ by one, holding every other reading
fixed. The change $a_{jk}$ in prediction $j$ is first negative, then
positive, then zero. Subsequent readings can still carry an indirect
effect. Here $k=128$, $r=g=3$ and $\gamma=1$.}
\label{fig:prediction}
\end{comparison}

%% file: sec_information.tex
\Needspace{7\baselineskip}
\section{How much noise can feedback reveal?}\label[appendix]{sec:information}

The first reading can be much noisier than the signal. It remains
useful if this noise has little correlation with the later drifts it
helps produce. Centering alone cannot prove this. Even the probe
identity~\eqref{eq:amplitude} can fail after one use. For example,
$U=e^{-\mathrm i\pi Y_1 Z_2/4}$ fixes $Y_1$ but
$U^\dagger Z_1 U=-X_1 Z_2$. On $U\ket{++}$ we have
$\langle Y_1^2\rangle=1$ yet $-\operatorname{Im}\langle Z_1Y_1\rangle
=\langle X_1\rangle=0$.

Instead, a correlation would let an observer predict earlier noise
from a later measurement, as in adaptive data analysis~\cite{DFHPRR15,BNSSSU16,RZ16,XR17}.
Give the observer the input state and one fresh replay of each pulse,
but hide the training record and the fields. A known field would let
the observer simulate its replay without learning anything new. To bound~\eqref{eq:row-noise}
we first isolate the part of the noise worth predicting. We then ask
how much a replay can teach the observer about that noise.

\subsection{Separating the noise}\label[subappendix]{subsec:reuse-certificate}

A sign $Y$ of mean $\mu$ must disagree with a fair sign with probability
at least $|\mu|/2$. This makes a direct comparison expensive. Dividing
by strength $u$ gives a squared error of order $|\mu|/u^2$ even under
the best coupling. The offset in \cref{subsec:l2-engine} lets us move
\emph{every} reading a little instead (\cref{fig:offset}).

\begin{comparison}\figurehere
\includegraphics[width=.932\linewidth]{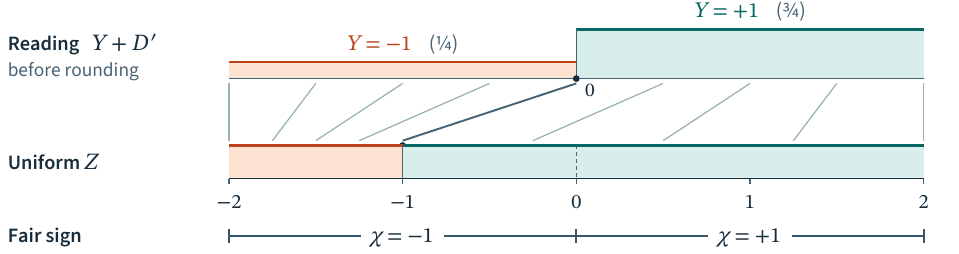}
\caption{For $\mu=1/2$ the two halves of the density of $Y+D'$ have masses
$1/4$ and $3/4$. Give them these fractions of the width to get a uniform
$Z$. The observed sign $Y$ changes at $Z=-1$ and the fair sign $\chi$
at $Z=0$.}
\label{fig:offset}
\end{comparison}

Fix the input and the entry record. Reveal the signs within each shot
in order, averaging out private choices such as the circuit in a mixture.
Let $\mu$ be the mean of the next sign $Y$ given earlier shots and the
signs revealed so far. For independent $D'$ uniform on $[-1,1]$, set
\[
 Z=Y+(1+\mu Y)D'-\mu,\qquad |Y+D'-Z|\le2|\mu|.
\]
The two intervals meet at $-2\mu$ and have lengths $2(1\pm\mu)$
proportional to their probabilities. Thus $Z$ is uniform on $[-2,2]$ whatever the past.
The boundary for $Y$ is $-2\mu$ while that for the fair sign of
$Z$ is zero. In the proof we can draw independent $Z$'s first,
recover $Y$ from the interval, invert on that interval for $D'$ and round
to the midpoint $D'_\tau$ used for feedback. The algorithm never needs $\mu$.

At step $k$ and position $i$, index the $N_i=N_{ki}$ signs on each of $B_k$
shots by a single index $l$. Put $\chi_{kli}=\operatorname{sign}Z_{kli}$.
Using the coefficients of the actual update, write
\begin{equation}\label{eq:reuse-decomp}
 y_k=b+f_k+\beta_k+n_k+z_k,\qquad
 n_{ki}=\sum_{l=1}^{B_kN_i}c_{kli}\chi_{kli},\qquad
 c_{kli}=\frac{d_{ki}|Z_{kli}|}{2u_kB_k\sqrt{N_i}} .
\end{equation}
Both $n_k$ and the remainder $z_k$ are centered given earlier steps.
The large factor $1/u_k$ survives only in the fair-sign term $n_k$, since
\begin{equation}\label{eq:common-coupling}
 Y+D'_\tau-Z=\mu-\mu YD'+(D'_\tau-D'),\qquad
 \sqrt{B_k}\|z_k\|_{L^2}\lesssim\sqrt{E_k}.
\end{equation}
To prove the bound, center each shot's discrepancy given earlier steps.
From $\mu$ subtract $d'_{it}$ of~\eqref{eq:noise-condition} before centering,
where $t$ counts signs within the shot. The squared normalized sum over
$t$ is at most the sum of squares. For $\mu YD'$,
given the history and the shot's signs the offsets are independent
and centered, so each square gets a factor $1/N_i$. These are the
two terms in~\eqref{eq:noise-condition}, with conditional Jensen
allowing a prefix in place of all other signs. Rounding costs at
most $\tau_k$ per normalized sum. Use $m\tau_k^2\le u_k^2 W$, multiply
by $d_{ki}/(2u_k)$ and average over shots.

For $k\ge j$ the drift $f_j$ is fixed before noise $k$ is drawn.
Those terms have mean zero. Use $w_ja_{jk}=-K_{jk}$ for $k<j$ and
complete the sum over all $j,k$ to obtain
\[
 \mathcal N=2\Big|\E\Big\langle \calF_T,\sum_k p_k\otimes(n_k+z_k)\Big\rangle\Big|.
\]
The remainders are martingale
differences, so by orthogonality and
$\sum_k\|p_k\|^2 E_k/B_k\lesssim \gamma^2 D/B$, they cost
$O(\gamma\sqrt{AD/B})$. This leaves
$\mathcal C=|\E\langle \calF_T,\sum_k p_k\otimes n_k\rangle|$.

Why keep this correlation intact? For unit initial multipliers,
$\E Z^2=4/3$ and $B_0=sB$ give
\[
 \E\|p_0\otimes n_0\|^2
 = \frac{16r^2 m}{3u_0^2sB}
 \asymp \frac{\gamma^2m}{\Lambda u_0^2}.
\]
At $u_*^2\asymp1/s$, $u_0=2^{-g}u_*$ and $D\asymp gsm$, this
is of order $4^g/(\Lambda g)$ times the budget $\gamma^2D$.
Cauchy--Schwarz on the two factors would miss the compensating
$u_j^2$ in the field.

\subsection{Predicting the noise from one replay per step}\label[subappendix]{sec:cmi-refinement}\label[subappendix]{subsec:feedback-block}

Fix the schedule, multipliers, spin counts and types of replay at entry.
Generate training from the independent $Z$'s. At each $j>0$, run
one replay $\mathsf B_j$ at the trained settings on a fresh input.
Draw its stopping time independently of training and all other stops. Its state depends only on entry data,
training through step $j-1$ and this stop. These replays are for the proof.

Give the observer the stops and magnitudes $|Z_{kli}|$. We call these
the \emph{public data}. Given these data the signs $\chi_a$,
$a=(k,l,i)$, are independent and fair. With the signs we could recover
all readings and fields. Write $\E_\chi$ for averaging over signs at
fixed public data and $\E$ for the full average.

Given the public data and signs, the replays are in a product state
$\tau_\chi$. Averaging marginal $j$ over its stop gives $\sigma_j$.
If we include probes, extend the tests by identity and let $\sigma_j$
include the probes. As in \cref{subsec:readout-guarantee}, the observer
can estimate drift. We require fixed Hermitian tests $T_{ji}$ with
$f_{ji}=\Tr(\sigma_jT_{ji})$ and $\sum_i\E\Tr(\sigma_jT_{ji}^2)\lesssim E_j$.
We use these tests separately, so they need not commute.

\begin{lemma}[Feedback from saved observations]\label[lemma]{lem:feedback-noise}
Assume the product replays, drift identities and second moments above
and the readout conditions of \cref{subsec:shared-estimates}. Take the parameters of
\mbox{\cref{cor:full-path}}, in particular
$\Lambda\ge1$ and $s u_*^2=O(1)$. Use nondecreasing scales
$0<\xi_j\le u_j$ with $\xi_j\le2\xi_k$ whenever $k<j$ and $K_{jk}\ne0$.
Take $\xi_j=u_j$ throughout, except
for a jump ($u_1>2u_0$) when all $\xi_j=u_0$.

At each $j>0$ the replay may evolve to a uniform stop in $[0,1]$ under
$H_j^0+(32\xi_j^2/\gamma)\hat c_j\cdot T_j$ up to a scalar, with
input and $H_j^0$ fixed at entry. Otherwise require its Holevo
information in nats, evaluated at fixed public data before averaging,
to satisfy
\begin{equation}\label{eq:pauli-rank-moment}
 \E I(\chi:\mathsf B_j)\lesssim\xi_j^2 E_j .
\end{equation}
Under this condition the correlation satisfies
\begin{equation}\label{eq:shared-correlation}
 \mathcal C\lesssim\gamma\sqrt{(A+\gamma^2 D)D/\Lambda} ,
\end{equation}
where the constant may depend on the constants in the hypotheses.
\end{lemma}

For parallel probes include the probes in the replay and use
$T_{ji}=R_i-b_iI$, of total second moment at most $v+e_j$.
Expanding $-16u_j^2 Q(\hat c_j)/\gamma$ gives the required linear
dependence on $\hat c_j$. Single-slot doublings use these logical
probes even under compression. For multiple slots or a jump we use
\eqref{eq:pauli-rank-moment}. Either way, sufficiently
large $\Lambda$ gives~\eqref{eq:row-noise}.

\Needspace{7\baselineskip}
\subsection{The cost of predicting a sign}\label[subappendix]{subsec:gain}

Suppose all products $\chi_1\chi_a$ were known. One more bit,
$\chi_1$, would reveal \emph{every} sign. So we cannot simply bound
the improvement in predicting individual signs by the number of new
bits. Instead, give the observer a weak record of \emph{each} sign
before any replays. In the example, these records would already help
identify the common sign. We will see that they leave a constant
fraction of our correlation unexplained, while making the improvement
from a replay easier to bound.

Draw one common $h\in(0,1)$ independently with density $3h^2$.
This choice lets us match the two bounds in~\eqref{eq:bridge-integral}
by Cauchy--Schwarz.
Give the observer $h$ and one qubit per sign $\chi_a=\pm1$, with
a smaller overlap for a larger $h$. The states are
\[
 \phi_\pm=c\ket0\pm d\ket1,\qquad c,d>0,\quad
 c^2+d^2=1,\quad c^2-d^2=e^{-2h}.
\]
Let $\rho_\chi$ denote the records and first $j$ replays, and
$\rho=\E_\chi\rho_\chi$. Guess the whole string by the square-root
measurement, also called the pretty good measurement~\cite{GPSTW26}. For prior $p_s=\Pr(\chi=s)$ its effects
on the support of $\rho$ are $E_s=p_s\rho^{-1/2}\rho_s\rho^{-1/2}$.
Write $\tilde\chi$ for the guess. Only the observer uses this measurement, which may depend on the
unknown input. We will use the same guess to predict earlier signs
and the field they helped choose.

\begin{lemma}[What one replay can teach]\label[lemma]{lem:gain}
For a real target $x(\chi)$, score the guess by
\[
 V_j(x)=\tfrac12\E\big(x(\chi)-x(\tilde\chi)\big)^2,\qquad
 \Gamma_j(x)=V_{j-1}(x)-V_j(x).
\]
At fixed public data, averaging over $h$, signs and guesses gives
positive semidefinite quadratic forms $V_j,\Gamma_j$ with $V_j(x)\le\E_\chi x^2$.
Sum over coordinates for vectors. Write $G_j=\sum_a\Gamma_j(\chi_a)$,
twice the drop in expected Hamming distance.

In the bounds below use the same symbols for the forms averaged
over public data, including the new stop. For $n=\sum_a d_a\chi_a$ and Hermitian $Q$ on the first $r$
replays, allowing both coefficients and test to depend on public data, we have
\begin{align}
 |\E n\Tr(\tau_\chi Q)|^2
 &\lesssim\E\Tr(\tau_\chi Q^2)\sum_{j\le r}\Gamma_j(n).
 \label{eq:information-rademacher}\\
 G_j&\lesssim\E I(\chi:\mathsf B_j),\qquad
 G_j\lesssim|\lambda|\sqrt{E_j\Gamma_j(x)}
 \quad\text{for a uniform stop with field $\lambda x\cdot T_j$.}
 \label{eq:entropy-prediction}
\end{align}
For the field bound, fix the input and remaining generator as in
\cref{lem:feedback-noise}. The new uniform stop is independent of the
signs, magnitudes and earlier stops. These determine $x$ and $y$
before the new stop is drawn. A Hermitian test $U$ on the new replay
may use the public data, including this stop. If its mean conditional
on the signs, magnitudes and earlier stops is $y$, then
$V_j(x+y)\le V_{j-1}(x)+\E\Tr(\tau_\chi(U-yI)^2)$.
\end{lemma}

Inequality~\eqref{eq:information-rademacher} says how
much the observer must learn to account for a correlation. The two
bounds in~\eqref{eq:entropy-prediction} limit how much a replay can
teach. Crucially, the second bound charges only the gain on the
\emph{unknown part} of the field. The field itself may be large.
We prove \cref{lem:gain} in \cref{subsec:information-rate}.

\begin{proof}[Proof of \cref{lem:feedback-noise}]
On replay $j$, $\mathsf U_j=p_j\otimes T_j$ estimates $p_j\otimes f_j$
after averaging the stop, with total variance
$L_j=\|p_j\|^2\sum_i\E\Var_{\sigma_j}(T_{ji})$.
Given signs and magnitudes, $\mathsf Y=\sum_{j>0}\mathsf U_j$
has mean $\calF_T$ and the variances add. Averaging over both gives second moment $A+\sum_j L_j\lesssim A+\gamma^2D$.

We must compare this second moment with what the observer learns
about the noise. For row $q$ let $S_q=\{k:p_{kq}\ne0\}$, $r_q=\max S_q$ and
$n[q]=\sum_{k\in S_q}p_{kq}n_k$. Let
$R_j=\sum_{q:j\le r_q}\Gamma_j(n[q])$. Row $q$ of $\mathsf Y$ uses
only replays through $r_q$. Pair it with $n[q]$ entry by entry.
By~\eqref{eq:information-rademacher} and Cauchy--Schwarz,
$\mathcal C^2\lesssim(A+\gamma^2D)\sum_j R_j$.
We bound $R_j$ for one replay.

Steps sharing a row have nonzero inner product by the signs of
their increments. Thus for $k\in S_q$ and $j\le r_q$,
$\xi_j\le\xi_{r_q}\le2\xi_k$. In $n[q]$ the squared coefficients
of the signs at position $i$ total at most
\[
 \sum_{k\in S_q,l}p_{kq}^2 c_{kli}^2
 \le\frac{16}{\xi_j^2}\sum_{k\in S_q}\frac{p_{kq}^2}{B_k}
 \lesssim\frac{\gamma^2}{\Lambda\xi_j^2}.
\]
Indeed~\eqref{eq:reuse-decomp} gives $\sum_l c_{kli}^2\le4/(u_k^2B_k)$.
A row meets at most two turns of $s$ steps with $\|p_k\|=O(\gamma)$
and $B\ge\Lambda s$. The larger $\|p_0\|=O(s\gamma)$ is offset by
$B_0=sB$.

At fixed public data Cauchy--Schwarz in the gain form gives
$\Gamma_j(\sum_a d_a\chi_a)\le(\sum_a d_a^2)\sum_a\Gamma_j(\chi_a)$
on these signs. Each sign belongs to at most two rows. Sum this
bound and then average over public data. For constants $C_0,C_1$,
\begin{equation}\label{eq:block-length}
 \Lambda R_j\le C_0\gamma^2 G_j/\xi_j^2
 \le C_1\gamma^2 E_j+\tfrac16\Gamma_j(\hat c_j).
\end{equation}
Only the first inequality is needed pointwise. The second
uses~\eqref{eq:entropy-prediction} after averaging the stop. Apply
\eqref{eq:pauli-rank-moment} or, for $\lambda=32\xi_j^2/\gamma$,
Young's inequality on $O(\gamma\sqrt{E_j\Gamma_j(\hat c_j)})$.

\phantomsection\label[subappendix]{subsec:sum-gains}The last term appears to
bring us back to the problem of noisy feedback. But the field uses
only the prefix $k<j$ of each row. Completing that row leaves its
gain unchanged. At fixed public data the signs from
$k\ge j$ have yet to affect any replay through $j$. Their records
factor out of both square-root measurements, so
$\Gamma_j(\chi_{kli})=0$ for $k\ge j$. Positivity makes every
cross term with these signs vanish too.

Set $d_k=z_k+\mathbf1_{k>0}\beta_k$. Drop the fixed $b+a_{j0}\beta_0$
in~\eqref{eq:affine-path} and use~\eqref{eq:reuse-decomp} to get
\[
 \Gamma_j(\hat c_j)=\Gamma_j\left(
 \sum_{k<j}a_{jk}d_k-\frac{p_j^\top \calF_{j-1}}{w_j}
 -\frac1{w_j}\sum_q p_{jq}n[q]\right).
\]
Since $\|p_j\|\le w_j$, the last term alone has gain at most $R_j$.
Bound the gain of the sum by three times the sum of gains. This
costs at most $R_j/2$ for the noise on the right of~\eqref{eq:block-length}.
Absorb it using $\Lambda\ge1$ to get
\[
 \Lambda R_j\lesssim\gamma^2 E_j+
 \Gamma_j\left(\sum_{k<j}a_{jk}d_k\right)+\Gamma_j(\calF_{j-1}).
\]

For the term involving $d_k$, each prediction uses $O(s)$ readings with
$|a_{jk}|\lesssim\|p_k\|$, and $\sum_{j>k}\Gamma_j(d_k)$ telescopes
to at most $\|d_k\|_{L^2}^2$. Thus the cost is
$O(s\sum_k\|p_k\|^2\|d_k\|_{L^2}^2)\lesssim\gamma^2D$
by~\eqref{eq:fresh-properties} and~\eqref{eq:common-coupling}
since $B\ge s$ and $su_*^2=O(1)$.

The gains for $\calF_{j-1}$ do not telescope because the target changes.
To keep half the gain while advancing to $\calF_j$, write $\calF_j$ as
the midpoint of $\calF_{j-1}$ and $2\calF_j-\calF_{j-1}$. The second target
doubles precisely the increment estimated by $\mathsf U_j$.
By convexity and the last part of \cref{lem:gain},
\[
 2V_j(\calF_j)\le V_j(\calF_{j-1})+V_j(2\calF_j-\calF_{j-1})
 \le2V_{j-1}(\calF_{j-1})-\Gamma_j(\calF_{j-1})+4L_j .
\]
Since $\calF_0=0$, $\sum_j\Gamma_j(\calF_{j-1})\le4\sum_jL_j\lesssim\gamma^2D$.
Summing gives $\sum_jR_j\lesssim\gamma^2D/\Lambda$,
proving~\eqref{eq:shared-correlation}.
Together with the remainder bound this gives~\eqref{eq:row-noise}
for sufficiently large $\Lambda$.
\end{proof}

\subsection{One entropy calculation for both gains}\label[subappendix]{subsec:information-rate}
\begin{proof}[Proof of \cref{lem:gain}]
Let $\mathsf A$ be the records and first $j-1$ replays.
At fixed public data these are independent of $\mathsf B_j$ given
$\chi$. The extra information in the new replay, in nats, is
\[
 I_j(h)=I(\chi:\mathsf B_j\mid\mathsf A)
 =S(\mathsf A\mathsf B_j)-S(\mathsf A)-\E_\chi S(\mathsf B_j\mid\chi).
\]
Consider one fair sign $s$, one record $\phi_s$ and a replay
$\cos(\pi t/2)\ket0+s\sin(\pi t/2)\ket1$. The record states have
overlap $e^{-2h}$. After adding the replay the overlap becomes
$e^{-2h}\cos(\pi t)$. An equal mixture of two pure states of real
overlap $z$ has eigenvalues $(1\pm z)/2$. At small $t$, the
information gained therefore falls from $\Theta(t^2\log(1/t))$
without a record to $O_h(t^2)$ for fixed $h>0$. The difference is
that both eigenvalues now start positive.

\begin{comparison}\figurehere
\includegraphics[width=.48\linewidth]{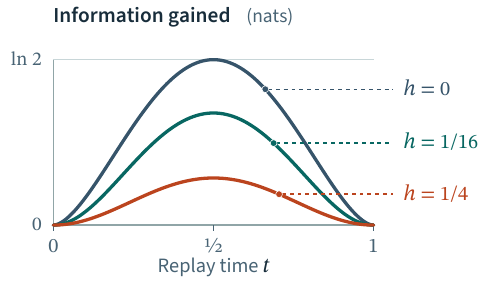}
\caption{Information added by one replay. Halfway through, the two
replay states are orthogonal. At the end they agree up to phase.
A stronger prior record leaves less to learn at every time. At $h=0$
the record is the same for both signs.}
\label{fig:information}
\end{comparison}

Write $I_j(h,t)$ when the new replay stops at time $t$.
For field $\lambda x\cdot T_j$ we claim
\begin{equation}\label{eq:bridge-integral}
 G_j\ \lesssim\ \int_0^1 h\,\E I_j(h)\,dh
 \ \lesssim\ |\lambda|\sqrt{E_j\Gamma_j(x)} .
\end{equation}
Differentiate the same quantity in two ways. Strengthening the
records by varying $h$ bounds the gain on the signs. Varying the
replay time bounds the information by the gain on the field coefficients.
An already known field would merely rotate the replay.
To relate the two derivatives, we use the same least-squares predictor
with weight $\sin^2\theta$.
Averaging uniformly in the weight gives the logarithm in entropy.
Averaging uniformly in the angle gives the inverse square root in the
guessing measurement.

What counts as a predictor? Suppose the first replay reveals
$s=\chi_i$ exactly. With $r=1$, $n=s$ and $Q$ its sign test, the
left side of~\eqref{eq:information-rademacher} is one. The record
alone must leave some error. Yet
$L=\bigl(\begin{smallmatrix}0&c/d\\d/c&0\end{smallmatrix}\bigr)$
satisfies $L\phi_s=s\phi_s$ for both signs. Fitting both $P$ and $P^\dagger$
rules this out, since then $\bra{\phi_-}P\ket{\phi_+}$ would
equal both $e^{-2h}$ and $-e^{-2h}$.

Fit $x(\chi)$ with both $P$ and $P^\dagger$, giving them
weights $a^2,b^2$. Here $a=\sin\theta$, $b=\cos\theta$ and
\mbox{$0<\theta<\pi/2$}. At fixed $h$ put $M_x=\E_\chi x\rho_\chi$.
For pairs use the real inner product
$\langle U,V\rangle=\operatorname{Re}\E_\chi
\sum_{\ell=1}^2\Tr(\rho_\chi U_\ell^\dagger V_\ell)$, identifying
pairs of zero norm with zero. Write $J_\theta(P)=(aP,bP^\dagger)$. Project the target
$J_\theta(xI)$ onto the real subspace of pairs $J_\theta(P)$
where $P$ may act on the available systems but cannot depend
on the hidden $\chi$. The squared distance is
$\E_\chi x^2-2\operatorname{Re}\Tr(M_xP)+
\Tr\rho(a^2P^\dagger P+b^2PP^\dagger)$.
Setting the first variation to zero gives
(cf.~\cite[Eq.~(31)]{ZYS26})
\begin{equation}\label{eq:prediction-normal}
 a^2P\rho+b^2\rho P=M_x,\qquad
 \|J_\theta(xI)-J_\theta(P)\|^2=\E_\chi x^2-\Tr(M_xP).
\end{equation}

If the states are diagonal, the $m$th diagonal entry of $P$
is $(M_x)_{mm}/\rho_{mm}=\E[x\mid m]$ on the support, regardless
of $\theta$. With just one record $\phi_s$ and no replay,
$\rho=\operatorname{diag}(c^2,d^2)$
and $M_s=cdX$. Now it is the \emph{off-diagonal} entries that matter.
For example $P_{01}=cd/(a^2d^2+b^2c^2)$. Equal weights give $P=2cdX$.
As $a^2$ goes to one, $P$ approaches the exact one-sided fit $L$.

We can now see what the two averages do. In an eigenbasis of $\rho$,
\eqref{eq:prediction-normal} gives $P_{ml}=(M_x)_{ml}/(a^2q_l+b^2q_m)$
on the support and zero elsewhere. Average in $v=a^2$.
\[
 (q_m-q_l)\int_0^1\frac{dv}{v q_l+(1-v)q_m}=\ln q_m-\ln q_l,
 \qquad \int_0^1[\rho,P]\,dv=[\ln\rho,M_x].
\]
For $h>0$ the product records are linearly independent, so the
conditional supports form a direct sum. Each has fixed rank under the conditional
unitaries. Work on the positive spectrum.
For $\dot\rho_\chi=x[K,\rho_\chi]$ with $K^\dagger=-K$, we get
$\frac{d}{dt}S(\rho)=-\Tr([K,M_x]\ln\rho)
=\int_0^1\operatorname{Re}\Tr\rho[P,K]\,dv$.
The angle lets us convert this uniform $v$ average into an inner
product. For $J'_\theta(K)=(bK,aK)$,
\[
 \langle J_\theta(P),J'_\theta(K)\rangle
 =ab\,\operatorname{Re}\Tr\rho[P,K],\qquad dv=2ab\,d\theta.
\]
For $\theta$ uniform on $(0,\pi/2)$ we obtain
\begin{equation}\label{eq:controlled-entropy}
 \frac{d}{dt}S(\rho)=\pi\E_\theta\langle J_\theta(P),J'_\theta(K)\rangle .
\end{equation}

For prediction, average $P$ itself uniformly in $\theta$.
Here there is no factor $ab$. With $t=\tan\theta$,
\begin{equation}\label{eq:two-kernels}
 \E_\theta\frac1{a^2q_l+b^2q_m}
 =\frac2\pi\int_0^\infty\frac{dt}{t^2 q_l+q_m}
 =\frac1{\sqrt{q_lq_m}},\quad
 \E_\theta P=\rho^{-1/2}M_x\rho^{-1/2}=\sum_s x(s)E_s .
\end{equation}
For a single record, the average predictor of $s$ is $X$. Since
$\Pr(\tilde\chi=s)=\Tr(\rho E_s)=p_s$, averaging the minimum in~\eqref{eq:prediction-normal} gives
$\E_\chi x^2-\E[x(\chi)x(\tilde\chi)]$, precisely the prediction risk at fixed $h$.

A predictor can always ignore the latest replay. Tensor the old
predictors with identity on that replay. This preserves inner products,
so the two subspaces are nested. Let
$D_j(x)$ be the change in the projection of $J_\theta(xI)$. It
lies in the new subspace and is orthogonal to the old one.
The new residual is perpendicular to both fits (\cref{fig:projection}).
By Pythagoras~\cite[cf.~Thm.~2]{Tsang23},
$\Gamma_j(x)=\E_{h,\theta}\|D_j(x)\|^2$ at fixed public data.
This proves positivity and quadraticity. The zero predictor gives
$V_j(x)\le\E_\chi x^2$. For the last assertion add $J_\theta(U)$
to the old predictor. Neither its states nor $x$ depend on the new
stop. After averaging the stop, conditional independence and
unbiasedness leave only the test variance.

\begin{comparison}\figurehere
\includegraphics[width=.415\linewidth]{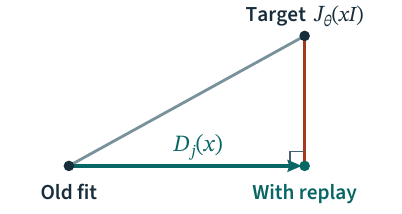}
\caption{The extra replay enlarges the space of predictors.
The old squared error equals the new squared error plus
$\|D_j(x)\|^2$. Averaging this last term gives the gain $\Gamma_j(x)$.}
\label{fig:projection}
\end{comparison}

The same displacement controls the information rate. Apply
\eqref{eq:controlled-entropy} term by term to sums. For $K$ on
the old systems or the new replay,
\[
 \dot I_j=\pi\E_\theta\langle D_j(x),J'_\theta(K)\rangle .
\]
On the old systems we subtract two entropy derivatives. On the new
replay the old predictor commutes with $K$, so its term is already
zero. Conditional entropy given $\chi$ is unchanged. A fixed generator
contributes zero since $D_j(1)=0$.

To prove~\eqref{eq:information-rademacher}, take
$n=\sum_a d_a\chi_a$ and the optimizer $P_0$ on the records
alone. Their square-root measurement is a product of $X$ measurements
since each one-bit average state is $\operatorname{diag}(c^2,d^2)$.
By~\eqref{eq:two-kernels}, $\E_\theta P_0$ therefore has conditional
mean $2cd\,n$ given $\chi$.
As $J_\theta(Q)$ lies in the subspace at $r$,
\[
 \E_\theta\left\langle\sum_{j\le r}D_j(n),J_\theta(Q)\right\rangle
 =\E_\theta\langle J_\theta(nI)-J_\theta(P_0),J_\theta(Q)\rangle
 =(1-2cd)\E_\chi n\Tr(\tau_\chi Q).
\]
Indeed $Q$ is Hermitian and the records and replays are independent
given $\chi$. Thus the records alone explain only a fraction $2cd$ of
the correlation. Average over $h$ and public data. Since $\E_h(1-2cd)>0$
is absolute, orthogonality, Cauchy--Schwarz and
$\|J_\theta(Q)\|^2=\E_\chi\Tr(\tau_\chi Q^2)$ give~\eqref{eq:information-rademacher}.

\paragraph{Varying the record strength.}
The failure of $L$ to be self-adjoint gives precisely the generator
that strengthens the record. For $s=\chi_i$ put $K=(L^\dagger-L)/2$.
Then $\partial_h\phi_s=sK\phi_s$. Since $(L-sI)\phi_s=0$, the first component has zero
norm. Thus in the norm of pairs
\[
 J_\theta(L)-J_\theta(sI)=(0,2bK)
 =2abJ'_\theta(K)-2b^2J_\theta(K).
\]
Both $J_\theta(L)$ and $J_\theta(K)$ are old predictors. Pairing
with $D_j(s)$ gives
$2ab\langle D_j(s),J'_\theta(K)\rangle=-\|D_j(s)\|^2$.
Sum over signs to get
an identity in the spirit of I--MMSE~\cite{GSV05},
\[
 -I'_j(h)
 =\pi\E_\theta\frac{\sum_i\|D_j(\chi_i)\|^2}{\sin(2\theta)}
 \ \ge\ \pi\E_\theta\sum_i\|D_j(\chi_i)\|^2 .
\]
For fixed $h>0$, $\|D_j(s)\|\le 2ab\|J'_\theta(K)\|$ controls
the angular endpoints. Conditional independence gives
$0\le I_j(h)=I(\chi:\mathsf B_j)-I(\mathsf A:\mathsf B_j)
\le I(\chi:\mathsf B_j)$, so $h^2 I_j(h)$ vanishes at zero.
Integrate by parts against $3h^2$, discard the nonpositive boundary
term at one and average public data to obtain
$\pi G_j\le6\int_0^1 h\,\E I_j(h)\,dh$.
This proves the left inequality of~\eqref{eq:bridge-integral}
and the Holevo bound in~\eqref{eq:entropy-prediction}.

\paragraph{Varying the replay time.}
Fix public data except the new uniform stop $t$. The information
$I_j(h,t)$ starts at zero. With $K_i=-\mathrm i\lambda T_{ji}$
the same identity gives
\[
 \partial_t I_j(h,t)=\pi\E_\theta\sum_i
    \langle D_j(x_i),J'_\theta(K_i)\rangle,\qquad
 \|J'_\theta(K_i)\|^2=\lambda^2\Tr(\rho T_{ji}^2).
\]
The rate can change sign (\cref{fig:information}). A uniform
stop gives
$\int_0^1 I_j(h,t)\,dt=\int_0^1(1-t)\partial_t I_j(h,t)\,dt$.
Bound the absolute rate by Cauchy--Schwarz with $1-t\le1$ to get
\[
 \int_0^1 h\,\E I_j(h)\,dh
 \le\pi|\lambda|
 \left(\sum_i\E\Tr(\sigma_j T_{ji}^2)\right)^{1/2}
 \left(\frac{\Gamma_j(x)}3\right)^{1/2}.
\]
The first factor uses the second moment bound. In the second, putting
$h^2$ on the squared projection changes recovers the density $3h^2$.
This proves~\eqref{eq:bridge-integral}. In the first case of \cref{lem:feedback-noise} the rate contains
$\lambda=32\xi_j^2/\gamma$, canceling the inverse squared strength
in~\eqref{eq:block-length}.
\end{proof}

%% file: sec_pauli_core.tex
\Needspace{8\baselineskip}
\section{Correcting a weak reading before it reveals a sign}\label[appendix]{sec:pauli-core}

We can afford high confidence in all squared Pauli means because we
estimate them only once, in a \emph{pilot}. Paying for that confidence
at every doubling would cost another logarithm. Instead we bound
the total comparison error before retries can concentrate it on a
shorter list. We then count misses within a round and votes across
rounds.

\Needspace{7\baselineskip}
\subsection{Which signs do we need?}\label[subappendix]{subsec:pauli-reduction}

Strip off signs, answer identities exactly, remove repetitions and
stop on an empty list. Each remaining Pauli is a \emph{label} that
may later occupy several positions. Let $M_0$ be the larger of two
and the label count, $J$ the least power of four at least
$\log_2(2M_0+2)$ and $a$ the largest power of two at most $\varepsilon/4$.
If $M_0\le a^{-2}$ average $40Ja^{-2}$ direct readings per label. Otherwise $4^n>M_0>a^{-2}\ge64$, so $n\ge4$, $a>2^{-n}$ and $J\ge16$.

Fix small powers of two $\eta_0\le1/128$, $c_1\le\eta_0/16$.
Set the final strength $\varphi=c_1a$ and $V(E)=2^{12}E/(\varphi a)^2$
for integer confidence parameter $E\ge1$. To match \cref{sec:feedback} we
halve each Pauli, hence quarter the products in \cref{subsec:common-pauli}.
A Bell measurement gives every parity
$B_i$ of $P_i\otimes P_i$, since $Y\otimes Y=-(X\otimes X)(Z\otimes Z)$
\cite{Mon17,HKP21}. Average $B_i/4$ on $V(J)$ fresh pairs to get
the pilot estimate $p_i$, so
\begin{equation}\label{eq:uniform-bi}
 A_i=P_i/2,\qquad b_i=\mu_i/2,\qquad \E p_i=b_i^2 .
\end{equation}
By Hoeffding, except with probability $2M_0e^{-20J}<2^{-8J}$, all
direct answers have error at most $a$ or all $|p_i-b_i^2|\le\eta_0a^2$.
Condition on pilot success until we count failures of a full run.
Report zero for $p_i<2a^2$, where $|\mu_i|<3a$. For the rest
$|b_i|\ge a$ and $|\sqrt{p_i}-|b_i||\le\eta_0a$. Given the signs,
round $2\sqrt{p_i}$ down to a multiple of $a$ and attach the sign.
The error is at most $(1+2\eta_0)a<\varepsilon$. Stop if none remain.

Discarding small signals can introduce bias. With a fixed copy budget and
measurements in pairs, unbiased estimates of all Paulis with coordinatewise kurtosis
at most $\kappa$ require $\Omega(2^n/\varepsilon^2)$ copies when
$\kappa\delta\le1/2$ \cite[Thm.~10.3]{CGZ26}.

\subsection{A comparison that survives selection}\label[subappendix]{sec:sharp-training}\label[subappendix]{subsec:common-state}

We first analyze one attempt, treating the implementation of a
signed reading separately in \cref{prop:compressed-readout}.
At strength $u\le\varphi$ use it with $R_i=A_i$,
$\gamma=1$ and $W$ the number of positions, counting repetitions.
The field is $32u^2\hat c\cdot A$ up to a scalar. By
\eqref{eq:two-circuits} the expected full reading
$\bar h_i=\E\Yout_i/(2u)$ satisfies $|\bar h_i-\bar m_i|\le u^2$.
Redraw the setting every shot. Compare with a fresh $\rho$
to get
\begin{equation}\label{eq:bell-cal}
 \Bcal_i=B_i/4,\qquad \E\Bcal_i=b_i\bar m_i .
\end{equation}

Average $V(E)$ independent comparisons to get $z_i$. Pass if
$|z_i|\ge p_i/2$ and record a miss otherwise. Save the passes as
one \emph{group} along with the circuit distribution used for comparison
and the new multipliers $p_i/z_i$. To use even a subset, rerun the full circuit.
Dropping unwanted couplings would change the reference state and
invalidate the multipliers.

The comparison is accurate for a typical position, but the positions
we select for a retry need not be typical. Before selection, charge
each position for excess squared error,
$\mathcal D_i=(|z_i-b_i\bar m_i|^2/(\eta_0^2a^4)-1)_+$. The algorithm need not
know these charges. Given the record before comparison, Hoeffding's
inequality and integration of the tail give, for $x\ge0$,
\begin{equation}\label{eq:charge-tail}
 \Pr\{|z_i-b_i\bar m_i|>x\eta_0a^2\}\le2e^{-128Ex^2},
 \qquad \Pr[\mathcal D_i>0]+\E \mathcal D_i\le 2^{-100E}.
\end{equation}
On a pass $|p_i/z_i|\le2$. By the identity in \cref{subsec:common-pauli},
\begin{equation}\label{eq:ratio-charge}
 \left|\frac{p_i}{z_i}\bar h_i-b_i\right|
 \le 2u^2+\frac{|p_i-b_i^2|+2|b_i\bar m_i-z_i|}{|b_i|}
 \le 4\eta_0a\sqrt{1+\mathcal D_i}.
\end{equation}
Thus \emph{any} selection of $m$ saved positions with total charge
$\mathcal D$ has initial bias
\begin{equation}\label{eq:arc-seed}
 \|\beta_0\|^2\le16\eta_0^2a^2(m+\mathcal D).
\end{equation}
Selection may raise the average charge, but even retrying only
the worst misses cannot increase their total charge.

To attempt a move from $t$ to $u$, put $r=\eta_0^{-2}a^{-2}$,
$s=256r$, $B=\Lambda s$ and write $N=sB$ for the shots in one turn.
For $y_0$ take $N$ fresh readings \emph{per input group} at $t$.
Multiply the normalized readings including offsets by $p_i/z_i$
before averaging. Concatenate the selected coordinates across groups.
Train all $m$ positions together by \cref{subsec:l2-engine} with $g=1$,
$u_0=t$ and $u_j=u$ for $j>0$. Only $y_0$ uses the
multipliers. Since the shots are fresh, we retain independence
conditional on the entry record.
For a readout with $L_{\rm slot}$ slots use offset mesh
$2u_j/\sqrt{L_{\rm slot}}$ per bit. Compare the resulting
mixture~\eqref{eq:rotation-sums} at the prescribed confidence.
Forward passes as one new group. Misses keep their old assignments.
Let $2d$ be the binary rank of the original anticommutation matrix $\Gamma$.

\begin{proposition}[Progress in one attempt]\label[proposition]{prop:one-transition}
Given the entry record after a successful pilot, the expected number of misses is at most
$(m+\mathcal D)/32$ for a doubling $u=2t$, or for a jump $u>2t$ if
$mt^2\ge c_1^2d/16$.
\end{proposition}
\begin{proof}
Apply \cref{cor:full-path} with $W=m$, $v=0$. The field and bias bounds
in~\eqref{eq:two-circuits} give~\eqref{eq:fresh-properties}.
For~\eqref{eq:noise-condition} take $d'=0$ and use~\eqref{eq:slot-prediction},
costing at most $8u_j^2$ per position. Conditional Jensen allows us
to discard unused positions and hide the settings of independent
input groups. At doublings use \cref{sec:sharp-progress}.

At a jump the initial readings may be arbitrarily noisy relative
to the new ones. Take $\xi_j=t$ throughout. Since $E_j\ge m$, it
suffices to limit each replay to $O(mt^2)$ nats
in~\eqref{eq:pauli-rank-moment}. Counting qubits costs $mt^2\gtrsim n$ even for commuting tests.
Only the tested Pauli moments need survive.

On binary Pauli coordinates $\Gamma$ is the matrix of pairings
$x\cdot z'+z\cdot x'$. Its rank is even and at most $\min(2n,M_0)$.
Products $\prod_iP_i^{v_i}$ for $v\in\ker\Gamma$ commute with
every generator. Dephase the replay between their joint eigenspaces.
This preserves the tested moments but removes relative phases that
could carry information even when $d=0$. Every generator preserves
the sectors, so their weights are independent of the signs being predicted. Within a sector, products in one coset
of $\ker\Gamma$ differ by scalars. Every replay unitary lies in the
span of these products. Thus, acting on a fixed purification of the
sector input, it gives a vector in a space of dimension at most $2^{2d}$.
Even giving the observer the sector label and purification, the Holevo
information is at most $2d\ln2\le(32\ln2/c_1^2)mt^2$.

By~\eqref{eq:engine-guarantee} and~\eqref{eq:arc-seed},
$\E\|\bar m-b\|^2\lesssim m/r+\|\beta_0\|^2\lesssim\eta_0^2a^2(m+\mathcal D)$.
Choose $\eta_0$ small for a bound of $a^2(m+\mathcal D)/1000$,
then $c_1$ small for $\varphi^2\le c/r$. Fix $A_*$ and $\zeta$ as
in \cref{sec:sharp-progress}, then take $\Lambda$ large for~\eqref{eq:row-noise}
and $N\ge2V(1)$. Only $\Lambda$ needs to absorb the factors
$c_1^{-2}$ and $\zeta^{-1}$, since a fixed small coefficient
in~\eqref{eq:row-noise} gives an absolute drift constant. All choices
can be powers of two.

On a miss with zero new charge,
$|b_i|\,|b_i-\bar m_i|\ge b_i^2/2-3\eta_0a^2/2$,
so $|b_i-\bar m_i|\ge |b_i|/3\ge a/3$.
Squared drift bounds the expected count here by
$9(m+\mathcal D)/1000$. Adding $2^{-100}m$ for the other misses
by~\eqref{eq:charge-tail} gives less than $(m+\mathcal D)/32$ in total.
\end{proof}

\Needspace{6\baselineskip}
\subsection{Retrying only the misses}\label[subappendix]{sec:retry-tree}

Let $H$ be the least power of four at least $\max\{16,\log_2(1+d)\}$,
$\nu=\sqrt H$, $Q=2^\nu$. On $m_0\le2M_0$ positions take $t_0$ the
largest power of two at most $c_1\min\{a2^{-H},1/\sqrt{m_0}\}$.
Use $t_j=2^jt_0$ for $j<H$ and $t_H=\varphi$.
Only the last transition can jump. Attempt it at every size,
allowing all positions to miss in the analysis if $m<\tau=2^{-H}m_0$.
A jump gives $t_0>c_1/(2\sqrt{m_0})$, so $m\ge\tau$ implies
$mt_{H-1}^2\ge c_1^2 2^H/16\ge c_1^2d/16$.

At $t_0$ compare the zero-field circuit at confidence $\nu$.
Passes supply the first group. Set misses aside. The small initial
strength ensures that only a bad comparison can miss. Indeed, for $G=\sum_j g_j A_j$ with independent fair
signs $g_j$, each full or partial replay slot averages conjugations
by $\exp(-\mathrm i\lambda G)$ with \mbox{$0\le\lambda\le2t_0/\sqrt L$}.
Conjugating by any Pauli only flips signs, so the averaged channel
is Pauli diagonal. By \cref{lem:start-pulse} with $\E G^2=m_0I/4$,
each eigenvalue differs from one by at most $2m_0t_0^2/L$.
Over at most $L$ slots, $|\bar m_i-b_i|\le2c_1^2|b_i|<|b_i|/3$,
so every zero-charge position passes.

The recursive call at scale $k$ crosses $k^2$ transitions, initially
$k=\nu$. At $k=1$ make one attempt.
Otherwise cross four quarters in order. Retry each once on its misses
using fresh copies and the assignments at the quarter's start.
Forward all successes, set double misses aside and skip empty calls.
Compare at confidence $k$ at the three interior boundaries and $\nu$
at the round's end. Use the larger confidence on shared boundaries.

\begin{comparison}
\begin{minipage}{.96\linewidth}
For example, at $k=2$ suppose the first quarter passes labels $1,2$
on its first try and $3,4$ on its retry. The next quarter needs both
groups. If $2,4$ miss, it needs both groups again. Each cell below
uses $N$ fresh copies of the entire saved circuit. The entries show
which coordinates we keep.
\end{minipage}\par\smallskip
\begin{tabular*}{.78\linewidth}{@{\extracolsep{\fill}}lcc@{}}
\toprule
\colhead Saved group & \colhead First try & \colhead Retry\\
\midrule
$\{1,2\}$ & $1,2$ & $2$\\
$\{3,4\}$ & $3,4$ & $4$\\
\bottomrule
\end{tabular*}
\end{comparison}

The four cells cost $4N$ copies just to supply the two starting
vectors. Training and Bell comparisons are separate. The following
bound includes all three costs.

\begin{lemma}[One round]\label[lemma]{lem:retry-tree}
Given its entering record, a round misses at most $Q^{-2}m_0$
positions in expectation and uses at most $11N\nu^3$ copies including $V(\nu)$ fresh readings
of each final group.
\end{lemma}
\begin{proof}
The same count will bound both the charge created at an interior
boundary and the number of groups that must be rerun there.
At most $k$ attempts touch either endpoint of a scale-$k$ call.
Only one quarter and its retry can do so, each at scale $k/2$.
For $m$ entrants of total charge $\mathcal D$ we claim at most
$f_km+k(\mathcal D+\tau)$ expected misses, where $f_k=4^{-k}/8$.
Omit $\tau$ unless the call ends the round. The base follows from
\cref{prop:one-transition} or the trivial bound $m<\tau$.

Each quarter receives at most $m$ positions, say of charge $\mathcal D'$.
Condition on its misses. Their retry uses a subset of those assignments,
so the charge is still at most $\mathcal D'$. Applying the claim twice
and averaging bounds expected double misses by
$q^2m+(1+q)(k/2)(\mathcal D'+\tau)$ for $q=f_{k/2}$.
Only the first quarter inherits $\mathcal D$ and only the last can jump.
Each interior boundary passes expected charge at most $km2^{-100k}$
by~\eqref{eq:charge-tail}. Now $(1+q)/2\le1$, $4q^2=f_k/2$ and
$4q^2+3k^2 2^{-100k}\le f_k$.
Including the initial comparison gives a miss fraction at most
$f_\nu+(1+\nu)2^{-100\nu}+\nu2^{-H}\le Q^{-2}$ in expectation.

For the sample count $C_k$ omit the comparisons and restarts
at the two outer endpoints. At each interior boundary at most
$k$ groups arrive. Each needs one comparison block and may supply
all $k$ outgoing attempts. This costs at most
$2kV(k)+k^2N\le2k^2N$ since $2V(1)\le N$. Hence
\[
 C_1=N,\qquad C_k\le8C_{k/2}+6k^2N\le (7k^3-6k^2)N
\]
by induction. The two endpoints add at most
$2V(\nu)+\nu N+3\nu V(\nu)\le2\nu^2N$ since $\nu\ge4$.
\end{proof}

\Needspace{6\baselineskip}
\subsection{From positions to every label}\label[subappendix]{subsec:pauli-rank}

\begin{proposition}[One run]\label[proposition]{prop:pauli-run}
An ideal run uses $O(\varepsilon^{-4}J\log(2+d))$ copies with failure probability $\le4\cdot2^{-8J}$.
\end{proposition}
\begin{proof}
Run $T=16J/\nu$ rounds, reallocating positions by multiplicative
weights~\cite{AHK12}. A label with $v_i$ votes has weight $w_i=Q^{-2v_i}$.
At each round set $W=\sum_i w_i$ over the surviving labels. Give label $i$
\begin{equation}\label{eq:pauli-positions}
 r_i=\lceil M_0 w_i/W\rceil\quad\text{positions},
 \qquad m_0=\sum_i r_i\le2M_0 .
\end{equation}
These positions have separate logical probes, hashes and feedback
but share every Bell comparison, so they pass or miss together. Abstain on a miss. Otherwise sum the
first position's $V(\nu)$ final readings and vote the sign of this sum
times $\operatorname{sign}(z_i)$. Return majorities. Break ties as $+1$.

Since $w_i\le r_iW/M_0$, expected abstaining weight given the past
is at most $Q^{-2}m_0W/M_0$ by \cref{lem:retry-tree}, without any
independence across positions. Thus $\E[W_{\rm next}\mid\text{past}]\le 3W/Q^2$.
Each label faces at most $\nu$ terminal comparisons. On a zero-charge
pass, \eqref{eq:ratio-charge} gives the correct sign after rescaling
and an expected raw reading of magnitude at least $\varphi a/2$. Given the past before the round,
\eqref{eq:charge-tail} and the sub-Gaussian bound give probability
of passing and voting wrongly at most
\[
 2\nu e^{-128\nu}+e^{-V(\nu)\varphi^2a^2/32}=(2\nu+1)e^{-128\nu}\le Q^{-100}.
\]

There are two ways to lose a majority. We might collect too few
votes, or too many of them might be wrong. Weight drops even on
wrong votes, so we can bound the first event without analyzing the
second. A label with fewer than $T/2$
votes forces $W>Q^{-T}$, an event of probability at most
$M_0(3/Q)^T$ by Markov's inequality. Otherwise a label must err
at least $T/4$ times to tie or lose.
For any fixed $T/4$ rounds, conditioning on the past bounds this
probability by $Q^{-25T}$. A union bound gives
\[
 \Pr[\text{any incorrect majority}\mid\text{pilot success}]
 \le M_0(3/Q)^T+M_0 2^T Q^{-25T}\le2^{-8J}.
\]
Here $4\le\nu\le\sqrt J$ divides $J$ and $\nu T=16J$. Add the
pilot or direct error. With $N=O(a^{-4})$ and $T\nu^3=16JH$,
the copy count per run is at most
\begin{equation}\label{eq:pauli-copy-cap}
 B_{\rm run}=
 \begin{cases}
 40M_0a^{-2}J,&M_0\le a^{-2},\\
 2V(J)+11NT\nu^3,&M_0>a^{-2}.
 \end{cases}
\end{equation}
In the first branch $M_0\le a^{-2}$, so both costs satisfy the
claimed bound.
\end{proof}

%% file: sec_pauli_sharp.tex
\Needspace{8\baselineskip}
\section{Reading many tests with few probes}\label[appendix]{sec:pauli-sharp}

The two-copy protocol has room for $n$ probes on a signed reading,
one per qubit of the input. We may have exponentially many positions. The
saving comes from working in the $X$ basis. Most logical probes
remain in $\ket+$, so we can store the parity of the few flips
to $\ket-$ in each of several random bins. Collisions change
the readings. Reserving a quarter of the bins as counters lets us
correct that bias. For stronger measurements we reset the bins
between slots. We will reuse these bins in
\cref{subsec:probe-space} to handle general observables.

We state what both applications need. Here $W$ is a uniform
bound on the sum of second moments, in the normalization below.
It can replace the input-dependent bound in~\eqref{eq:W-spins}
when we verify \cref{subsec:shared-estimates} directly.

\begin{proposition}[Reading with shared probes]\label[proposition]{prop:compressed-readout}
\resultmark[subsection]{Proposition}{Reading with shared probes}
Take $\gamma=1$, $\opnorm{R_i}\le1/2$, $\sum_iD_i\preceq(W/4)I$,
$0<u\le1/2$ and $4k$ bins with $\log_2(1/u)\le A_*k$ for fixed
$A_*\ge1$. Fix a dyadic $\zeta$ with
$(192\mathrm e\zeta)^{1/12}\le 2^{-2A_*-2}$.
Use the least power of four $L\ge1$ with
\begin{equation}\label{eq:readout-switch}
 Wu^2/L\le32\zeta k,\qquad \lambda=2u/\sqrt L .
\end{equation}
Run $L$ unit slots on the same data with fixed field $F$, resetting
probes as in Sinha's measurement of one test~\cite{Sin25}.
Using $4k$ probes, return $\Yout_i=L^{-1/2}\sum_t Y_{ti}$ for
the signs in \cref{sec:sparse-hash}. Averaged over the random choices,
the unread data evolution is exactly that of the logical probes
with the same slots. The readout and replay satisfy~\eqref{eq:two-circuits}.
The signs obey~\eqref{eq:slot-prediction}, and $\Yout_i$ has
sub-Gaussian variance proxy four given the past.

At doublings, suppose the data use at most $8k$ qubits and
$F=F_0+32u^2\hat c\cdot R$ up to a scalar, with $F_0$ fixed at
entry. Then the replay meets the hypotheses of \cref{lem:feedback-noise}
for $\xi_j=u_j$, with constants depending only on $A_*$ and $\zeta$.
\end{proposition}

We prove these claims in order. The first step is to keep the
unread channel intact even though collisions can change a reading.

\subsection{What the bins preserve}\label[subappendix]{sec:sparse-hash}
Ideally a slot uses $F+\lambda\sum_i Z_iR_i$ with a fresh $\ket+$
per position. Instead use one $\ket+$ per bin and replace $Z_i$
by $g_i Z_{b(i)}$ for independent uniform bins $b(i)$ and fair signs
$g_i$ redrawn each slot as in CountSketch~\cite{CCFC02}. For analysis
only, regard $g_i$ as the deferred $Z$ reading of a virtual $\ket+$.
The map on flip sets in the $X$ basis
\[
 \ket S\longmapsto\ket S_{\rm virtual}
           \ket{\bigoplus_{i\in S}e_{b(i)}}_{\rm bins}
\]
intertwines the evolutions, since each flip toggles both its virtual
bit and its bin. Thus the unread data channel is unchanged even
with earlier probes present. In particular the couplings still act
on the full list when we retain only a subset of the outputs.

Write $\sigma_t$ for the time-averaged data state of slot $t$,
$\sigma=L^{-1}\sum_t\sigma_t$, $q_{ti}=\Tr(\sigma_t R_i^2)$ and
$q_i=\Tr(\sigma R_i^2)$. For replay choose a uniform slot. Complete all earlier slots,
stop uniformly in the chosen one and trace out the probes. By
\cref{lem:unread}, fresh classical signs in each slot suffice. We claim
\begin{equation}\label{eq:two-circuits}
 \left|\frac{\E\Yout_i}{2u}-\Tr(\sigma R_i)\right|\le2u^2\sqrt{q_i},
 \qquad |\Tr((\sigma-\omega)F)|\le u^2W .
\end{equation}
For the field use the argument of \cref{lem:conservation} at zero
centers, before averaging the stop.
Since $\sum_iR_i^2\preceq(W/4)I$, the change through time $x$
of a slot is at most $\lambda^2 x W/2$. The expected elapsed time is $L/2$.

For a full reading, measure $3k$ bins in $Y$ and the remaining
$k$ in $X$. The latter are counters. Let $J'$ count their $-1$
outcomes. If position $i$ lands in a counter return a fresh fair sign.
Otherwise our first guess for its logical reading is $g_iY_b$ with
$b=b(i)$. On the image of the map above, $Z_i^{\rm virtual}Y_b$
pulls back to logical $Y_i$ times the parity sign of the \emph{other}
flips in $b$, since $Y\ket\pm=\mp\mathrm i\ket\mp$. An odd number
of other flips reverses the sign.

The logical state is independent of the hash. For each pair of flip
sets differing by $i$, suppose the other flips leave $j$ odd bins
among $b$ and the $k$ counters. By symmetry $b$ is odd with
probability $j/(k+1)$. Then $J'=j-1$. Otherwise $J'=j$. We cannot
see which case occurred, but we can assign weights $\psi(J')$
so the signed contribution averages to one (\cref{fig:bins}).

\begin{comparison}\figurehere
\includegraphics[width=.96\linewidth]{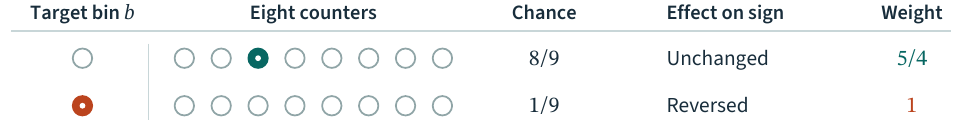}
\caption{One odd parity from other flips (filled circle) among the
target bin and eight counters. We observe only the counter total $J'$.
Give weight $5/4$ for $J'=1$ and weight $1$ for $J'=0$.
\mbox{The signed average is $(8/9)(5/4)-(1/9)=1$.}}
\label{fig:bins}
\end{comparison}

For all sufficiently small $j$ this condition determines the weights,
\begin{equation}\label{eq:psi-recurrence}
 \psi(0)=1,\qquad (k+1-j)\psi(j)=k+1+j\psi(j-1)
 \quad(1\le j<\ell:=1+\lfloor(k+1)/6\rfloor).
\end{equation}
Set $\psi=0$ thereafter. Since $j/(k+1)\le1/6$ before the cutoff,
induction gives $0\le\psi\le3/2$. To implement the weight with
a sign, return $Y_{ti}=g_iY_b$ times an independent sign of
conditional mean $2\psi(J')/3$. The factor $(3/4)(2/3)=1/2$
explains the $2$ in $\lambda$. Thus $2\E Y_{ti}$ agrees with the
logical probe expectation except on terms with at least $\ell$ other flips,
where the error multiplier is at most $5/2$.

For a purified logical state let $D_j(x)$ be its norm on at least
$j$ flips at time $x$. Each $j$-flip set has $j$ parents. Before interference
each parent's outgoing squared norms sum to at most $\lambda^2 W/4$
times its squared norm. Cauchy--Schwarz bounds this block by $\lambda\sqrt{jW/4}$. By~\cref{lem:occupation}, \mbox{$\ell\ge k/6$ and $\ell!\ge(\ell/\mathrm e)^\ell$},
\begin{equation}\label{eq:hash-tail}
 D_\ell(1)\le\frac{(u\sqrt{W/L})^\ell}{\sqrt{\ell!}}
 \le(192\mathrm e\zeta)^{\ell/2}\le u^2/4 .
\end{equation}
On the exceptional subspace $Y_i$ exchanges the $X_i$ components
of norms at most $D_\ell(1)$ and $\lambda\sqrt{q_{ti}}$ by
\eqref{eq:frame-flip}. Thus \cref{lem:conservation} gives
\[
 \left|\E Y_{ti}/\lambda-\Tr(\sigma_tR_i)\right|
 \le \lambda^2 q_{ti}/2+(5/2)D_\ell(1)\sqrt{q_{ti}}
 \le2u^2\sqrt{q_{ti}} .
\]
Average over slots to obtain \eqref{eq:two-circuits}.

\subsection{Noise over several slots}\label[subappendix]{sec:dense-dephase}
For~\eqref{eq:noise-condition} defer all measurements. On a $Y$ bin
reveal all bin readings, hashes, extra coins and virtual signs except
the target $Z_i$. This fixes every other output and leaves $Y_{ti}$
a known sign times $Z_i$. By the Bloch sphere its squared conditional
mean is at most four times the conditional $X_i$ flip probability.
Virtual $X_i$ pulls back to logical $X_i$ and later slots leave it
alone. On a counter the fresh output is fair. By Jensen and~\eqref{eq:frame-flip},
conditioning on all other slot outputs gives
\begin{equation}\label{eq:slot-prediction}
 \E[\E(Y_{ti}\mid Y_{-(t,i)})^2]\le4\lambda^2 q_{ti},
\end{equation}
so $\E[\E(\Yout_i\mid\Yout_{-i})^2]\le16u^2 q_i$ by Cauchy--Schwarz.
Summing~\eqref{eq:slot-prediction} costs at most $4u^2 W$, or $4u^2$
per position, giving \eqref{eq:noise-condition} with $d'=0$ up to a constant.

Given earlier slots, the same argument on any input bounds each sign's
conditional mean in magnitude by $\lambda$. Their normalized sum
lies in $[-2u,2u]$. After centering it has sub-Gaussian variance proxy
one by Hoeffding, as does the normalized sum of the remaining martingale
differences. By Cauchy--Schwarz on exponential moments, $\Yout_i$ has
proxy four given the past, also for mixtures at fixed $L$.

\Needspace{6\baselineskip}
\subsection{When the dimension bound applies}\label[subappendix]{sec:sharp-progress}
It remains to show that a replay cannot reveal too much about
the earlier noise. At a doubling with $L=1$, give the observer the
logical probes too.
The part of the field that depends on the prediction is
$32u_j^2\hat c_j\cdot R$ up to a scalar. This includes the loss
field because its remaining term $-16u_j^2\sum_i D_i$ is fixed.
We can thus apply \cref{lem:feedback-noise} directly. Resets interrupt this single
evolution when $L>1$, but their very use implies $Wu_j^2>32\zeta k$.
Give the observer just the data. In both applications these occupy
at most $8k$ qubits, so $I\le8k\ln2<(\ln2/(4\zeta))Wu_j^2$
gives~\eqref{eq:pauli-rank-moment}. In either case $T_{ji}=R_i-b_iI$
has total second moment at most $2\sum_i q_i+2\|b\|^2\le W$.
Also, summing the squared bias in~\eqref{eq:two-circuits} costs
at most $u^4W$. For the loss field, dividing the field bound by
$16u^2$ costs at most $W/16$. This verifies~\eqref{eq:fresh-properties}
with absolute constants, before we choose $\Lambda$ large in terms
of $\zeta$.

For Paulis take $R_i=A_i$, $W=m$ and $k$ the largest power of two
at most $n/4$. An absolute $A_*$ suffices since $a>2^{-n}$, $H=O(n)$
and $m_0\le2\cdot4^n$ give $\log(1/t_0)=O(n)=O(k)$. At jumps use
\cref{subsec:common-state}. A shot needs at most $n$ probes on one
copy and none on a Bell pair.

%% file: app_pauli_gates.tex
\Needspace{9\baselineskip}
\section{Finite precision and the two-register bound}\label[appendix]{app:pauli-gates}

\subsection{Controlling an adaptive record}\label[subappendix]{app:subsec-classical}

An arbitrarily small rounding error can reverse a comparison.
We therefore bound the probability of any change to the whole record. Replace the ideal operations by their
implementations from last to first. Each replacement then sees its
ideal input, and later processing cannot increase trace distance.
The vector errors on purifications, up to global phase, therefore add
to a bound on total variation of the retained outcomes and decisions.
Equal records lead to identical decisions even at ties. Rounding cumulative probabilities
of $D$ outcomes to $p$ bits costs at most $D2^{-p}$. Rounding a uniform stop
in $[0,1]$, discarded after the pulse, costs at most $\|H\|2^{-p}$
since the derivative of
$e^{-\mathrm itH}$ has operator norm $\|H\|$.

\begin{lemma}[Gate synthesis]\label[lemma]{lem:app-synthesis}
On a fixed number of qubits, $O(p)$ bits of the gate entries suffice
for Clifford+$T$ synthesis to error $2^{-p}$ up to global phase, using
$\poly(p)$ gates and deterministic bit operations and no other qubits.
\end{lemma}
\begin{proof}
Use Hadamard, CNOT, $T$ and $T^\dagger=T^7$. This inverse-closed
universal set needs only arithmetic and square roots for its entries.
Add any controls before applying the finite-precision Solovay--Kitaev
theorem~\cite[Thm.~4.3]{vMW12}.
\end{proof}

\begin{lemma}[Amplifying one run]\label[lemma]{lem:median-amp}
If one run fails on the list with probability $p<1/4$, the coordinatewise
medians of $b$ independent runs, $b$ odd, fail with probability at most
$2^{b-1}p^{(b+1)/2}$.
\end{lemma}
\begin{proof}
If a median fails, a strict majority erred on that label.
Sum over the $2^{b-1}$ possible majorities.
\end{proof}

For \cref{tab:sota-general} we assume the uniform gate descriptions
in \cref{lem:shared-qsvt-compile}. Sinha's simultaneous bound uses
\cite[Cor.~3.3 and \S3.8]{Sin25}. In the minimax row the batch
size follows by grouping the independent repetitions in
\cite[Lem.~5.6, Cor.~5.7 and Alg.~3]{JHL26} into separate batches.
The noisy-averages row needs one more argument.
Chen et al.~\cite[Thm.~1.3]{COPW26} prove the sample bound even
for online queries. To compare costs on our fixed lists we give
a finite circuit for their continuous measurement~\cite[Def.~5.1
and Alg.~2]{COPW26}. Each query acts on the same batch, so we must
reproduce the disturbance as well as the answer.

Pad each input with the clean workspace of a Hadamard test, using
the same size bound $S+1$ for every query. The test circuit pulls the accepting
projector back to one with initial expectation
$(1+\mu_i)/2$. Keep these enlarged copies throughout. Let $t$ be
the largest power of two at most $\varepsilon/4$, $w=t/4$ and $N$ the
least power of two at least $C\sqrt M/t^2$ for a sufficiently large
constant $C$. Then $Nt^2>32$ and $Nw$ is integral. For $k$ accepting
copies the measurement attaches a pointer with wavefunction
\[
 f_k(y)=w^{-1/2}\cos\!\left(\frac{\pi(y-k/N)}{2w}\right)
             \mathbf 1_{\{|y-k/N|\le w\}} .
\]
Reading the count $k$ would disturb the state. Instead we compute it
coherently, prepare the pointer, and undo the count and the test circuits.

The key to a finite circuit is that all shifts $k/N$ lie on the
same grid. Only $O(N)$ bins of width $1/N$ meet the supports, whose
endpoints are all bin boundaries. On each bin every $f_k$ is a linear combination
of the same sine and cosine centered at its midpoint. These functions
are orthogonal there. Thus the bin index and one qubit in a normalized
basis represent the pointer exactly. Reading the bin and discarding the
qubit integrates the instrument over that bin, since inner products
within the bin are preserved. Even if the next circuit depends on
earlier midpoints, this reproduces the rounded record by induction.
Indeed the adversary in the continuous protocol can round each answer
before choosing the next circuit. On success, rounding and rescaling
give error at most $2(t+1/(2N))\le\varepsilon$. The coefficients are
elementary integrals. Preparing these polynomial-size vectors by
controlled rotations with total error below $1/30$ takes polynomial time
by \cref{lem:app-synthesis}. Thus the original $9/10$ success probability
stays above $2/3$.

\Needspace{7\baselineskip}
\subsection{The cost of a Pauli run}\label[subappendix]{app:subsec-space}

\begin{proof}[Proof of \cref{thm:main-pauli}]\phantomsection\label[subappendix]{subsec:pauli-proof}
For one run of \cref{prop:pauli-run} allow total variation $2^{-8J}$, inverse polynomial since
$J<4\log_2(2M_0+2)$. For exact decisions on a fixed record, compare
squares when choosing strengths or rounding magnitudes. Use binary
elimination for rank and denominator $2^{2\nu T}$ for weights.

Since $H=O(\log(2+d))$, reciprocal strengths and slot counts
$L$ are polynomial by~\eqref{eq:readout-switch}. Even on pilot failure,
$|p_i/z_i|\le2$ gives $|y_{ki}|\le2\sqrt L/u_k$, so~\eqref{eq:rotation}
gives polynomially bounded fields. Each multiplier uses just the
pilot and one comparison sum. Thus fields stored for replay are
sums of polynomially many rationals of polynomial bit length.
In~\eqref{eq:psi-recurrence} denominators divide $k!$, so coin
denominators divide $6k!$. Round cumulative probabilities for nondyadic choices
to sample in worst-case polynomial time.

For a pulse of $s'\ge1$ Pauli words with total absolute coefficient $D$,
use a first-order product formula with $R\ge D$ slices.
The derivative of $e^{\mathrm ix(A+B)}e^{-\mathrm ixA}e^{-\mathrm ixB}$
has norm $\|[B,e^{-\mathrm ixA}]\|\le |x|\|[A,B]\|$.
Integration to $1/R$ gives error $\le\|[A,B]\|/(2R^2)$ per split,
hence $\le D^2/(2R)$ over pairs and slices. For each nonidentity
word collect its parity on a support qubit with Clifford basis
changes and CNOTs, rotate about $Z$ and undo. Taylor expansion gives
$p$-bit entries in polynomial time.

By~\eqref{eq:pauli-copy-cap} and the $2M_0$ position cap, split the
budget equally among polynomially many draws, stops and pulses. For a pulse's
share $\alpha$ take $R=\lceil\max\{1,D,D^2/\alpha\}\rceil$ and
synthesize each rotation to error $\alpha/(2Rs')$ by \cref{lem:app-synthesis}.
Thus polynomial $R$ and logarithmic $p$ suffice. Direct and Bell
measurements are Clifford. A full reading needs at most $n$ probes on one copy by
\cref{sec:sharp-progress}. Random signs free all $n$ for the
second copy in a Bell comparison. Keep only classical records.

By \cref{prop:pauli-run}, failure is at most $5\cdot2^{-8J}<2^{-4J}$.
For the least odd $b\ge F_\delta/J$, $F_\delta=1+\lceil\log_2(1/\delta)\rceil$,
\cref{lem:median-amp} gives failure at most $2^{b-1-2J(b+1)}\le2^{-bJ}<\delta$.
The $b$ runs reuse $2n$ qubits and take
$O(\varepsilon^{-4}\log(2+d)(J+F_\delta))$ total samples in polynomial time.
Since $2d\le\min(2n,M)$ and $J=O(\log M)$, this proves the stated
bound and allows $\log(2+d)$ in place of the first $\log M$.
On all $4^n$ strings $d=n$, giving $O(\varepsilon^{-4}n\log(2n))$
samples at constant confidence as claimed in \cref{tab:sota-pauli}.
\end{proof}

%% file: sec_general_st.tex
\Needspace{9\baselineskip}
\section{From alarm probabilities to simultaneous estimates}\label[appendix]{sec:general-st}\label[appendix]{sec:common-proof}

The alarms of \cref{subsec:qsvt-single-pass} are circuit measurements.
To compare their tails, we couple each reading to a sample average
of the corresponding observable. We need this coupling separately
for each label, so the observables need not commute. We compile a
test once and use its actual effect in both the probe coupling and
the field. The construction is in
\hyperref[proof:projective-phase]{Appendix~\ref*{subsec:general-circuits}}.

\begin{lemma}[Empirical tests]\label[lemma]{lem:projective-phase}
For circuit inputs as in \cref{thm:main-general}, let $K,X\ge2$ be
powers of two polynomial in $M,1/\varepsilon$. A circuit produces a dyadic reading $z_i$
coupled to the spectral law of $\bar O_i=K^{-1}\sum_t O_i^{(t)}$
within $1/(2\sqrt K)$ except with probability $1/X$. For any Boolean
predicate given by its table on labels and readings, the acceptance and
rejection effects $E_i,I-E_i$ have exact indexed
block encodings using $\Ot(Kn+\sqrt K\,MS)$ Clifford+$T$ gates and
$O(S+\log(M/\varepsilon))$ auxiliary qubits.
More precisely, if selecting $U_i$ by label costs $\Xi$ gates within
this workspace, the gate bound is $\Ot(Kn+\sqrt K\,(\Xi+M))$.
For the separate circuits of \cref{thm:main-general} we have $\Xi=O(MS)$.
\end{lemma}

\Needspace{7\baselineskip}
\subsection{One refinement of all the intervals}\label[subappendix]{subsec:alarm-proof}

We adapt the interval refinement of~\cite[Alg.~3]{JHL26}, allowing
more overlap. At width $w$ keep the lower three quarters ($s_i=1$)
or the upper three quarters ($s_i=-1$) of the interval centered at $p_i$. We can change our minds many times before we
commit. Committing shifts $p_i$ by $-s_iw/8$ and excludes a previously covered
observable mean $\mu_i$ precisely when $s_i(\mu_i-p_i)>w/4$. We aim to reduce the
alarm sum by a factor $q$ per stage ($q=2$ in \cref{thm:main-general}).
For powers of two $q\ge2$ and $X\ge\max\{M,256\}$ take
$L=\lceil\log_q X\rceil$ stages, $\Delta=w/(4(L+1))$ and the
least power of two $K$ with $K\Delta^2\ge256\log_2 q$.

Start with all $s_i=1$. At stage $r=0,\ldots,L-1$ the alarm on
$\omega=\rho^{\otimes K}$ is a binary test~\cite{BO21}. For
the reading $z_i$ of \cref{lem:projective-phase}, put
\[
 d_i=s_i(z_i-p_i)\qquad\text{and sound the alarm if}\qquad d_i>r\Delta .
\]
Pay $1/2$ for
an alarm and zero otherwise. For alarm probability $\alpha_i$ we
have $b_i=\alpha_i/2$ and $\Phi_r=\sum_i\alpha_i=4\ell_\omega(0)$.
On new blocks estimate the payoff means by $\hat h_i$. Reverse
$s_i$ if $\hat h_i>1/4$. Commit after $L$ stages. We use the
last tests defining $\Phi_L$ only in the proof.

\Needspace{4\baselineskip}
\begin{lemma}[An alarm after a prediction]\label[lemma]{lem:interval-stage}
If commitment excludes a previously covered observable mean, then $\Phi_L\ge15/16$.
For any estimates at stage $r$,
\begin{equation}\label{eq:soft-moments}
 \Phi_{r+1}\le\frac{\Phi_r}{2q}
 +\underbrace{\#\{i:|\hat h_i-b_i|\ge7/32\}}_{N_{\rm err}}
 +\frac{2M}{X}.
\end{equation}
\end{lemma}
\begin{proof}
Fix a label outside the count $N_{\rm err}$ and write
$\alpha,\alpha'$ for its current and next alarm probabilities.
Keeping predicts silence on a new reading at the current cutoff.
Reversing predicts an alarm. Since $|\hat h_i-\alpha/2|<7/32$,
we can keep only for $\alpha<15/16$ and reverse only for
$\alpha>1/16$. In either case the chance $p$ of a wrong prediction
($\alpha$ or $1-\alpha$, respectively) is at most $\min\{15/16,15\alpha\}$.

Measure distance $Z$ from the current cutoff into the error tail
(\cref{fig:gap}). On a keep put $Z=d_i-r\Delta$. A wrong prediction
means $Z>0$ and the next alarm requires $Z>\Delta$. On a reversal
put $Z=r\Delta-d_i$. A wrong prediction means $Z\ge0$ and the
next alarm requires $d_i<-(r+1)\Delta$, or $Z>(2r+1)\Delta$.
Let $Y$ be the same signed distance with $z_i$ replaced by the
average of $K$ independent spectral outcomes $x_1,\ldots,x_K$.
For $h=1/(2\sqrt K)\le\Delta/32$, \cref{lem:projective-phase} gives
\[
 \Pr(Y>h)\le p+1/X,\qquad
 \alpha'\le\Pr(Y>\Delta-h)+1/X .
\]

\Needspace{5\baselineskip}
An additive bound on the farther tail could exceed $p$ itself.
Instead, compare both tails under the same law of the $K$ outcomes.
Reveal the $x_j$ one by one in the proof. The conditional mean $A_j=\E[Y\mid x_1,\ldots,x_j]$ moves by at
most $2/K\le\Delta/32$. Given any prefix, Hoeffding on the remaining
outcomes bounds each one-sided tail of $Y-A_j$ at distance $\Delta/4$
by $e^{-K\Delta^2/32}\le\beta:=q^{-11}$.

Stop at the first $A_j\ge\Delta/2$. We start below this level,
or else $p\ge1-\beta-1/X>15/16$. Every path with $Y>\Delta-h$
crosses since $A_K=Y$. At each stopping prefix
$\Delta/2\le A_j\le\Delta/2+\Delta/32$, so $Y>h$ has probability
at least $1-\beta$ and $Y>\Delta-h$ at most $\beta$.
Only the farther event requires a crossing.
Writing $P$ for its crossing probability gives
\[
 (1-\beta)P\le p+1/X,\qquad
 \alpha'\le\beta P+1/X\le\frac{\alpha}{2q}+\frac{2}{X},
\]
since $p\le15\alpha$ and $15\beta/(1-\beta)\le1/(2q)$.
Eliminating $P$ retains a multiplicative bound even for a rare
crossing. Sum over labels, charging one per inaccurate estimate. An excluded $\mu_i$ lies more than $\Delta$ beyond the final cutoff
since $w/4=(L+1)\Delta$. The same concentration and coupling give
a final alarm with probability at least $1-\beta-1/X>15/16$.
\end{proof}

It remains to pay for $N_{\rm err}$ from the current alarm sum.
Count each $K$-copy block as one input. With fresh inputs use
$D_i=E_i/4$ for the second moment and with retention use
$R_i^2=E_i^2/4$. Since $E_i^2\preceq E_i$, both variance sums
are at most $\Phi_r/4$. Take $\gamma=1$, $\eta=1/(64q)$ in
\cref{thm:l2-engine}.
With one fresh probe per test the expected squared drift is at most
$\eta(\Phi_r/2+M/X)$. For retention, \eqref{eq:fast-positive} gives
expected squared error at most $\eta\Phi_r/4+1/X$ since $\sum_i b_i=\Phi_r/2$.
On a retained batch each counted label costs at least $(7/32)^2$
in squared error. On fresh inputs it costs at least $(7/32-1/32)^2$
in squared drift unless its reading misses the expected payoff on the replay
state by more than $1/32$ (probability at most $1/X$ per label by~\eqref{eq:replay-guarantee}).
Charge $1/64$ in either case. Given the history,
\begin{equation}\label{eq:mistake-contract}
 \E N_{\rm err}\le\Phi_r/(2q)+64M/X,\qquad
 \E\Phi_{r+1}\le\Phi_r/q+66M/X .
\end{equation}

\Needspace{7\baselineskip}
\subsection{Total samples and batch size}\label[subappendix]{subsec:levels}

One input to the feedback procedure now costs $K$ copies of $\rho$.
Fresh measurements use one such block per batch. Retained measurements
use several blocks together to save a logarithm in total samples.
\begin{proposition}[One run]\label[proposition]{prop:single-pass-peeling}\label[proposition]{cor:keep}
For any power of two $2\le q\le M$ the search fails with probability
at most $1/(10M^2)$. Fresh inputs use
$O(q^2\varepsilon^{-2}\log^6 M/\log^2 q)$ total samples in batches of size
$O(\varepsilon^{-2}\log^2 M/\log q)$. Retention at $q=2$ uses
$O(\varepsilon^{-2}\log^5 M)$ total samples in batches of size
$O(\varepsilon^{-2}\log^4 M)$, with $O(S+M+\log(M/\varepsilon))$
qubits beyond the batch and $\Ot(M^2S/\varepsilon+Mn/\varepsilon^2)$
Clifford+$T$ gates.
\end{proposition}
\begin{proof}
Start at $[-1,1]$, refine at widths $w=2(3/4)^j>2\varepsilon$
and report the final midpoints. With $l$ narrower levels left set
$a=13+3\lceil\log_2 M\rceil+l$ and $X=2^a$. At a coarser width we can afford this higher precision since
the blocks are smaller. Given coverage on entry,
iterate~\eqref{eq:mistake-contract} from $\Phi_0\le M$ to get
$\E\Phi_L\le Mq^{-L}+132M/X\le133M/X$. By \cref{lem:interval-stage}
the chance of first excluding an observable mean here is at most $(16/15)133M/X$.
Summing gives at most $2(16/15)133/(2^{13}M^2)<1/(20M^2)$.
This leaves $1/(20M^2)$ for the fresh circuit
(\cref{lem:shared-qsvt-compile}). Retention already includes circuit error.

Each of $O(a/\log q)$ stages uses $O(q^2a^3)$ fresh inputs
one at a time or $O(a^2)$ together at $q=2$ by \cref{thm:l2-engine}.
Since $w>2\varepsilon(4/3)^l$, each input costs
$K=O(a^2(9/16)^l/(\varepsilon^2\log q))$ copies.
The batch sizes are thus $K$ and $O(a^2K)$.
For the total cost, multiply by the stage count and sum over widths.
Geometric decay absorbs every fixed power of $1+l$, leaving
$O(q^2\varepsilon^{-2}\log^6 M/\log^2 q)$ samples on fresh inputs.
Retention uses
\[
 O\!\left(\varepsilon^{-2}\sum_{l\ge0}
      (9/16)^l(\log M+l)^5\right)
 =O(\varepsilon^{-2}\log^5 M)
\]
copies. The nonnegative payoffs allow~\eqref{eq:fast-positive}
at $\eta=1/128$, so $b_*=O(1)$, $N=O(\log X)$ and the simulation
normalization is $O(M\sqrt{\log X})$. Thus \cref{par:counter-cost}
uses two layers of $O(M+\log X)$ bits and $\Ot(M)$ indexed calls
per stage. Each costs $\Ot(Kn+\sqrt K\,MS)$ gates by
\cref{lem:projective-phase}, including routing among $O(\log^2 X)$
inputs and scanning the counters. Sum over stages and widths.
\end{proof}

\input{app_general_circuits}
\input{app_space}

\begin{proof}[Proof of \cref{thm:main-general}]\phantomsection\label[subappendix]{proof:main-general}
Take $q=2$ in \cref{prop:single-pass-peeling,thm:probe-space}.
On fresh batches, filtering gives the stated space bound
in polynomial time. With $M$ probes instead, the unfiltered
fresh implementation uses
$\Ot(M^2 S/\varepsilon+Mn/\varepsilon^2)$ gates per run by
\cref{lem:shared-qsvt-compile}. All three fail with probability at most $1/(5M^2)$
per run. Use \cref{lem:median-amp} with
$O(1+\log(1/\delta)/\log M)$ independent runs.
\end{proof}

%% file: app_general_circuits.tex
\Needspace{5\baselineskip}
\subsection{Circuits for the empirical tests and the fresh algorithm}\label[subappendix]{subsec:general-circuits}

\begin{definition}[Block encoding]\label[definition]{def:block-encoding}
The \emph{zero block} $\bra{0^a}U\ket{0^a}$ of a unitary on data and
$a$ auxiliaries encodes $A$ at scale $\alpha$ and error $\eta$ if
$\opnorm{A-\alpha\bra{0^a}U\ket{0^a}}\le\eta$~\cite[Sec.~4.1]{GSLW19}.
\end{definition}

\begin{lemma}[Circuit complexity of one run]\label[lemma]{lem:shared-qsvt-compile}
\resultmark{Lemma}{Gate cost of one run}
Suppose each $O_i$ is the zero block of a unitary $U_i$ with at most
$S\ge1$ ancillas and $S$ one- or two-qubit gates. Descriptions have
length polynomial in $n,M,S,1/\varepsilon$ and entries including phases
are uniformly computable to $p$ bits in time polynomial in the length
and $p$. We can sample a fresh run within total variation $1/(20M^2)$
using $\Ot(q^2(M^2S/\varepsilon+Mn/\varepsilon^2))$ Clifford+$T$ gates,
$\poly(n,M,S,1/\varepsilon)$ bit operations and
$M+O(S+\log(M/\varepsilon))$ extra qubits.
\end{lemma}

The gate bound allows a separate probe for every label.
\Cref{subsec:probe-space} will remove that cost in qubits.
Here $\Ot$ suppresses logarithms in $n,M,S,1/\varepsilon$. We use
three operations on blocks. To average them with weights $w_i$,
prepare amplitudes $\sqrt{w_i}$, apply the indexed
unitaries and undo preparation. Use phases for signs and flip
a clean bit for zero padding. In a depth-first traversal, compute
and erase prefix flags, rotating each bit by subtree masses
(identity at zero mass). For $d$ leaves this needs $O(d)$ gates,
$O(\log d)$ flags and one controlled call per leaf. For products and
simulation the issue is how to reuse the same workspace.

\begin{lemma}[Products]\label[lemma]{lem:reusable-product}
We can encode a product of $m$ zero blocks on $a$ shared auxiliaries
with one call to each unitary, $O(m(a+\log(2m)))$ other gates and
$O(a+\log(2m))$ auxiliary qubits.
\end{lemma}
\begin{proof}
After each call coherently increment a clean
$\lceil\log_2(m+1)\rceil$-bit counter if the shared register is nonzero. A later call can clear the
register but the counter cannot wrap, so only successes reach zero.
A length in superposition can control calls and increments.
\end{proof}

\begin{lemma}[Clean simulation]\label[lemma]{lem:clean-sim}
Let $A$ be an exact Hermitian zero block on $a$ auxiliaries. For rational $t$
and \mbox{$0<\xi<1$}, set $r=\max\{1,\lceil2|t|\rceil\}$ and
$m=\lceil2\log_2(4r/\xi)\rceil$. Simulating $e^{-\mathrm i tA}$ to
vector error $\xi$ even with a reference takes $O(rm)$ controlled
calls and inverses, $O(rm(a+\log m))$ other gates and
$O(a+\log m)$ qubits returned clean within this error.
\end{lemma}
\begin{proof}
Use Taylor simulation~\cite[Eqs.~(3), (13)--(15)]{BCCKS15}.
For $x=t/r$, encode $B=\tfrac12\sum_{j=0}^m(-\mathrm i x A)^j/j!$
by $W$ using \cref{lem:reusable-product} with coherent length and
zero padding ($e^{|x|}/2<1$). For $R$ flipping the phase on clean
workspace, $-WRW^\dagger RW$ has zero block $3B-4BB^\dagger B$,
equal to $U=e^{-\mathrm i xA}$ at $B=U/2$.
Since $\opnorm{B-U/2}\le2^{-m-1}$, telescoping on contractions
gives block error at most $8\cdot2^{-m}$. Taking the inner product
with the ideal output bounds squared vector error by twice this,
at most $(\xi/r)^2$. Sum over $r$ steps reusing the workspace.
\end{proof}

\begin{proof}[Proof of \cref{lem:projective-phase}]\phantomsection\label[subappendix]{proof:projective-phase}
Resolving $1/\sqrt K$ calls for evolution times up to
$\Ot(\sqrt K)$. We first construct the distribution of times,
then group copies so we can implement it without routing all $K$
copies at each time step.
Apply Sinha's convolution of two-point laws~\cite{Sin25}
at each dyadic spacing. Take $c=1+\log_2 X$. Round $64\sqrt K$ up to
a power of two $m$, then $cm$ up to a power of two $D$. Prepare amplitudes
proportional to the coefficients of
\[
 f(z)^c=\sum_{j<D} a_j z^j,\qquad
 f(z)=\prod_{b=0}^{\log_2 m-1}\frac{1+z^{2^b}}2
     =m^{-1}\sum_{j=0}^{m-1}z^j
\]
(cf.~\cite[App.~A]{OS25window}). Apply
$\sum_j\proj j\otimes e^{\mathrm i j\bar O_i}$ followed by the inverse
Fourier transform. On eigenvalue $\lambda$, outcome $y$ has probability
$|f(e^{\mathrm i x_y})|^{2c}/(D\sum_j a_j^2)$ where
$x_y=\lambda-2\pi y/D$ reduced to $[-\pi,\pi)$. For
$|x_y|\ge1/(4\sqrt K)$ the geometric sum gives
$|f(e^{\mathrm i x_y})|\le\pi/(m|x_y|)\le1/4$.
Since $\sum_j a_j^2\ge1/(cm)$ and
$D^{-1}\sum_y|f(e^{\mathrm i x_y})|^2=1/m$ by Parseval,
the tail costs at most $c\,16^{1-c}\le1/(2X)$. Round the principal
phase to a dyadic within $1/(4\sqrt K)$, with no wraparound on
success since $|\lambda|\le1$. Tracing out the batch mixes the laws
with their spectral probabilities.

Routing all $K$ copies for every unit of time would cost
$\Ot(K^{3/2}n)$ gates. To avoid that cost, divide the copies into $J=K/b$ groups of size
$b=2^{\lfloor(\log_2 K)/2\rfloor}$. Their averages $B_{ig}$ commute,
so on label $(i,j)$ implement
\begin{equation}\label{eq:grouped-powers}
 e^{\mathrm i j\bar O_i}=\prod_{g=1}^J
 e^{\mathrm i(D/J)(j/D)B_{ig}} .
\end{equation}
For $(j/D)B_{ig}$ route a uniform group member to the front by
$b-1$ controlled register swaps on a tree, apply indexed $U_i$ and
unroute. Compare a uniform integer in $[0,D)$ with $j$ for the weight.
With $D=O(\sqrt K\log X)$, \cref{lem:clean-sim,lem:app-synthesis}
at total vector error $1/(2X)$ cost
\begin{equation}\label{eq:grouped-cost}
 \Ot((J+D)(bn+\Xi))=\Ot(Kn+\sqrt K\,\Xi)
\end{equation}
gates and $O(S+\log(MKD))$ workspace, including preparation and Fourier
transform. The error adds at most $1/(2X)$ in total variation.

To encode the actual $E_i$, copy the label by CNOTs and run the
compiled sampler controlled by this copy, keeping the original
label intact. We reverse the actual circuit, including the finite
approximations to its gates. Flip a clean flag on rejection using
the untouched label $i$ and outcome $y$. Undo the sampler and label
copy. The zero block is exactly $E_i$. Flip instead on acceptance
for $I-E_i$. The lookup adds $O(MD)=\Ot(\sqrt K\,M)$ gates to~\eqref{eq:grouped-cost}.
For the alarm predicate, tabulate the comparison of each dyadic
$z_i$ with the rational cutoff.
\end{proof}

\begin{proof}[Proof of \cref{lem:shared-qsvt-compile}]
Set $v_i=32u(\hat c_i-1/4)$ or zero at entry. By \eqref{eq:binary-overview}
we can average blocks of \cref{lem:projective-phase} to encode
$H=\tfrac u2\sum_i(v_iI+Z_i)E_i$ up to a scalar at scale
$t=\tfrac u2\sum_i(|v_i|+1)$.

Normalization can make weak readings large. To bound the cost
of all $N=O(q^2\log^5(M/\varepsilon))$ shots on every branch,
abort with a fixed record if any average satisfies
$(2u_jy_{ji})^2>C\log(MN)/s$ (round the cutoff up dyadically).
Given the history, $2u_j y_{ji}$ averages at least $s$ independent
draws in $[-2,2]$ with expectation $O(u_*)=O(s^{-1/2})$. Hoeffding and a union bound
cost $1/(40M^2)$ for large $C$. Until then $\sum_k|a_{jk}|=O(s)$
and $u_j/u_k\le2$ on its support give
$|v_i|=O(\sqrt{s\log(MN)})$, hence $t=O(M\sqrt{\log(MN)})$.

Apply \cref{lem:clean-sim,lem:app-synthesis} at error $1/(40M^2N)$
per shot with controls added before synthesis. All weights and fields
have polynomial bit length. By \cref{app:subsec-classical} errors add.
Use $K=\Ot(\varepsilon^{-2})$ and $\Ot(M)$ indexed calls per shot
and reuse workspace.
\end{proof}

%% file: app_space.tex
\Needspace{7\baselineskip}
\subsection{Using the space of a batch}\label[subappendix]{subsec:probe-space}

Few alarms on the input need not mean few alarms during a pulse.
Sharing probes as in \cref{sec:pauli-sharp} requires a bound on
\emph{every} state. We filter out subspaces where many alarms can ring
and use a pilot experiment to choose how much to filter.

\begin{theorem}[Space for general observables]\label{thm:probe-space}
Under the assumptions of \cref{thm:main-general}, for any power of two
$2\le q\le M$ we can use
\[
 O\!\left(\frac{q^2\log^5 M\,\log(M/\delta)}{\varepsilon^2\log^2 q}\right)
 \quad\text{total samples and}\quad
 O\!\left(S+\frac{n\log^2 M}{\varepsilon^2\log q}\right)
 \quad\text{live qubits in total}.
\]
The batch size is $O(\varepsilon^{-2}\log^2 M/\log q)$ and the time
is polynomial.
\end{theorem}

\begin{proof}
Fix one stage. Put $P=M^{-1}\sum_i E_i$, $C=I-P$ and
$A=M\Tr(\omega P)=\Phi_r$. Applying $Q=C^{T-1}$ suppresses large
eigenvalues of $P$. For $R'_i=QE_iQ/2$ and $D'_i=R'_i/2$ we get
\[
 \sum_i D'_i=\tfrac M4 P(I-P)^{2T-2}\preceq \tfrac W4 I,
 \qquad W=M/T,
\]
since $x(1-x)^{2T-2}\le1/T$ on $[0,1]$. Increasing $T$ lowers
the cost of the bins but can distort the alarm probabilities.
We must make $W$ comparable to $A$ without knowing $A$.

On each of $H=4096(1+\log_2 q)$ independent pilot batches repeatedly
apply the block encoding of $C$ and check for zero ancillas. A success
takes $\tau$ to $C\tau C$ before normalization. Stop at the first
failure or at $X$ steps, whichever comes first. Let $T$ be the
$(1+H/1024)$th smallest stopping time. Failure by $j<X$ has probability
$p_j=1-\Tr(\omega C^{2j})\le2jA/M$. Thus small $A$ makes early failures rare.
A long wait tells us we can afford a stronger filter.

In the proof draw the times by inverting the distribution function
on independent uniforms. The corresponding order statistic $U$
satisfies $p_{T-1}<U$. If $T<X$, then $U\le p_T\le2TA/M$.
These two inequalities let us bound $W$ without observing $A$,
\[
 M/X\le W\le M/X+2A/U,\qquad \E W\le M/X+2048A ,
\]
since the beta law of rank $1+H/1024$ among $H$ uniforms gives
$\E(1/U)=H/(H/1024)=1024$. This explains the choice of an
interior order statistic. Taking the earliest failure would replace
$U$ by a minimum whose reciprocal has infinite expectation.

For a purification $\phi$ of $\omega$, $\|(I-Q)\phi\|^2\le p_{T-1}$,
so $b_i'=\Tr(\omega R_i')$ satisfies $|b_i'-b_i|\le\sqrt U$.
The binomial lower tail gives
$\Pr(U>1/256)=\Pr(\operatorname{Bin}(H,1/256)\le H/1024)\le1/(512q)$.
Even then $\sum_i(b_i+b_i')\le A$ since $Q$ commutes with $P$. Hence
\begin{equation}\label{eq:flip-count-pilot}
 \E\#\{i:|b_i'-b_i|>1/16\}\le A/(32q).
\end{equation}

The pilot therefore supplies both the uniform bound $W$ needed by
\cref{prop:compressed-readout} and a bound on how many alarm decisions
the filter can spoil. Given
the pilot, fix the schedule of \cref{cor:full-path}
with $\gamma=1$, $v=0$, $g=\lceil2\log_2 X\rceil$, $r=C_*qg$,
unit multipliers and a power of two $u_*$ with $u_*^2\asymp1/r$
sufficiently small. For each strength $u$ use the least power of
two $k\ge nK+\log_2(1/u)$ in \cref{sec:sharp-progress}. Write
$L_{\rm slot}$ for the slot count in~\eqref{eq:readout-switch}.
Scale the coupling to $2u/\sqrt{L_{\rm slot}}$, keeping the field fixed.
With offset mesh $2u/(\sqrt{L_{\rm slot}}X)$ we have $M(u/X)^2\le u^2W$,
and \eqref{eq:two-circuits} gives~\eqref{eq:fresh-properties}.
At step $j=0$ use no field and one slot since $Wu_0^2\le M4^{-g}u_*^2\le\zeta$.
By~\eqref{eq:cold-start} and~\eqref{eq:two-circuits} the initial bias
has norm $O(u_0^2(\sqrt M W+\sqrt W))=O(u_*^2\sqrt W)$.

For large $C_*$ this gives $\E\|\bar h-b'\|^2\le 2^{-20} W/q$,
and~\eqref{eq:path-tail} gives $\Pr(|\hat h_i-\bar h_i|>1/32)\le1/X$.
Outside the pilot and reading exceptions each
label counted in~\eqref{eq:soft-moments} has
$|\bar h_i-b_i'|\ge7/32-1/16-1/32=1/8$, costing $1/64$ or more
in squared error. Hence
\[
 \E N_{\rm err}\le 2^{-14}\E W/q+A/(32q)+M/X
 \le A/(2q)+2M/X .
\]

This recovers~\eqref{eq:mistake-contract} in $O(q^2g^3)$ batches,
including $O(\log q)$ pilots. The space saving costs extra gates. Average $I-E_i$ for $C$ and encode
$QE_iQ$ in $O(X)$ calls by \cref{lem:reusable-product}.
Slots and fields are polynomial by~\eqref{eq:readout-switch},
\eqref{eq:affine-path} and $|y_{ji}|\le\sqrt{L_{\rm slot}}/u_j$.
Since $K=\Omega(\log X)$ the bins fit in $O(nK)$ qubits.
Use the same compiled effects for the pilot and the filtered tests.
Allow total variation error $1/(10M^2)$ per run including the pilot
and synthesis of the uniform average
(\cref{app:subsec-classical,subsec:general-circuits}).
Sum as in \cref{prop:single-pass-peeling} and use \cref{lem:median-amp}.
\end{proof}

%% file: app_causal_lb.tex
\Needspace{7\baselineskip}
\section{Lower bounds on total samples and batch size}\label[appendix]{app:causal-lb}

Let $N$ bound the worst-case expected sample count and $B$ the
batch size. Allow unlimited computation and only classical records
between batches. Even if the algorithm concentrates its measurements
on a few labels, we can compare it to many alternatives at once.
Compute the divergence \emph{from} a fixed reference, so the histories
we average over are independent of which alternative we drew.

\begin{lemma}[From one batch to an adaptive transcript]\label[lemma]{lem:batch-divergence}
\resultmark[subsection]{Lemma}{From one batch to an adaptive transcript}
Suppose that for every measurement on $2B$ copies, the relative
entropy of its outcome law under the reference with respect to
its law under a random alternative is at most $h$ on average over
the alternative. Then the corresponding average for full adaptive
transcripts is at most $Nh/B$. The same bound holds if $N$ bounds
expected cost only under the reference.
\end{lemma}
\begin{proof}
Charging $h$ per batch could waste a factor $B$. Fix a reference
history before a nonempty batch. On fresh copies run just the rule
for that batch repeatedly, resetting to this history each time and
keeping the same alternative. Stop when the cost reaches at least
$B$ copies and pad to $2B$. Under the reference let $t$ be the expected
number of repetitions, $c$ the expected cost per repetition and $D_0$
its average divergence. Conditioning on reaching each repetition gives
$tc\ge B$ and $tD_0\le h$ by the chain rule, since under the reference the chance
of reaching a repetition is independent of the alternative. Summing
$D_0\le ch/B$ over reference histories proves the claim, by truncation
if needed.
\end{proof}

If we append the hidden label to both transcripts the average
becomes a single divergence. An event of probabilities $p,q$ with $p-q\ge1/6$ gives divergence
at least $D(\mathrm{Ber}(p)\|\mathrm{Ber}(q))\gtrsim\ln(1/q)$.
Indeed the binary divergence is at least $p\ln(1/q)-\ln 2$ and
also at least $2(p-q)^2$ by Pinsker's inequality.

To bound $h$ we will often apply uncertainty to the measurement
itself. For reference state $\alpha>0$ and effect $E_y$ of probability
$p_y=\Tr(\alpha E_y)>0$, the state $A_y=\sqrt\alpha E_y\sqrt\alpha/p_y$
averages to $\alpha$. Every alternative $\beta$ has likelihood ratio
$r_y=\Tr(A_y\alpha^{-1/2}\beta\alpha^{-1/2})$ on this \emph{same}
state, so one uncertainty bound can constrain the entire list.
For continuous outcomes read probabilities as densities.

The likelihood ratio has reference mean one. A few large values
can nevertheless spoil a second moment bound.
We may replace $r$ by any $0\le f\le r$ in that bound, paying for
the mass removed. With expectations under the reference,
\begin{equation}\label{eq:lb-clipped}
 D=\E[-\ln r]\le 1-\E f+2\E(f-1)^2+
 \E[\mathbf1_{\{r<1/2\}}\ln(1/r)] .
\end{equation}
Indeed $-\ln r\le-\ln f\le1-f+2(f-1)^2$ for $f\ge1/2$ by Taylor's
theorem. For $f<1/2$ the quadratic $1-f+2(f-1)^2$ is at least one.

\input{app_signs}
\input{app_batch}

%% file: app_signs.tex
\Needspace{9\baselineskip}
\subsection{Learning Pauli signs}\label[subappendix]{subsec:pauli-lower}

The uncertainty disk of \cref{sec:uniform-overview} limits both
how many Pauli means can have a given magnitude and how sensitive a
measurement can be to their signs. The $2n$ strings
$P_{2j-1}=Z_1\cdots Z_{j-1}X_j$ and $P_{2j}=Z_1\cdots Z_{j-1}Y_j$
pairwise anticommute. Hence, by duality,
\begin{equation}\label{eq:sign-anticomm}
 \left(\sum_i x_iP_i\right)^2=\|x\|_2^2 I\quad(x\in\R^{2n}),
 \qquad \sum_i\Tr(A P_i)^2\le1\quad\text{for every state }A.
\end{equation}

\begin{proposition}[Pauli signs with known magnitudes]\label[proposition]{prop:sign-kl}
\resultmark{Proposition}{Learning signs given all magnitudes}
Let $M\ge2$, $0<\varepsilon\le1/4$ and $0<\delta<1/2$. For some $M$ Paulis on
at most $M$ qubits, shadow tomography requires
\[
 N=\Omega\!\left(\frac{\log(M/\delta)}{\varepsilon^2}
       \max\left\{1,\frac{\min\{M,\varepsilon^{-2}\}}{B}\right\}\right)
\]
even given all Pauli magnitudes, including those off the list.
\end{proposition}

\begin{proof}
Put $b=2\varepsilon$ so every sign matters. To encode many
signs at once, partition the labels into $\lceil M/d\rceil$ blocks
$J$ of size at most $d=\min\{M,\lfloor1/(4b^2)\rfloor\}$.
This keeps $b\sqrt{|J|}\le1/2$. Give each block its own
$\lceil|J|/2\rceil$ qubits and use the first $|J|$ strings above.
For $s\in\{\pm1\}^M$ take the product of the following states.
Writing $L$ for the dimension of block $J$, we have by~\eqref{eq:sign-anticomm}
\[
 \tfrac12 I\preceq L\rho_{s,J}=I+b\sum_{i\in J}s_iP_i\preceq\tfrac32 I .
\]
Pauli orthogonality and factorization give $\langle P_i\rangle=bs_i$ and
sign-independent magnitudes on every Pauli.

Following~\cite[Lem.~6.1]{TS26}, compare uniform $s$ to $s^i$
obtained by flipping an independent uniform index $i$.
Append $(s,i)$ to both transcripts. Given $s$, the reference history
is independent of $i$. Given $s^i$, the alternative transcript is independent of $i$ and
$s$ is a uniform wrong neighbor.
Thus decoding $s$ has probability at least $1-\delta$ versus at most
$\delta/M$, forcing divergence $\Omega(\ln(M/\delta))$.
It remains to upper bound the same divergence. For any $K$-copy
measurement with laws $p_s$, we show
\begin{equation}\label{eq:sign-kl-batch}
 \sum_{i\in J} D(p_s\|p_{s^i})=O(b^2 K\min\{K,d\}).
\end{equation}
At $K=2B$, sum over blocks and average over $i$. For each fixed
$s$, \cref{lem:batch-divergence} then bounds transcript divergence by $O(b^2N\min\{1,B/d\})$, as required.

Absorb unchanged blocks into the measurement. Write $\rho=\rho_{s,J}$
and $I+X_i=\rho^{-1/2}\rho_{s^i,J}\rho^{-1/2}\succeq I/3$.
By~\eqref{eq:sign-anticomm}, $\|\sum_{i\in J}x_iX_i\|_\infty\le4b\|x\|_2$.
For each $i$ separately, imagine measuring $X_i$ on all $K$ registers
of the outcome state $A_y$ for $\rho^{\otimes K}$.
The outcomes $U_j$ give the likelihood ratio and its linear term
\[
 r_i=\E\!\left[\prod_j(1+U_j)\mid y\right],\qquad
 t_i=\E\!\left[\sum_j U_j\mid y\right].
\]
By duality each marginal of $A_y$ gives a vector of $X_i$ means
of norm at most $4b$. Adding the $K$ vectors gives
$\sum_{i\in J}t_i^2\le16b^2K^2$. Since $\E A_y=\rho^{\otimes K}$ and $\Tr(\rho X_i)=0$,
the $U_j$ are independent and centered before conditioning on $y$.

By Jensen and $-\ln(1+u)\le-u+O(u^2)$ on $u\ge-2/3$,
$-\ln r_i\le-t_i+O(Kb^2)$. Averaging proves~\eqref{eq:sign-kl-batch}
for $K\ge d$. For $K<d$ we need the joint bound on the linear terms.
Distinct monomials in the product are orthogonal before conditioning,
as some centered factor occurs only once. Thus for
$v=\E U_1^2\le16b^2$ and $Kv\le4$, Jensen gives
\[
 \E(r_i-1-t_i)^2\le (1+v)^K-1-Kv=O(K^2b^4).
\]
When $r_i<1/2$ we have $\ln(1/r_i)>\ln 2$. The earlier
Jensen bound then gives
$\ln(1/r_i)\le(\ln r_i)^2/\ln 2=O(t_i^2+K^2b^4)$.
Hence~\eqref{eq:lb-clipped} with $f=r_i$ gives
$D(p_s\|p_{s^i})=O(\E t_i^2+K^2b^4)$. Sum and use $db^2\le1/4$.
\end{proof}

\begin{corollary}[Optimal copy count with pairs]\label[corollary]{cor:pair-benchmark}
\resultmark{Corollary}{Optimal cost with pairs}
For the parameters in \cref{prop:sign-kl}, the minimax copy count over all
widths and lists of $M$ Paulis is
$\Theta(\varepsilon^{-2}\min\{M,\varepsilon^{-2}\}\log(M/\delta))$
both for adaptive pairs given only the list and for single-copy measurements
given all exact Pauli magnitudes.
\end{corollary}

\begin{proof}
Take $B=2$ for the lower bound. Measure separately for $M\le\varepsilon^{-2}$.
Otherwise use state search~\cite{KGKB24,CGY24}. If needed, Bell sampling on
pairs estimates all $\mu_i^2$ to $\varepsilon^2/8$. Find a net state $\sigma$
whose squared Pauli means $\nu_i^2$ fit these values to $\varepsilon^2/4$, possible
by slack at $\rho$. Estimate $\mu_i\nu_i$ on $\rho\otimes\sigma$ with one
unknown copy per shot and divide by
$\nu_i$~\cite[Alg.~1, Rem.~1]{CGY24}, returning zero when $|\nu_i|\le
\varepsilon/2$ since then $\mu_i^2\le5\varepsilon^2/8$. Both Bell stages
achieve error $\varepsilon^2/8$ with $O(\varepsilon^{-4}\log(M/\delta))$
copies by Hoeffding and a union bound.
\end{proof}

The preceding single-copy protocol can tailor its measurements
to the magnitudes. Without that information, even learning the $2n$
strings in~\eqref{eq:sign-anticomm} by adaptive single-copy or
nonadaptive two-copy measurements takes $\Omega(n\varepsilon^{-2}\log(1/\delta))$ copies for
$\delta\le1/3$, $\varepsilon\le1/4$. Adaptivity here concerns
the measurement protocol. The \emph{list} stays fixed. Allowing
online queries~\cite{COPW26} can force a sample budget of
$\Omega(\sqrt{\min\{n,M\}})$ at fixed small error even for commuting
Paulis on diagonal states~\cite{WLWY26}.

Compare $(I+uP_i)/2^n$ and $(I+vP_i)/2^n$ with $(u,v)=(0,3\varepsilon)$
for singles and $(2\varepsilon,-2\varepsilon)$ for fixed schedules
of singles and pairs~\cite{CCHL22,CGY24,CGZ24}. For each $K$-copy
measurement the likelihoods $p_i,q_i$ relative to the mixed law
satisfy $q_i\ge1/4$ and
\[
 \sum_i(p_i-q_i)^2=(u-v)^2\sum_i
 \Tr\!\left(A_y\sum_{j=1}^K P_i^{(j)}\right)^2\le K^2(u-v)^2
\]
by~\eqref{eq:sign-anticomm}. Singles have no quadratic term and
for pairs it cancels since $u^2=v^2$.
Integrating $\sum_i(p_i-q_i)^2/q_i$ bounds the sum of divergences
by $O(\varepsilon^2)$. Truncate after $\lfloor8N\rfloor$ measurements,
continuing fixed schedules past the output if needed. The chain rule
gives summed divergence $O(N\varepsilon^2)$ since adaptive singles
have a common reference and fixed schedules ignore outcomes.
Success on the first input within this prefix has probability at
least $1-\delta-1/8$ versus at most $\delta$ on the second, costing
$\Omega(\ln(1/\delta))$ divergence per comparison.

These bounds show that some lists need pairs and adaptation.
We now construct the single list of $n^2$ Paulis promised in
\cref{sec:pauli-result}. One large block makes both resources necessary.
Smaller blocks keep enough independent signs to make even the adaptive
upper bound tight. For the same $\varepsilon,\delta$ and $n\ge16$
put $q=\lfloor\sqrt n/2\rfloor$. On disjoint registers
take $q$ blocks of $2q$ anticommuting strings and one block of
$n-2q^2\ge n/2$. These $n$ rows $P_i$ use $\lceil n/2\rceil$ qubits.
On the rest choose $n$ distinct $Z$ strings $D_a$, including $I$.
Ask for all $P_i\otimes D_a$. For each block $J$,
\[
 \sum_{i\in J}\max_a\mu_{ia}^2\le1 ,
\]
since choosing a maximizing column in each row still gives an
anticommuting family. Bell sampling estimates all squares to error $\varepsilon^2/4$.
Return zero for entries estimated below $\varepsilon^2/2$.
Each surviving row contributes at least $\varepsilon^2/4$ to the sum.
Cap the count at $4/\varepsilon^2$ per block even if the pilot fails.
Read one row per block in parallel, all columns at once.
For $n\le\varepsilon^{-2}$ skip screening and read all rows.
Hoeffding and a union bound give
\[
 O\big(\varepsilon^{-2}\min\{n,\varepsilon^{-2}\}\log(n/\delta)\big)
 \quad\text{copies.}
\]
The large block's identity column forces the preceding
$\Omega(n\varepsilon^{-2}\log(1/\delta))$ bounds for singles and
fixed pairs. For adaptive pairs take
$d=\min\{n-2q^2,\lfloor1/(16\varepsilon^2)\rfloor\}$.
In the identity column use the first $d$ rows of every small
block if $d\le2q$, or of the large block alone otherwise.
Either choice realizes \cref{prop:sign-kl} with block size $d$
on at least $q=\Theta(\sqrt n)$ labels, retaining the logarithm
even for small $d$. Unused qubits may be maximally mixed.
This matches the upper bound even given all magnitudes.

%% file: app_batch.tex
\Needspace{8\baselineskip}
\subsection{Two different lists for the two resources}\label[subappendix]{subsec:weyl}

We give a commuting Pauli instance of Aaronson's classical lower
bound~\cite{Aar18}, allowing an expected sample budget.
On $\lceil\log_2(M+1)\rceil$ qubits of total dimension $d$,
take $M$ distinct nonidentity diagonal Paulis $P_j$.
Compare $I/d$ with $\rho_j=(I+3\varepsilon P_j)/d$ for
$\varepsilon\le1/4$. Only $\langle P_j\rangle$ changes, by $3\varepsilon$.
The $M$ success events for these alternatives are disjoint, and their
union has probability at most $\delta$ under $I/d$. Some event has
probability at most $\delta/M$ there and at least $1-\delta$ under
its own alternative. A basis string simulates one copy. The chain rule up to
the stopping time gives
\[
 \Omega(\ln(M/\delta))
 \le N D(\rho_j\|I/d)\le9N\varepsilon^2
\]
by data processing and the classical $\chi^2$ bound. Measuring
in the common basis attains this bound by Hoeffding and a union
bound. One copy at a time suffices.

For the batch lower bound we use the Weyl construction of
N\"oller et al.~\cite[Eq.~(8), Prop.~8 and discussion after Thm.~9]{NTGK25}.
One distribution of alternatives will work for every batch size,
even when earlier answers determine that size.
Choose a prime $\sqrt M/2<p\le\sqrt M$ for large $M$.
On one $p$-level system take the Hermitian real and imaginary parts
of one Weyl operator per nonidentity adjoint pair, padding the $p^2-1$
tests to $M$. Extend the unitaries by the identity on unused basis
states of $\lceil\log_2p\rceil$ qubits. Modular shifts and phases
take $\poly(\log p)$ gates. A phased average of the unitary and
its adjoint encodes each part. Errors of $1/10$ in the two parts
give magnitude error at most $\sqrt2/10<\eta=1/7$.

Let $X\ket x=\ket{x+1}$ and $Z\ket x=e^{2\pi\mathrm i x/p}\ket x$. For
$W=(XZ^a)^b$ with uniform $a\in\mathbb F_p$ and
$b\in\mathbb F_p^\times$, compare $I/p$ and
$\rho_W=(I+3\eta(W+W^\dagger))/p$ on the first $p$ levels.
The magnitude for $W$ changes from zero to $3\eta$.
For any measurement on $B<p$ copies, write $p_0,p_W$ for its
outcome laws. We recall the prime case of the moment argument
in~\cite{NTGK25}. For $1\le m\le B$ and a balanced sign vector
$\tau\in\{\pm1\}^{2m}$,
\[
 \Big\|\E_W\bigotimes_{j=1}^{2m} W^{\tau_j}\Big\|_\infty
 \le\frac1{p-1}.
\]
Indeed the shift on a basis string $x$ has phase exponent
$ab(\tau\cdot x+mb)$ modulo $p$, since $\sum_j\tau_j=0$.
Averaging over $a$ leaves only $\tau\cdot x+mb=0$.
At most one nonzero $b$ survives. At $x+b\tau$ the reverse shift $-b$
satisfies the same condition, giving a partial permutation scaled by
$1/(p-1)$.

Expand $p_W/p_0-1$ at one outcome using its normalized effect.
Every term on $m$ active copies, before its coefficient, is a trace
against a tensor product of $W$ and $W^\dagger$. Its squared modulus
pairs each factor with its adjoint and thus uses the balanced moment.
So the $L^2(W)$ norm is at most $1/\sqrt{p-1}$.
The triangle inequality and averaging over outcomes give
\[
 \E_W\chi^2(p_W\|p_0)
 \le\frac{((1+6\eta)^B-1)^2}{p-1}
 \le\frac{(6\eta B e^{6\eta B})^2}{p-1}.
\]
Since $\rho_W\succeq I/(7p)$, we have $p_W\ge7^{-B}p_0$ and
$D(p_0\|p_W)\le7^B\chi^2(p_W\|p_0)$. Apply the chain rule under
the null, whose histories are independent of $W$. We may pad
each measurement to $B$ copies for this bound. There are at most
$N$ nonempty batches in expectation. Test whether any estimated
magnitude exceeds $3\eta/2$. At success probability $2/3$ the two
transcript laws have total variation at least $1/3$. By Pinsker,
$1\lesssim NB^2e^{4B}/(p-1)$, and $N=\polylog M$ requires
$B=\Omega(\log M)$. This is immediate if $B\ge p$.

At finer precision a bound exponential in $B\varepsilon$ loses
a power of $1/\varepsilon$. Our construction in \cref{app:reflection}
uses moments controlled by $B\varepsilon^2$. To extend the result to pure inputs,
we first compare what a measurement can learn in the two models.

\input{app_symmetric}

\Needspace{8\baselineskip}
\subsection{The dependence of batch size on precision}\label[subappendix]{app:reflection}

To see the dependence on precision, we need a batch bound that
reflects typical outcomes. The largest likelihood ratio can grow
exponentially in $B\varepsilon$. We cap it and use trace moments to
show that little probability is lost. This gives a stronger tradeoff
even when the observables have short real circuits.

\begin{proposition}[General observables]\label[proposition]{prop:weyl}
\resultmark{Proposition}{Batch size for general observables}
Suppose $0<\varepsilon\le1/4$, $0<\delta<1/2$ and
$R=M\varepsilon^2/\ln M$ is sufficiently large.
There are $M$ real symmetric involutions on $O(\log M)$ qubits,
each with an $O(\varepsilon^{-2}\log^3 M)$-gate circuit, for which
every protocol requires
\[
 N=\Omega\!\left(\varepsilon^{-2}R^{2/5}\log(1/\delta)\right)
 \qquad\text{for batches of at most}\qquad
 B=\left\lfloor\frac{\ln R}{360\varepsilon^2}\right\rfloor.
\]
This also holds on unknown real pure inputs if $1/M\le\delta\le1/3$.
For fixed $0<\nu<1$, using $\varepsilon^{-2}\polylog M$ copies
requires batches of size $\Omega_\nu(\varepsilon^{-2}\log M)$
when \mbox{$M^{-(1-\nu)/2}\le\varepsilon\le1/4$}.
\end{proposition}

\begin{proof}
Take $d$ the least power of two at least $M^6$.
Compare $I/d$ with $(I+aO_i)/d$ for traceless involutions $O_i$,
uniform $i\in[M]$ and independent $a=\pm3\varepsilon$. The expectation
of $O_i$ changes from $0$ to $a$. Under the reference, success excludes
both signs and a failed estimate can match at most one. Thus
$|\widehat\mu_i-a|>\varepsilon$ has probability at least $1-\delta/2$
versus at most $\delta$. Put $k=2B$ and $\eta=R^{-2/5}$.
It suffices to bound average divergence by $O(\eta\ln R)$ for
every $k$-copy measurement. Indeed \cref{lem:batch-divergence} then gives $\ln(1/\delta)\lesssim(N/B)\eta\ln R$.
For $R\ge M^\nu/\ln M$ we have $\ln R=\Theta_\nu(\log M)$
and $R^{2/5}$ dominates any polylogarithm.

\paragraph{Capping large outcomes.}
Fix either sign. The likelihood uses the same empirical observable
$\bar O_i$ as the algorithm,
\[
 Z_i=(I+aO_i)^{\otimes k}
 =(1-a^2)^{k/2}\exp\!\big(k\operatorname{arctanh}(a)\bar O_i\big).
\]
Its norm grows exponentially in $k|a|$, but its fixed normalized
trace moments grow only exponentially in $ka^2\le(\ln R)/20$.
Cap the likelihood at $T=R^{1/4}$, writing $F_i=\min(Z_i,TI)$.
For an outcome state $A$ under the mixed reference, let
$f=\Tr(AF_i)\le r=\Tr(AZ_i)$. We construct one list such that
\begin{equation}\label{eq:batch-second}
 \E f^2=\E_A\Tr\!\left((A\otimes A)\frac1M\sum_i F_i\otimes F_i\right)
 \le1+\eta
\end{equation}
for either sign and every measurement, averaging over outcomes and $i$.
To see why this suffices, write $\tau=d^{-k}\Tr$. The omitted mass satisfies
\[
 1-\E f\le T^{-3}\tau(Z_i^4)
 =T^{-3}(1+6a^2+a^4)^k\le T^{-3}e^{7ka^2}\le\eta.
\]
Thus $\E(f-1)^2\le3\eta$ and $p=\Pr(r<1/2)\le12\eta$.
Jensen gives $\E(1/r)\le\tau(Z_i^{-1})=(1-a^2)^{-k}\le R$.
By~\eqref{eq:lb-clipped} and concavity of $\ln$, the divergence is at
most $7\eta+p\ln(R/p)=O(\eta\ln R)$.

\paragraph{One list for every measurement.}
To prove~\eqref{eq:batch-second}, we first choose a distribution of
observables and then extract one list that works for every measurement.
Write $d=2^l$. Take $O=U H^{\otimes l}U$ for the one-qubit Hadamard
$H$ and diagonal $U$ with $4k$-wise independent uniform signs.
Evaluate a random polynomial of degree below $4k$ over $\mathbb F_d$
and use one binary coordinate for the sign. Interpolation gives the
independence~\cite{Vad12}. Reversible Horner evaluation
and uncomputation use $O(kl^2)$ gates. Each field multiplication
uses binary convolution followed by linear reduction modulo a fixed
irreducible polynomial. Both use $O(l^2)$ Toffoli and CNOT gates
on fresh registers. A moment of order $2k$ uses at most $4k$
signs per entry.

Why not simply bound the norm of the tensor moment? Every
$O\otimes O$ fixes the same maximally entangled vector since $O$ is real.
We only need to test the moment on $A\otimes A$. Moreover $A$ averages
to the maximally mixed state, so repeated indices have little weight. Let $P$ project
onto strings of $k$ distinct basis labels and $A'=PAP$. For $|b|\le1$
put $G_b=\E_O (I+bO)^{\otimes2k}$. Then
\begin{equation}\label{eq:phase-moment}
 \Tr((A'\otimes A')G_b)\le1+\sum_{s=1}^{2k}(4k/\sqrt d)^s .
\end{equation}
Indeed fix $s$ active positions in the expansion. Decompose $A'$
into pure states of total weight at most one. For each product there
are four amplitude arrays, two bras and two kets, each of Euclidean
norm one. The $s$ active matrix entries have modulus $d^{-s/2}$ in
product. The sign average vanishes unless the $2s$ active indices
can be paired into equal labels. Sum absolute contributions over all
$(2s-1)!!$ pairings. Inactive positions already pair a bra and a ket.
A pair inside one array contributes zero by distinctness. Otherwise
each pair variable occurs in exactly two different arrays. Sum over
it by Cauchy--Schwarz, replacing those arrays by their partial
Euclidean norms. Iteration bounds the contraction by one.
Now $\binom{2k}s(2s-1)!!\le(4k)^s$, proving~\eqref{eq:phase-moment}.

We now draw the $M$ observables independently. Concentration
must hold for all measurements at once, so we need an operator
inequality before we can use~\eqref{eq:phase-moment}. Write $Y=F\otimes F$.
For $b=2a/(1+a^2)$, dropping the cap gives
\[
 0\preceq Y\preceq T^2 I,\qquad \E Y\preceq G_a,\qquad
 \E Y^2\preceq(1+a^2)^{2k}G_b\preceq R^{1/10}G_b .
\]
The last inequality uses $(I+aO)^2=(1+a^2)(I+bO)$.
To scale down the large directions of $G_b$ take $D_0=(I+G_b)^{-1/2}$.
Then $\E(D_0 YD_0)^2\preceq D_0(\E Y^2)D_0\preceq R^{1/10}I$.
Thus $X_i=D_0(Y_i-\E Y_i)D_0$ satisfies $X_i\preceq T^2I$ and
$\opnorm{\E X_i^2}\le R^{1/10}$. Apply matrix Bernstein~\cite[Thm.~1.4]{Tro12}
and undo the scaling to get
\[
 \frac1M\sum_i Y_i\preceq G_a+\tfrac{\eta}{8}(I+G_b)
\]
for both signs simultaneously with positive probability. Indeed the
failure probability is at most
\[
 2d^{2k}\exp\!\left(-\Omega\!\left(
 \frac{M\eta^2}{R^{1/10}+T^2\eta}\right)\right)<1 ,
\]
since the fraction is $M/(2R^{9/10})$ and $k\ln d=O(M(\ln R)/R)$.

Fix such a list. Test first on $A'\otimes A'$.
By~\eqref{eq:phase-moment} the result is at most $1+\eta/2$ since
$k/\sqrt d=o(\eta)$. To restore $A$, use
$\trnorm{A-A'}\le2\sqrt{\Tr((I-P)A)}$ by projecting a purification.
The expected discarded mass is at most $\binom{k}2/d$ since $A$ averages
to the maximally mixed state. As $\opnorm{Y_i}\le T^2$, restoring
both factors costs $O(T^2 k/\sqrt d)=o(\eta)$. This proves
\eqref{eq:batch-second} and the mixed-input assertion.

\paragraph{Passing to pure inputs.}
Apply \cref{lem:sym-transfer}. Under the null, fix a real basis
independently of the hidden label and sign. Under each alternative
use a real eigenbasis of the corresponding $O_i$. Under an alternative the hidden
expectation is exactly $a$ on every draw. Under the null it is
within $\varepsilon/2$ of zero except with probability $O(1/(d\varepsilon^2))$.
We need only consider
\mbox{$N=O(\varepsilon^{-2}R^{2/5}\ln(1/\delta))=O(M)$}.
Truncate at $\lceil24N\rceil$. Close each group as soon as it
uses at least $B$ copies. Pad all groups, including the last,
to $k=2B$ for a total of $O(N+B)=O(M)$ copies. Given the incoming
history, a padded group including its internal decisions is one
$2B$-copy measurement. The lemma replaces the input by fresh symmetric
batches at cost $O(M^2/d)$ in total variation.
Include the hidden label and sign. The event of finishing without
abort with $|\widehat\mu_i-a|>\varepsilon$ has probability at least
$1-\delta-1/24-o(1)$ under the null, and at most $\delta+O(M^2/d)$
under the alternative. Here $\delta\ge1/M$, so divergence is
$\Omega(\ln(1/\delta))$.

The transcript comparison is now in place. It remains to check
that capping also works for each fresh symmetric batch. Replace
$\tau$ by normalized trace $\tau_s$ on the symmetric subspace.
For each of
$A_0=I+aO_i,(I+aO_i)^4,(I+aO_i)^{-1}$,
\[
 \tau_s(A_0^{\otimes k})=(\Tr A_0/d)^k(1+O(k^2/d))
\]
by \eqref{eq:cycle-count}, since $\opnorm{A_0/\Tr A_0}=O(1/d)$.
The relative and capped densities use $Z_i,F_i$ divided by the
common $\tau_s(Z_i)=1+O(k^2/d)$. Two positions of the symmetric null
are uniform on the symmetric square by unitary invariance, giving
collision probability $2/(d+1)$. The average discarded mass can
therefore double, still costing only $O(T^2k/\sqrt d)=o(\eta)$.
The second moment, lost mass and inverse moment bounds gain factors
$1+O(k^2/d)=1+o(\eta)$, giving the same $O(\eta\ln R)$ divergence.
Under either law truncation allows at most $1+\lceil24N\rceil/B$
groups. By the chain rule $\ln(1/\delta)\lesssim(1+N/B)\eta\ln R$.
Absorb the first term since $\eta\ln R=o(1)$.
\end{proof}

%% file: app_symmetric.tex
\subsection{What a batch sees of a random pure input}\label[subappendix]{app:sym}
Drawing one random pure state and reusing it differs from giving
the algorithm copies of the ensemble-averaged state. Two copies of the
same pure state always pass a swap test. Two copies of the averaged
state need not. We will preserve symmetry \emph{within} each batch while
removing dependence \emph{between} batches.
Write $\Pi_k$ for symmetric projection and
\[
 W_k(\rho)=k!\Pi_k\rho^{\otimes k},\qquad
 Z_k(\rho)=\Tr W_k(\rho),\qquad \omega_k(\rho)=W_k(\rho)/Z_k(\rho).
\]
If $h=\opnorm\rho$, the permutation expansion gives
\begin{equation}\label{eq:cycle-count}
 1\le Z_k(\rho)=\sum_{\pi\in S_k}\prod_{c\ {\rm cycle\ of}\ \pi}
     \Tr(\rho^{|c|})
 \le\prod_{t=0}^{k-1}(1+th)\le e^{k^2 h/2}.
\end{equation}
Indeed $\Tr\rho^a\le h^{a-1}$. A new cycle costs one. Inserting the next letter
after an old one costs $h$.

\begin{lemma}[Fresh symmetric batches]\label[lemma]{lem:sym-transfer}
\resultmark{Lemma}{A random pure input and fresh symmetric batches}
In an eigenbasis of $\rho=\sum_i p_i\proj i$, draw
$\ket\psi=\sum_i s_i\sqrt{p_i}\ket i$ with independent fair signs
\emph{once}. For each Hermitian contraction $A$, $\langle A\rangle_\psi$ has mean
$\Tr(\rho A)$ over this ensemble and
$\Var_{s}(\langle A\rangle_\psi)\le2h$.
For $m^2h=o(1)$, a protocol on $m$ copies of $\ket\psi$ has its
averaged transcript law within $O(m^2h)$ in total variation of the
law obtained by supplying a fresh $\omega_k(\rho)$ to each measurement
on $k$ copies. The protocol can choose each measurement and its size $k$
from the preceding classical record.
\end{lemma}
\begin{proof}
The variance follows by expanding the signs and bounding
$4\sum_{i<j}p_ip_j(\operatorname{Re} A_{ij})^2$ by
$2h\Tr(\rho A^2)$. For the moment
$V_m=\E_s(\proj\psi)^{\otimes m}$, consider basis strings of $m$
distinct indices, as in~\cite[Obs.~2]{BS19}. A nonzero entry in
such a row requires the same parity of every multiplicity in the
column. The column must therefore permute the row. Both $V_m$
and $W_m$ have entry $\prod_{t=1}^m p_{i_t}$ there, with no cross
terms to repeated strings. This common block has trace at least
$1-\binom m2\Tr\rho^2$ by a union bound. Positivity and
\eqref{eq:cycle-count} give $\trnorm{V_m-W_m}=O(m^2h)$.

A globally symmetric state still correlates the batches. We control
these correlations by bounding \emph{each transcript} from below.
Fix one, padding its end to $m$ copies if needed. The effect factors
as $\bigotimes_t E_t$ with $E_t$ acting on $k_t$ registers. We claim
\begin{equation}\label{eq:sym-domination}
 \Tr\!\left[W_m\bigotimes_t E_t\right]\ge
 \prod_t\Tr(W_{k_t}E_t)\ge\prod_t\Tr(\omega_{k_t}E_t).
\end{equation}
Decompose the effects into rank-one terms, absorb $\sqrt\rho$ into
each register and project within each batch. This leaves the final symmetric projection unchanged.
For symmetric vectors
$v,w$ on $a,b$ registers,
\[
 \frac{(a+b)!}{a!\,b!}\|\Pi_{a+b}(v\otimes w)\|^2
     \ge\|v\|^2\|w\|^2 .
\]
For example, when $a=b=2$ the left side is
$\|v\|^2\|w\|^2+4\Tr(v_{(1)}w_{(1)})+|\langle v,w\rangle|^2$,
where $v_{(1)},w_{(1)}$ are the unnormalized one-register reductions.
These are the three possible exchange counts in \cref{fig:exchange}.

\begin{comparison}\figurehere
\includegraphics[width=.945\linewidth]{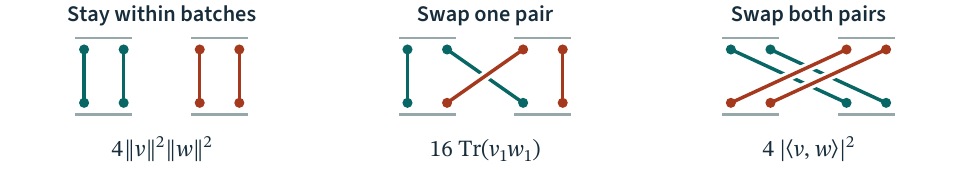}
\caption{The $24$ permutations in $4!\|\Pi_4(v\otimes w)\|^2$,
before dividing by $2!\,2!$. Short bars group the two registers
of each batch. To exchange one pair, choose a register on each side
and order the two outputs in each batch. This gives $2\cdot2\cdot2!\,2!=16$
permutations. Here $v_1,w_1$ denote the one-register reductions.}
\label{fig:exchange}
\end{comparison}

In general, permutations internal to the two blocks give the right
side. Every other permutation exchanges $j$ registers up to internal
permutations. Its contribution is the trace of a product of positive
$j$-register reduced matrices, hence nonnegative~\cite{CGY24}.
Combine two batches at a time to get~\eqref{eq:sym-domination}.
The argument applies pointwise to densities of effects and to each
fixed choice of the random coins. Summing the excess over transcripts
costs only $Z_m-1=O(m^2h)$ since the fresh law has mass one.
The trace norm estimate for $V_m-W_m$ gives the claim.
\end{proof}

%% file: app_gradients.tex
\Needspace{11\baselineskip}
\section{Circuit gradients from trial copies}\label[appendix]{app:gradients}

There are two ways to put all derivatives on one state. A control
qubit gives one observable per derivative, even for a general circuit.
Reversing the shift can leave simpler Pauli readouts. We first compare
the two constructions, then count the gates for shared parameters and
the samples for a prescribed grouping of the qubit pool.

\subsection{A list of observables for a circuit gradient}\label[subappendix]{subsec:abbas}

Abbas et al.~\cite[Prop.~3 and Thm.~12]{Abbas23} realize lists of
Pauli means and, more generally, circuit measurements as gradients.
For the converse, consider their circuit
$U=e^{\mathrm i\theta_M P_M}U_M\cdots e^{\mathrm i\theta_1P_1}U_1$
on an unknown $n$-qubit input and a clean qubit $0$. The Paulis
$P_j$ and gates $U_j$ are fixed. Let $W_j$ be the suffix after
rotation $j$ and put $D_j=W_jP_jW_j^\dagger$. Then
$\partial_jU=\mathrm iD_j U$. For $A=Z_0$ on the output $\rho_{\rm out}$,
\begin{equation}\label{eq:abbas}
 \tfrac12\partial_j\langle A\rangle
 =\Tr\!\left(\rho_{\rm out}\,\tfrac{\mathrm i}{2}[A,D_j]\right).
\end{equation}
Their controlled test acts on the input~\cite[Rem.~18]{Abbas23}.
Equivalently, on the output apply $\mathrm iAD_j$ and $-\mathrm iD_jA$
on the two branches of $\ket+$. A final Hadamard gives their average,
the contraction above, as the zero block. For efficient circuits,
\cref{thm:main-general} at tolerance $\varepsilon/2$ estimates all
derivatives to error $\varepsilon$ in polynomial time using
$O(\varepsilon^{-2}\log^5 M)$ input copies at constant confidence.

The original algorithm for pure inputs~\cite[Thm.~9]{Abbas23} uses
$q=O(n\varepsilon^{-4}\log^2 M)$ copies, $\Ot(qM)$ quantum operations
counting layer updates, and an exponential-size classical hypothesis.
Our comparison concerns samples and polynomial time. For structured
generators see also~\cite{HMS25}. In the other direction Pauli-list
reductions transfer batch restrictions to gradients~\cite{Senge26}.

Our rotations use $-\mathrm i t D/2$ in the exponent in place
of $\mathrm i\theta D$. Multiplying the full derivative by $-1/2$
therefore reverses the commutator in~\eqref{eq:abbas}, giving
\eqref{eq:grad-swap}. This applies also to a generator and objective
given by sums. Normalize the generator by $\beta$ and the nonscalar
objective by $\lamH$. Encode each sum with squared amplitudes
proportional to absolute coefficients, signs in the selected unitaries
and a clean qubit flip for unused weight. Give the factors
separate clean registers. A control qubit selects their order. Averaging
with phases $\mathrm i,-\mathrm i$ encodes each commutator without shifts.
This already suffices for \cref{thm:main-general}. To see when pairs
suffice, we move the objective into the preparation instead.

\subsection{What is shared by the readouts?}\label[subappendix]{subsec:common-gradient}

Draw $a$ with probability $|h_a|/\lamH$. For every state $\rho$
the reversed shifts~\cite[\S V and App.~A.5]{Li25FHT} satisfy
\begin{equation}\label{eq:direct-reverse}
 \rho_\pm=\E_a R_{a,\pm}\rho R_{a,\pm}^\dagger,\qquad
 C=\tfrac i2[H,\rho]=\tfrac{\lamH}2(\rho_+-\rho_-),\qquad
 g(D)=\Tr(DC).
\end{equation}
The identity follows by expanding $R_{a,\pm}=(I\pm
\mathrm i\operatorname{sgn}(h_a)P_a)/\sqrt2$.
On an ordinary readout the flag in \cref{fig:gradient} can be
classical. To stay within $2n$ qubits for \cref{thm:main-pauli},
run tomography on $\rho_+$ and $\rho_-$ separately at failure
probability $\delta/2$ each. Half the difference estimates
$g(D)/\lamH$. Within each run draw a fresh term on every copy.

Separating the two signs here is possible because we subtract
the answers classically. For tomography on $\Sigma$ itself, even
the shift sign must be independent across copies. Take $H=X-Z$, $D=X$ and
$\rho=(I+(X+Y)/\sqrt2)/2$. Given the term and sign, the mean
of the signed readout is $b/\sqrt2$ for $X$ and $-1/\sqrt2$ for $-Z$.
Averaging gives $-1/(2\sqrt2)$, so the Bell product should have
mean $1/8$. Sharing just the term or just the sign raises it to $1/4$.

For appended gates, expanding the commutators against $T_H$ terms
of $H$ gives up to $mT_H$ Pauli products. A sampled rotation takes
$O(n)$ gates and leaves $m$ readouts. For the fermionic pool it
also keeps the number of Majorana factors small.
An even two-body term and a double excitation have degree at most
four. Their commutator can have degree six, since a nonzero product
in the commutator cancels at least one common Majorana. Direct
estimation can thus involve the three-particle reduced density
matrix~\cite[Eqs.~(13)--(14)]{LLY21}.

For fermionic shadows~\cite{ZRM21,WHLB23}, measuring degree four
on the shifted states in place of degree six on the input changes
the sample bound from $O(n^3L^2\log(n/\delta))$
to $O(n^2L^2\log(n/\delta))$. A tailored measurement on the
original state can match the latter (\cref{app:pool-reduction}).
Related constructions measure two-body observables after short
evolution under the full objective~\cite{SM21,WAM25} or use exact
shifts for dynamical commutators~\cite{KHPC26}. Sampling one Pauli
term here is exact.

\paragraph{Shared parameters and insertion points.}
For internal gates the order of the rotations matters.
The derivative of $e^{\theta_j A_j}$ is $A_j e^{\theta_j A_j}$
even if the Pauli summands of $A_j$ fail to commute.
If the implemented circuit uses gates $e^{\phi_r(\theta)A_r}$,
possibly tied to several parameters, differentiate the actual product.
Include fixed gates in the suffix $W_r$. Then
\begin{equation}\label{eq:grad-tied}
 \partial_j E=\sum_{r,l}(\partial_j\phi_r)\beta_{rl}
      g(W_r Q_{rl}W_r^\dagger),\qquad
 \beta=\max_j\sum_{r,l}|(\partial_j\phi_r)\beta_{rl}|.
\end{equation}
At zero, splitting an appended generator into consecutive rotations
with the same parameter gives its exact first derivative. Away from
zero, $e^{-itZ/2}e^{-itX/2}$ gives
$D=Z+\cos t\,X+\sin t\,Y$ in \eqref{eq:grad-swap}, whereas
$e^{-it(Z+X)/2}$ gives $Z+X$. For an individual single or double excitation the Pauli
components commute, so the split is exact at every angle
(\cref{app:pool-reduction}).

For reoptimization, $p$ such excitations with independent angles
give at most $8p$ readouts and $\beta=2$. At a fixed parameter point,
take $M=\max(2,m)$ in \cref{tab:sota-general} and estimate these
readouts within $1/(2L)$. For $L\ge1$ the noisy-averages row gives
$O(L^2\sqrt p)$ trial copies and the retained row gives
$O(L^2\log^5(2p))$, both at constant confidence. These are applications
of the two bounds to the same fixed list. The cost of finding an optimum
also depends on the number, precision and adaptivity of gradient queries.

One can also try inserting a candidate inside the circuit~\cite{Stadelmann25}. To try all $K$ candidates at
all $p+1$ gaps, use the same shifted state with the suffix for each
gap. For constantly many components per candidate with bounded
coefficient sum, \cref{thm:main-general} uses
$O(L^2\log^4 m\log(m/\delta))$ trial copies for all positions
together, with $m=\Theta(K(p+1))$ and $L\ge1$.

\paragraph{Cost of a gradient query.}
For the gate bound let $m$ count pairs $(r,l)$ in~\eqref{eq:grad-tied},
padding to $m\ge2$. The same word at two positions can give different readouts.
Suppose $W_r$ and $W_r^\dagger$ have known circuits with $s_r$ gates
and $a_r$ clean auxiliary qubits, with phases specified as in
\cref{lem:shared-qsvt-compile}. Each readout uses
$O(s_r+1+\mathrm{wt}(Q_{rl}))$ gates. A short sum alone need
not give an efficient circuit for its exponential.

For suffixes of one product a single sweep implements the indexed
call. Undo all gates after the earliest insertion, then run them
forward, applying $Q_{rl}$ at its gap on label $(r,l)$. Earlier
gates cancel their inverses, leaving $W_r Q_{rl}W_r^\dagger$.
Apply $-Y$ to the flag. With clean equality flags, $s_*$ gates
per pass and peak clean workspace $a_*$, the cost is
\[
 \Xi=O\!\left(s_*+a_*+\sum_{r,l}
       (\mathrm{wt}(Q_{rl})+\log m)\right)
\]
as an upper bound on both gates and workspace per indexed call.
This sweep reverses only known gates. In \cref{lem:projective-phase}
take $M=m$ and the indexed cost $\Xi$ above. It dominates the
$O(m)$ lookup term.
Retention at precision $1/(2\beta L)$ uses
\[
 \Ot\big(m\Xi\,\beta L+mn(\beta L)^2\big)
\]
Clifford+$T$ gates per run beyond preparing the shifted states.
Here $\Ot$ hides logarithms in $n,m,\Xi,\beta L$.
Use $O(1+\log(1/\delta)/\log m)$ independent runs.
Add $O(Nn)$ gates for shifting $N$ supplied copies. If preparing
one trial copy takes $s_{\rm trial}$ gates add $Ns_{\rm trial}$.
Assume the normalized coefficients, angles and angle derivatives
are efficiently computable, as in \cref{lem:shared-qsvt-compile}.
Charge synthesis errors per run as in \cref{sec:general-st} before
amplifying to failure probability $\delta/2$.

For rational inputs the draws in \cref{app:pool} use integer
rejection with at least half acceptance. For an upper bound $D_*$
on the number of draws, cap each at $\lceil\log_2(4D_*/\delta)\rceil$
trials. In \cref{app:pool}, for example, round the absolute coefficients
of $H/\lamH$ on the probability simplex to total absolute error
$1/(8L)$ and restore their signs. This changes each derivative by
at most $\varepsilon/4$ since $\beta=2$. Estimate the rounded list
to $\varepsilon/2$ for full recovery. To select a gate, solve the
rounded selection problem to $\varepsilon/2$, or estimate the rounded
derivatives to $\varepsilon/4$ and maximize their magnitudes. For general sums
use the same absolute row bound. The remaining $\delta/2$ pays for
sampling errors, including the cap, and preparation errors outside
the tomography runs (\cref{app:subsec-classical}).

\input{app_qubits}

%% file: app_qubits.tex
\subsection{What a choice of commuting groups costs}\label[subappendix]{app:qubit-pool}

A setting specifies which commuting observables to read. Estimating
each observable mean may take many copies in that setting. We compare the
sample costs of two choices at the same accuracy and confidence. Consider the full spin-parity-preserving
qubit pool of~\cite{Anastasiou23}. There the generator $\mathrm i Q$
and its derivative are $-2$ times ours for $-\mathrm i Q/2$.
Weight-four words permute $YXXX$ or $XYYY$, using even counts of
each spin. Group them by the exceptional site and letter, placing
two-site words compatibly. Within each of the $2n$ commuting groups,
nonzero commutators with any one objective term (the \emph{pivot})
commute. With $O(n^4)$ terms this gives $O(n^5)$ settings. The
estimate of $4n$ times the naive objective cost in~\cite[Eq.~(16)]{Anastasiou23}
assumes, among other things, that a pivot anticommutes with half
a group. We instead require simultaneous error at most
$\varepsilon$ with probability at least $1-\delta$.

Draw a pivot with probability $|h_a|/\lamH$ per fresh copy.
In one group read $\mathrm i\operatorname{sgn}(h_a)QP_a$ for each
anticommuting $Q$, zero otherwise. This estimates $g(Q)/\lamH$.
For $K$ candidates Hoeffding gives $O(L^2\log(K/\delta))$ shots
per group. Alternatively, reverse the shift and choose $X$ or
$Y$ independently and uniformly per site~\cite{HKP20}. Each word
matches with probability at least $1/16$. For each word average
only its matching readings, multiplied by the shift sign. Chernoff
and Hoeffding give $O(L^2\log(K/\delta))$ shots \emph{in total}.
Both single-copy bounds extend to sums of bounded absolute row norm,
including individual qubit excitations.

These bounds are tight for the full Pauli-word pool with rotations
$e^{-\mathrm itQ/2}$, $L\ge4$, $\delta\le1/3$ and unknown, possibly
mixed trial states. Even selecting one gate costs
$\Omega(L^2\log(n/\delta))$ expected copies in the worst case with
unrestricted measurements. The extra factor $n$ arises under one specific restriction.
On every fresh copy require a joint measurement of \emph{all}
nonzero commutators in the chosen group, including every permitted
weight-four word. We call these complete groups. They require
$\Omega(nL^2\log(n/\delta))$ copies. Allow adaptive choices of
nonzero pivot, exceptional site and letter, arbitrary refinements of
the joint eigenspaces and classical memory. To select a gate within $\varepsilon$ we use the same
algorithms with tolerance $\varepsilon/2$.

Take $H=\lamH Z_0$ with two spin classes of linear size. Choose $r=\Theta(n)$ disjoint pairs
$(a_j,b_j)$ and $r$ other distinct sites $v_l$, all of the same
spin as zero and disjoint from it. Put
\[
 Q_{jl}=X_0Y_{a_j}X_{b_j}X_{v_l},\qquad
 T_{jl}=\mathrm i Q_{jl}Z_0=Y_0Y_{a_j}X_{b_j}X_{v_l},\qquad
 \rho_{jl}=2^{-n}(I+\alpha T_{jl}),\quad\alpha=3/L .
\]
Only label $jl$ has a nonzero derivative, of magnitude $3\varepsilon$.
Either task thus identifies the label. Under $\rho_0=I/2^n$ at least
half the rows $j$ have output probability at most $2/r$. Fix one.

The $T_{jl}$ commute. Independent samples from their common
eigenbasis can thus simulate any measurement of these states. Count every copy in $N_j$ for unrestricted
measurements. For complete groups count only shots with exceptional
site in pair $j$. Indeed any other group includes two words through
zero differing only by exchanging $a_j$ and $b_j$. Include the
exceptional site and fill to four sites with even spin counts.
The product of their normalized commutators is, up to sign,
$X_{a_j}X_{b_j}$ or $Y_{a_j}Y_{b_j}$. Every effect commutes with it,
and conjugation negates $T_{jl}$. Thus uncounted shots have exactly
their null law throughout row $j$.

Each counted string has likelihood ratio $1+\alpha T_{jl}$ in the
common eigenbasis. Its null-to-alternative divergence is
$-\tfrac12\ln(1-\alpha^2)=O(\alpha^2)$ since $\alpha\le3/4$.
The chain rule up to any finite horizon and then in the limit bounds
transcript divergence by $O(\alpha^2\E_0 N_j)$. Missing the row has
probability at least $1-2/r$ under the null, at most $\delta$ on
each alternative in it. Thus $\E_0 N_j=\Omega(L^2\log(1/\delta))$.

Why also pay $\log n$ in each row? Stop before counted copy $t+1$,
$t=\lfloor8\E_0N_j\rfloor$, accepting on this stop or an answer in
row $j$. Markov gives acceptance at most $1/8+2/r$ at the null and
success gives at least $2/3$ throughout the row. Simulate from $t$
informative strings, generating uncounted shots from the null.
Orthogonality gives
\[
 \chi^2\!\left(\frac1r\sum_l\rho_{jl}^{\otimes t}
           \,\middle\|\,\rho_0^{\otimes t}\right)
 =\frac{(1+\alpha^2)^t-1}{r}
\]
by squaring the average likelihood. The constant gap requires
$t=\Omega(L^2\log n)$. One such row suffices for the unrestricted
bound. Summing over disjoint counts gives the extra factor $n$ for
complete groups. The extra factor concerns only this requirement to resolve a
complete group. Other partitions, including the random local
choices above, remain unrestricted.

%% file: app_pool.tex
\Needspace{14\baselineskip}
\section{Estimation and selection for the full excitation pool}\label[appendix]{app:pool}

For the pool in \cref{sec:pool}, fix an order within each occupied
or vacant set. \Cref{tab:pool-detail} gives the dependence on accuracy
and confidence behind \cref{tab:pool}. For $L\ge n$, selecting one
gate saves a logarithm in $n$ at constant confidence in either model.

\begin{comparison}\tablehere
\begin{tabular*}{\linewidth}{@{\extracolsep{\fill}}lcc@{}}
\toprule
\colhead Copies measured jointly & \colhead All derivatives & \colhead One gate\\
\midrule
One & $\Theta(n^2 L^2 \log(s/\delta))$ &
      $\Theta(n^2 L^2 \log(1/\delta))$ \\
At most two & $\Theta(s^2 L^2\log(n/\delta))$ &
      $\Theta(s^2 L^2\log(n/(s\delta)))$ \\
\midrule
Any number, lower bound & \multicolumn{2}{c@{}}{$\Omega(L^2\log(n/\delta))$}\\
$O(L^2\log^4 n)$, upper bound &
 \multicolumn{2}{c@{}}{$O(L^2\log^4 n\,\log(n/\delta))$}\\
\bottomrule
\end{tabular*}
\caption{Expected copies in the worst case over known even objectives
of at most two-body order and unknown trial states, at confidence $1-\delta$.
Let $L=\lamH/\varepsilon\ge192$, $s=\min(n,L)$, $0<\delta\le1/3$
and $L,1/\delta\le n^{O(1)}$. The algorithms run in polynomial time.
The lower bounds allow unlimited computation, even for unknown real
pure states with uniform probabilities on the half-filled sector and
polynomial-size preparation circuits using real rotations. Only copies
are supplied (\cref{app:pool-circuits}).}

\label{tab:pool-detail}
\end{comparison}

The guarantees are entrywise. For a pool of size $K$, errors of
$\varepsilon$ can change the Euclidean norm used for stopping by as
much as $\sqrt K\,\varepsilon$. We reduce the commutators to lists
indexed by triples. The same uncertainty relation will tell us which
signs we can read together and how little one copy can reveal.

\Needspace{8\baselineskip}
\subsection{Reducing to triples}\label[subappendix]{app:pool-reduction}

We want to recognize commuting groups without expanding the
Jordan--Wigner strings. Their Majorana indices will be enough.

A rank-$p$ excitation $F$ on distinct modes is a product of $2p$
ladder operators. Each is $(\gamma_{2a+1}\pm\mathrm i\gamma_{2a+2})/2$, $0\le a<n$,
in terms of Jordan--Wigner Majoranas, strings of $Z$'s before
$X_a$ or $Y_a$. Reversing the factors incurs a fixed sign,
and changing one choice toggles the phase between real and imaginary.
Thus $F-F^\dagger=-\tfrac i2\sum_j\beta_jQ_j$ keeps one parity,
$r=2^{2p-1}$ Hermitian Pauli words of absolute coefficient
$|\beta_j|=2/r$. The words differ in an even number of choices.
Two even words anticommute exactly when their Majorana supports
intersect in an odd number of indices. Hence the $r$ words commute
and consecutive rotations implement the exact exponential.
Taking the other parity gives $F+F^\dagger$,
a sum of $r$ words with coefficients $\pm 1/r$.

A double leaves us with four indices per word. To remove one, use
the commutator \emph{before} shifting. Write $T$ for the Majorana
support of a pool word $Q_T$ and $S_a$ for that of an objective
term $P_a$. Fix one Hermitian phase per support and absorb its sign
into the coefficient. The term contributes to $g(Q_T)$ only if
$|S_a\cap T|$ is odd. Assign it to the least shared index $i$ in that case.
Write $a\to(i,T)$ for this assignment and set
\[
 u_i=\sum_{a:i\in S_a}|h_a|,\quad
 z_{i,T}=\frac{1}{u_i}\sum_{a\to(i,T)}
       |h_a|\langle \mathrm i\operatorname{sgn}(h_a)Q_TP_a\rangle_\rho ,
 \quad g(Q_T)=\sum_{i\in T} u_i z_{i,T}.
\]
Skip $u_i=0$. Each $|h_a|$ enters at most four sums, so
$\sum_i u_i\le4\lamH$. For $l_i=u_i/\varepsilon\le L$ this gives
$\sum_i l_i^q\le L^{q-1}\sum_i l_i\le4L^q$ for $q\ge1$.
Thus paying $l_i^q$ separately at each index costs no extra factor of $n$.

Fix $i$. Draw $a$ containing $i$ with probability $|h_a|/u_i$,
apply $R_{a,+}$ and read $Q_T$ if $a\to(i,T)$. Then
$R_{a,+}^\dagger Q_T R_{a,+}=\mathrm i\operatorname{sgn}(h_a)Q_TP_a$.
Record zero otherwise. Averaging \emph{including the zeros} estimates
$z_{i,T}$. Here we can fix the shift sign because we explicitly
exclude the commuting terms.

A commuting list needs just one shifted copy per draw. Diagonalize
by mapping successive independent words to $Z$ on fresh coordinates,
clearing $Z$ from later words by multiplication and tracking signs
classically. One can also read the assigned products directly, since
a common $\mathrm iP_a$ preserves their commutation signs~\cite[\S III]{Anastasiou23}.
On an anticommuting list $\sum_T z_{i,T}^2\le1$ by applying
\eqref{eq:sign-anticomm} on each shifted state, zeroing unassigned
entries and using convexity. For \emph{every} list, Bell measurement
on two independently shifted copies gives all $z_{i,T}^2$ in
expectation. Record zero if either assignment fails. Both experiments
use only Clifford gates.

For this fixed $i$ we can handle singles and doubles together.
Delete $i$ from each $T$ containing it and pad every remaining singleton
$\{v\}$ to $\{v,\star,\diamond\}$ with the same two formal symbols.
This gives triples $e$ on $d=2n+1$ vertices at no qubit cost.
Write $Q_e=Q_T$ and $z_e=z_{i,T}$. Distinct words commute exactly
when their triples meet in \emph{one} vertex. Two padded triples
share two vertices and anticommute.

Fix a vertex $v$ and draw an edge for each triple through $v$
by deleting $v$. Disjoint edges give words that commute, so we
can read a matching on one copy (\cref{fig:matching}). For weights
$w_e\ge0$, build a greedy matching in decreasing weight order at
each $v$ and let $W$ be the largest weight found. For unit weights
the Lov\'asz number also gives a linear uncertainty bound~\cite{KGKB24,Linz25}.
We need this bound for all weights, since we change them after every round.

\begin{comparison}\figurehere
\includegraphics[width=.94\linewidth]{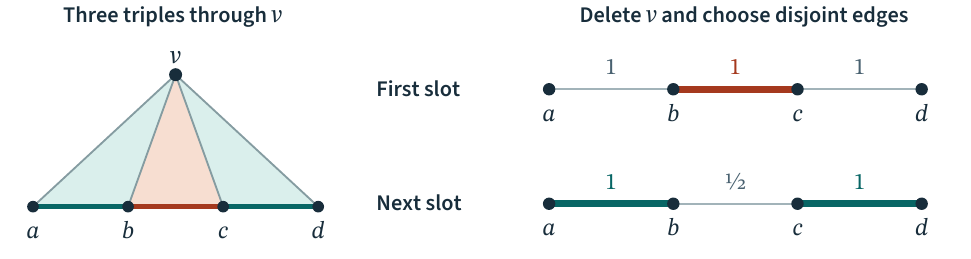}
\caption{Three words share $i$ and $v$. Suppose the first greedy
matching breaks a tie in favor of $bc$. Its weight then halves.
In the next slot $ab$ and $cd$ can be read together. Their
supports share just $i,v$, whereas $bc$ shares a third index
with each and anticommutes with both.}
\label{fig:matching}
\end{comparison}

\begin{lemma}[A heavy commuting group]\label[lemma]{lem:triple}
\resultmark{Lemma}{Weighted uncertainty on triples}
For any state $\sigma$,
$\sum_e w_e\langle Q_e\rangle_\sigma^2\le6W$
and $\sum_e w_e z_e^2\le6W$.
\end{lemma}
\begin{proof}
In the graph at $v$, charge each edge to the first greedy edge it
meets, including itself. Words through one endpoint anticommute,
so their squared Pauli means sum to at most one. Each chosen edge therefore
pays at most twice its weight. This bounds the sum restricted to $v$
by $2W$ in every state. The same charging bounds the weight of
\emph{any} matching by $2W$.

Summing the bounds over $v$ would lose a factor of $d$.
Instead count each commuting pair once. Put
$x_e=\langle Q_e\rangle_\sigma$, $S=\sum_e w_e x_e^2$,
$K=\sum_e w_e x_e Q_e$ and let $K_v$ be the sum through $v$.
As in~\cite{Has24},
\begin{equation}\label{eq:triple-square}
 K^2=\sum_v K_v^2-2\sum_e w_e^2 x_e^2 I .
\end{equation}
For example, the two outer edges in \cref{fig:matching} give a
cross term only in $K_v^2$. The middle word anticommutes with
both, so its cross terms cancel. In general each commuting pair
occurs once, while each diagonal occurs three times.
Applying Cauchy--Schwarz and the restricted bound in an
extremal eigenstate of $K_v$ gives
$\opnorm{K_v}^2\le2W\sum_{e\ni v}w_e x_e^2$.
Thus $S^2=\langle K\rangle_\sigma^2\le\sum_v\opnorm{K_v}^2\le6WS$.
For $z_e$, zero the unassigned entries on each shift and apply convexity.
The first bound uses only the intersection rule, so it holds for
the words of $F+F^\dagger$ as well.
\end{proof}

For the full list use tolerance $\eta_i=1/(8l_i)$ at index $i$. Return zero for
$\eta_i\ge1$. The $A$ remaining indices satisfy $A\le\min(2n,32L)$.
If any remain, give each failure budget $\xi=\delta/A$.
Four indices per word and absolute row sum two give derivative error
at most $2\cdot4\cdot\varepsilon/8=\varepsilon$. For the next two algorithms
fix an active index $i$ and write $\eta=\eta_i$.

\subsection{Two copies at a time}\label[subappendix]{app:pool-pairs}

A Bell measurement tells us where to spend the signed readings.
Estimate all $z_e^2$ to error $\eta^2/4$.
By Hoeffding and a union bound we need $O(\eta^{-4}\log(d/\xi))$ pairs
at failure probability $\xi/2$. Keep estimates above $\eta^2/2$.
On success every omission has $|z_e|\le\eta$, and every survivor
has $|z_e|\ge\eta/2$. Thus for \emph{any} weights on the survivors,
\cref{lem:triple} gives $W\ge(\eta^2/24)\sum_e w_e$.

To favor words short of readings, start all weights at one, take
a heaviest greedy matching and halve its weights after each choice
(cf.~\cite[App.~B]{JJSW25}). In general, if each choice captures
at least a $1/R$ fraction of the weight, after $t$ steps the total is
at most $d^3e^{-t/(2R)}$. Once it drops below $2^{-r}$ every word has
at least $r$ slots. With $R=24/\eta^2$ and
$r=\lceil2\eta^{-2}\ln(4d^3/\xi)\rceil$, cap the schedule at
$\lceil2R(3\ln d+r\ln2+1)\rceil$ steps and abort if coverage fails.
This caps the cost at $O(\eta^{-4}\log(d/\xi))$ slots for every Bell record.

The schedule depends only on the Bell record. We can now take
the signed readings, one fresh shifted copy per slot.
Conditional on any passing schedule, each word's first $r$ readings
are independent. Hoeffding gives error $\eta$ for every survivor
except with probability $\xi/2$. No independence across words is needed.
Since $\sum_i l_i^4\le4L^4$, the cost is $O(L^4\log(n/\delta))$
copies. For $L\ge n$ use the next algorithm instead.

For comparison, combine reversed shifts~\cite{Li25FHT} with
earlier tomography bounds. On each of $\rho_+$ and $\rho_-$,
estimate the Pauli means to $\Theta(1/L)$ accuracy.
Bell screening~\cite{KGKB24} costs $O(L^4\log(n/\delta))$
samples. On success each surviving word has magnitude $\Omega(1/L)$, so at
most $O(L^2)$ survivors pairwise anticommute. For Majorana degree
$2k=2,4$ separately, the resulting fractional coloring has size
$O(L^{2k})$~\cite[Thm.~5.9 and Lem.~5.10]{JJSW25}. The extra
$O(L^2\log(n/\delta))$ factor for signed readings gives
$O(L^6\log(n/\delta))$ samples in pairs. Collective sign tests~\cite{HKP21} use
$O(L^4\log(n/\delta))$ samples in batches of $O(L^2\log(n/\delta))$.

\subsection{One copy at a time}\label[subappendix]{app:pool-single}

Screening one copy at a time may discard a large entry. A few
surviving triples will tell us where to look for it, so we can
postpone paying for simultaneous accuracy until the list is short.

\phantomsection\label[subappendix]{par:triple-partition}Any $b$ triples fit into $O(\sqrt{db})$ commuting groups, each
a matching through a vertex. For $b\le d$ use individual readings.
Otherwise call a pair frequent if more than $t=\lceil\sqrt{b/d}\rceil$
triples contain it. There are at most $3b/t$ such pairs.
Assign each triple containing at most one frequent pair to a vertex
incident to no frequent pair in that triple. At each assigned vertex
the remaining edges have maximum degree at most $t$. Greedy edge
coloring gives at most $2t$ matchings. Separately assign each remaining
triple to a vertex incident to two frequent pairs in it. Both edge
endpoints are now frequent neighbors of this vertex, so twice the
number of such neighbors bounds the colors needed. Summing both
costs gives $O(dt+b/t)=O(\sqrt{db})$ groups.

All $O(d^3)$ triples thus cost $O(d^2\eta^{-2}\log(d/\xi))$ copies
by Hoeffding and a union bound, comparable to fermionic shadows
\cite{ZRM21,WHLB23}. This suffices for $L\ge n$. For $L<n$ we
target $O(d^2\eta^{-2}\log(m/\xi))$ with $m=\lceil16/\eta^2\rceil$.
If $m\ge\sqrt d$ then $\log d\le2\log m$ and we are done.
Suppose $m<\sqrt d$.

It suffices to protect a few \emph{witnesses} during screening.
Put $\mathcal B=\{e:|z_e|\ge\eta/4\}$ and
$\mathcal H=\{e:|z_e|>\eta\}$. At most $m$ triples of $\mathcal B$
contain any given pair, and at most $m$ are pairwise disjoint.
In either case the words anticommute. Hence $|\mathcal B|\le md^2$,
and the vertices of a maximal disjoint subfamily give a set $C$
of at most $3m$ vertices meeting every member of $\mathcal B$.
Any vertex outside $C$ lies in at most $3m^2$ such triples,
by counting pairs with one endpoint in $C$.

For the analysis, choose at each vertex of $C$ $3m^2+1$
incident members of $\mathcal H$, taking all if fewer. Suppose
these witnesses survive screening and no triple outside $\mathcal B$
does. Mark vertices incident to more than $3m^2$ survivors.
Only vertices in $C$ can be marked. Every lost member of $\mathcal H$
meets a marked vertex, since its vertex in $C$ has $3m^2+1$ surviving
witnesses. Remeasuring all triples through marked vertices will recover these losses.

The algorithm need not know the witnesses. Start with all triples. In rounds $k=0,\ldots,J-1$, where
$J=\lceil(\log_2 d)/2\rceil$, abort above $2d^3 2^{-k}$ survivors.
Partition the survivors as above. Take fresh readings and retain
estimates of magnitude above $\eta/2$. With
$O(\eta^{-2}(\log(m/\xi)+k))$ shots per group, the conditional
probability of dropping a fixed witness or keeping a fixed triple
outside $\mathcal B$ is at most $p_k=2^{-10-k}\xi/m^3$. The cap
gives $O(d^2 2^{-k/2})$ groups, so the total cost is within budget.

The probability of losing a witness is at most $3m(3m^2+1)\sum_k p_k\le\xi/8$. A fixed triple outside $\mathcal B$ survives
$k$ rounds with probability at most $p_0^k$ by iterated conditioning,
counting previously aborted runs as empty. Since $|\mathcal B|\le d^3 2^{-k}$ for $k<J$, Markov's inequality
on the \emph{total} number of false survivors bounds the chance
of exceeding any cap by $\sum_{k\ge1}(2p_0)^k\le\xi/8$.
The probability of any false survivor at the end is at most
$d^3 p_0^J\le\xi/d^2$.

Remeasure all survivors and all original triples meeting a marked
vertex. Abort if their union exceeds $4md^2$, which cannot happen
on the good event. The partition gives $O(d^{3/2}\sqrt m)$ groups.
Fresh estimates to error $\eta$ and combined failure probability
$\xi/2$ cost $O(d^{3/2}\sqrt m\,\eta^{-2}\log(d/\xi))$ copies,
within budget since $m<\sqrt d$ and $d^{-1/4}\log d=O(1)$.
Return zero elsewhere. Summing over indices uses $m=O(L^2)$,
$A=O(s)$ and $\sum_i l_i^2\le4L^2$, giving
$O(n^2L^2\log(s/\delta))$ copies.

\input{app_selection}
\input{app_pool_lower}

%% file: app_selection.tex
\subsection{Finding one gate}\label[subappendix]{app:pool-choose}

A shortlist need only contain \emph{some} nearly optimal gate.
We can tolerate many errors elsewhere. With $s=\min(n,L)$ and
$L\ge1$, selection within $\varepsilon$ of the largest magnitude takes
\begin{equation}\label{eq:choose-bounds}
 O\!\left(n^2L^2\log(1/\delta)\right)
 \quad\text{one copy at a time},\qquad
 O\!\left(s^2 L^2\log\frac{n}{s\delta}\right)
 \quad\text{in pairs}.
\end{equation}

Both algorithms finish with a tournament. For $m$ candidates with indices in $I$, each index gives at most $8m$
triples, hence $O(\sqrt{nm})$ groups by \cref{app:pool-single}.
Grouping gets cheaper as candidates drop out. Median elimination~\cite[\S3.2]{EMM06} adapted to these
groups finds a gate within $\varepsilon/2$ of the best using
\begin{equation}\label{eq:tournament}
 O\!\left(\sqrt{nm}\log(1/\delta)\sum_{i\in I}l_i^2\right)
\end{equation}
single copies. See also~\cite{HI26} on successive elimination
for generator selection. In round $b=0,1,\ldots$ keep the better
half by estimated magnitude, rounding up, until one remains.
For $a_b=(9/10)^b/40$ estimate each $z_{i,T}$ on fresh copies
to tolerance $a_b/(8l_i)$, using zero when $l_i=0$ or the tolerance
is at least one. Failure $\delta\,2^{-b-9}$ per component costs
$O(l_i^2 a_b^{-2}(\log(1/\delta)+b))$ copies per group.
Each candidate has at most $32$ components, so its error exceeds
$a_b\varepsilon$ with conditional probability at most $\delta\,2^{-b-4}$.

By Markov and a union bound, except with probability $3\delta\,2^{-b-4}$
the current best is accurate and fewer than half the estimates fail.
Even if eliminated, the best then has an accurate survivor within
$2a_b\varepsilon$. These losses sum to $\varepsilon/2$.
With $O(m2^{-b})$ candidates in each active round, the cost
sums to~\eqref{eq:tournament} since $2^{-1/2}(10/9)^2<1$.

With single copies we could take $m=\Theta(n^4)$ directly,
but then~\eqref{eq:tournament} would cost an extra factor $\sqrt n$.
Assign each candidate to an index $j$ maximizing $l_j$ over the
union of the Majorana supports of its words. Include zero weights
and break ties by index. Only $O(n^3)$ candidates can be assigned to $j$, since
one mode is fixed. Run~\eqref{eq:tournament} separately in each
class, with failure probability $\delta/2$. Only the class containing
a fixed global maximizer needs to succeed. Summing the costs uses
\[
 \sum_j\sum_{i:l_i\le l_j}l_i^2
 \le\sum_{j,i}l_jl_i\le16L^2.
\]
Compare the at most $2n$ returned candidates by a fresh tournament
at failure probability $\delta/2$. This proves the first bound in
\eqref{eq:choose-bounds}.

With pairs we can use a noisy preliminary ranking to shorten
the list before the tournament. For $L\ge n$ use single copies.
Otherwise the target cost is about $L^4$.
Since $\sum_i l_i^2\le4L^2$, we can afford $\sqrt{nh}=L^2$
in~\eqref{eq:tournament}. This sets the shortlist size at $h=L^4/n$
before rounding. Keep the $\lfloor h\rfloor+1$ gates
of largest estimated derivative magnitude, or all if fewer. Suppose the maximizer's
estimate is accurate to $\varepsilon/4$ and at most $\lfloor h\rfloor$
estimates fail this tolerance. Even if the maximizer drops out,
an accurate survivor ranks at least as high and is within
$\varepsilon/2$ of optimal. For $h<1$ return the sole survivor.
Otherwise a fresh tournament at failure probability $\delta/2$
costs $O(L^4\log(1/\delta))$ copies.

We need to control two events, an error on the maximizer and too
many errors overall. It suffices to count inaccurate components,
since the modes in each component determine a unique excitation. Put $p_i=c_0\delta(l_i/n)^4$
for $c_0=1/256$. Use zero for $l_i\le1/32$. Else set $\eta_i=1/(32l_i)$
and apply the Bell test of \cref{app:pool-pairs} with
$O(l_i^4\log(1/p_i))$ pairs. Each squared estimate errs by more
than $\eta_i^2/4$ with probability at most $p_i$. Set nonsurvivors
to zero. The count $B_0$ of inaccurate squared estimates includes every
survivor with $|z_{i,T}|<\eta_i/2$.

Suppose $B_0\le h$. At one index give the survivors arbitrary
nonnegative weights and let $W$ be the largest weight of a greedy
matching. Survivors with
$|z_{i,T}|\ge\eta_i/2$ have total weight at most $24W/\eta_i^2$
by \cref{lem:triple}.
The others fit in $O(\sqrt{nh})=O(L^2)$ groups by \cref{app:pool-single}. Each such group has weight at most $2W$, since greedy
matching on the entire link captures at least half the weight of
any matching there. Thus one group carries an $\Omega(L^{-2})$
fraction of the total weight.

Schedule groups by the halving rule of \cref{app:pool-pairs}
until each survivor has
$r_i=\lceil 2\eta_i^{-2}\log(2/p_i)\rceil$ slots.
Cap the schedule at $C L^2(\log(2n)+r_i)$ steps per index.
By the same weight decay this suffices if $B_0\le h$.
Abort if coverage fails. The cap is $O(L^2l_i^2\log(1/p_i))$
since $\log(2n)\le\log(n/l_i)+\log(2l_i)=O(r_i)$.
On any Bell record passing the coverage test, average each
survivor's first $r_i$ fresh signed readings. Its conditional
probability of error above $\eta_i$ is at most $p_i$.

Let $B_1$ count these signed failures, taking $B_1=0$ on abort.
Unconditionally,
\[
 \mathbb E(B_0+B_1)\le 2\sum_i(2n)^3p_i\le64c_0\delta h.
\]
By Markov at $\lfloor h\rfloor+1>h$, except with probability $64c_0\delta$ we have
$B_0+B_1\le\lfloor h\rfloor$, which also rules out abort.
Every unaffected derivative has error at most $\varepsilon/4$ by the absolute
row sum two. Separately, a union bound over both stages on the
at most $32$ components of a fixed maximizer costs at most $64c_0\delta$.
The two probabilities sum to at most $\delta/2$.
The total cost over active indices, including the Bell pairs, is
\[
 O\!\left(\sum_i L^2l_i^2\log(1/p_i)\right)
 =O\!\left(L^4\log\frac{n}{L\delta}\right)
\]
since $x^2\log(1/x)=O(x)$ on $(0,1]$ and $\sum_i l_i/L\le4$.

These schedules use dyadic weights of polynomial bit length.
Run the ideal protocol at failure probability $\delta/2$ and
reserve $\delta/2$ for implementation as in \cref{subsec:common-gradient}.
Round sample counts up with a constant factor.
The first two rows of \cref{tab:pool-detail} use Clifford measurements
on at most $2n$ qubits. For the last upper bound use
\cref{thm:main-general} in \eqref{eq:gradient-flag} at tolerance $1/(8L)$ per word.
The row sum two gives error $\varepsilon/4$. With another $\varepsilon/4$
for rounding we can maximize within $\varepsilon$.

%% file: app_pool_lower.tex
\Needspace{10\baselineskip}
\subsection{Lower bounds for the excitation pool}\label[subappendix]{app:pool-lower}

One large derivative suffices to make selection hard. To get the
additional logarithm for estimating all derivatives we will hide
a set of large ones. Let $N$ be the worst-case expected sample count
in \cref{tab:pool-detail} and allow unlimited computation.
We first obtain hard pure states and then show how to prepare
them with short circuits.

\begin{proposition}[How many copies must interact?]\label[proposition]{prop:pool-batches}
\resultmark{Proposition}{Batches for estimation and selection}
Even for $H=\lamH Z_0$ and unknown real pure states of $n/2$ particles,
the lower bounds in \cref{tab:pool-detail} hold. For estimating the whole
list, they hold even for magnitudes alone. For returning one gate,
they hold even with a promised gap of at least $4\varepsilon$ between
the two largest magnitudes.
With $N_2$ the two-copy entry for the task in question,
batch size $B$ requires
\begin{equation}\label{eq:block-converse}
 N=\Omega\!\left(L^2\log(n/\delta)+N_2/B\right).
\end{equation}
\end{proposition}

\begin{proof}
As in \cref{sec:pool-insight}, the $r=\Theta(n^3)$ doubles emptying
mode zero have derivatives $2\lamH\langle G_j\rangle$, with
$G_j=F_j+F_j^\dagger$. In the half-filled sector of dimension
$D=\binom n{n/2}$, each $G_j$ is a real traceless contraction.
It swaps two patterns on four modes up to a sign.
Distinct excitations flip distinct sets, so
\[
 D^{-1}\Tr(G_iG_j)=\alpha\mathbf1_{i=j},\qquad
 \alpha=2\binom{n-4}{n/2-2}/D\ge1/8.
\]
The singles emptying mode zero are orthogonal to these operators
as well. Directions missing zero commute with $H$.
Related single-copy bounds concern the full reduced density
matrix~\cite{KW26} or quadratic Majorana correlations~\cite{TS26}.
For just the doubles emptying mode zero,
\begin{equation}\label{eq:star-uncertainty}
 \sum_{j=1}^r \Tr(\sigma G_j)^2=O(n)
 \qquad\text{for every state $\sigma$ on the sector}.
\end{equation}
Group the eight signed words per $G_j$ by their Majorana at mode
zero. Each group has distinct supports. Apply \cref{lem:triple}
with unit weights and $W\le n$, then use convexity.

Put $u=24/L\le1/8$. For $S\subseteq[r]$ with $|S|\le1/(4u)$ use
\begin{equation}\label{eq:deletion-rho}
 R_S=I+u\sum_{j\in S}G_j,\qquad \rho_S=R_S/D .
\end{equation}
Then $3I/4\preceq R_S\preceq5I/4$. Derivatives have magnitude
$2\lamH\alpha u\ge6\varepsilon$ on $S$ and vanish elsewhere.
Thresholding at $3\varepsilon$ recovers \emph{all} of $S$ even
with an extra $\varepsilon$ of error. To name a single label take
the largest reported magnitude, breaking ties arbitrarily.
For selection add $2uG_j$ to $R_{\{a\}}$, $j\ne a$. The maximizer
changes from $a$ to $j$ with gap at least $6\varepsilon$ on both
sides. All spectra before division by $D$ lie in $[5/8,11/8]$.

These mixed states specify ensembles of hard pure inputs.
Apply \cref{lem:sym-transfer} in a real eigenbasis of each one. By Chebyshev and a union bound, except with probability
$O(n^4L^2/D)$ every pure-state derivative is within $\varepsilon$ of
its reference. Good selection instances retain a gap of at least
$4\varepsilon$. Truncate at $m_0=\max(1,\lceil24N\rceil)$ copies.
Mark truncation or undefined histories as a separate abort symbol.
On good draws the correct answer has probability at least
$1-\delta-1/24$ by Markov. Wrong answers excluding abort still cost at most $\delta$.

We must choose how many copies to supply before seeing the
results. For $B=1$ put $k=1$ and $m=m_0$. Otherwise group
complete batches
until at least $B'=\min(B,m_0)$ copies are used or the protocol
stops. Pad to $k=2B'$ copies per group and $\lceil m_0/B'\rceil$
groups per path. Each group is one measurement chosen before seeing
its inputs. The total $m\le4m_0$ may be assumed polynomial, or
the claimed bounds already hold.

Now give each group an independent symmetric state $\omega_k(\rho)$
for that instance's reference $\rho$. By \cref{lem:sym-transfer}
both transfer errors are exponentially small. For large $n$, correct
answers on promised instances have probability at least $3/5$, wrong
answers excluding abort at most $5\delta/4$. For selection we use
$S=\varnothing$ only as a reference, with no success or cost requirement.

\paragraph{The effect of one more signal.}
A Bell measurement can reveal many squared Pauli means at once.
To see what pairs gain over single copies, separate the linear
part of the likelihood, constrained by~\eqref{eq:star-uncertainty},
from the higher orders. Compare a base $R_S$ with $R_S+tG_j$ for $j\notin S$.
Use $t=u$ when adding an element to the set or $t=2u$ when
changing the maximizer. Write $P_S,P_{S,j}$ for the fresh transcript
laws. Condition on one history and set $\rho=\rho_S$,
$\omega=\omega_k(\rho)$, $J_j=R_S^{-1/2}G_jR_S^{-1/2}$.
Thus $\Tr(\rho J_j)=0$ and $\opnorm{J_j}\le2$.
For each outcome of the chosen measurement take the state $A$ of
\cref{app:causal-lb} with reference $\omega$ on its support.
Then $\E_S A=\omega$. The relative density of the next outcome is
\begin{equation}\label{eq:one-j}
 p_j=\frac{\Tr(A T_j(t))}{z_j},\qquad
 T_j(t)=(I+tJ_j)^{\otimes k}=I+U_j+V_j,\qquad
 U_j=t\sum_{b=1}^k J_j^{(b)} ,
\end{equation}
where $V_j$ contains all terms of order two or higher. The tensor
powers preserve the symmetric subspace, so the normalizing factor
$z_j=\Tr(\omega T_j(t))=Z_k(\rho+tG_j/D)/Z_k(\rho)$
is $1+O(k^2/D)$ by~\eqref{eq:cycle-count}.

We will use one moment bound twice, first for the full likelihood
and then for its higher orders. For complex $w$ put
$C=(I+wJ_j)\rho(I+\bar wJ_j)$,
$b=\Tr C=1+|w|^2\Tr(\rho J_j^2)$. By cyclicity,
\begin{equation}\label{eq:sym-hs}
 \Tr(\omega\,T_j(w)^\dagger T_j(w))=
 b^k Z_k(C/b)/Z_k(\rho)\le (1+4|w|^2)^k(1+o(1))
 \qquad (|w|\le2).
\end{equation}
Here $\opnorm{C/b}=O(1/D)$. To allow all copies to interact, apply
\cref{lem:sym-transfer} afresh with one group of $k=m=m_0$ copies.
Take $S=\{a\}$ in the comparison that changes the maximizer. A full list of magnitudes
also identifies this maximizer. Under $P_S$ some $j\ne a$ is named
with probability at most $5\delta/(4(r-1))$. Under $P_{S,j}$ its
probability is at least $3/5$. Cauchy--Schwarz on the event
and then on $\Tr(A T_j(t))$ gives
\[
 r/\delta\lesssim\E_S p_j^2\le
 \Tr(\omega T_j(t)^2)/z_j^2\le(1+16u^2)^m(1+o(1)).
\]
So $N=\Omega(L^2\log(n/\delta))$. This proves
\eqref{eq:block-converse} for $B\ge cL^2$ with any fixed $c>0$.

For smaller batches write $\ell_j=\Tr(AU_j)$ and $v_j=\Tr(AV_j)$.
The linear terms are small in aggregate and each remainder is small
in mean square,
\begin{equation}\label{eq:linear-rest}
 \sum_{j\notin S}\ell_j^2=O(k^2u^2 n),\qquad
 \E_S v_j^2=O(k^2u^4) \qquad(kt^2\le1).
\end{equation}
For the first bound apply \eqref{eq:star-uncertainty} to each
marginal of $A$ conjugated by $R_S^{-1/2}$, of trace at most two.
Sum by Cauchy--Schwarz. For the second, expand
$T_j(w)=\sum_{a=0}^k w^a C_a$. Average \eqref{eq:sym-hs} over
$|w|=\sqrt{2/k}$. The cross terms vanish, giving
$\sum_a(2/k)^a\Tr(\omega C_a^\dagger C_a)=O(1)$. Thus
\[
 \E_S v_j^2\le\Tr(\omega V_j^2)
 =\Big\|\sum_{a\ge2} t^a C_a\sqrt\omega\Big\|_{\rm HS}^2
 \le O(1)\sum_{a\ge2}(kt^2/2)^a=O(k^2u^4).
\]
For $k=1$ we have $V_j=0$ and $z_j=1$ exactly.

\paragraph{Recovering the set.}
It remains to treat single copies for all $L$ and larger batches for
$B<cL^2$. Choose $c$ small enough that $k(2u)^2\le1/8$.
We also have $|t|\opnorm{J_j}\le1/2$. Since $\ln(1+x)\ge x-2x^2$ for $|x|\le1/2$, Jensen's inequality
in a common eigenbasis of the $J_j^{(a)}$ gives
\[
 \Tr(A T_j(t))\ge\exp(\ell_j-8kt^2).
\]
In particular if $p_j<1/2$ then $-\ln p_j\le O(1)+|\ell_j|$.
On this event the right side is $O((p_j-1)^2+\ell_j^2)$.
Applying \eqref{eq:lb-clipped} with both densities equal to $p_j$ bounds the conditional
divergence from the base to the extension by
$O(\E_S[(p_j-1)^2+\ell_j^2])$.
For $|S|\le n$, averaging over the $\Theta(n^3)$ eligible labels
and using~\eqref{eq:linear-rest} gives a cost per group of
\begin{equation}\label{eq:edge-cost}
 O\!\left(k^2u^2/n^2+\mathbf1_{\{k>1\}}k^2u^4\right).
\end{equation}
The normalization error is exponentially small. The second term
is the price of allowing more than one copy per group.

Take $d=\min(n,\lfloor1/(4u)\rfloor)$. Draw a uniform $(d-1)$-set
$S$ and a uniform $j\notin S$. The average $D(P_S\|P_{S\cup\{j\}})$
is at most $m/k$ times \eqref{eq:edge-cost} by the chain rule,
since the base history given $S$ is independent of $j$. To see why recovering the set costs an extra logarithm,
reverse how we draw this pair. Choose $T=S\cup\{j\}$ uniformly,
then delete a uniform element $j$ to obtain $S$. Under the
extension, the data depend on $T$ alone. Even given $T$ and
the transcript, $j$ is uniform in $T$. A decoder seeing only the transcript can name
at most one deletion of $T$. Thus answering $S$ has probability
at least $3/5$ at the base and at most $5\delta/(4d)$ on average
under the extension. Apply binary data processing, including
the random edge in both laws as in~\cite[Lem.~6.1]{TS26}.
Since $d\ge2$, this costs $\Omega(\log(d/\delta))$.
For $s=\min(n,L)$ we get
$\Omega(n^2 L^2\log(s/\delta))$ singly and
$\Omega(s^2 L^2\log(s/\delta)/B)$ in batches.

For selection compare $S=\{a\}$ with the alternatives adding
$2uG_j$. Naming $a$ has probability at least $3/5$ at the base
and at most $5\delta/4\le5/12$ at each alternative. The same argument
with~\eqref{eq:edge-cost} therefore gives $\Omega(n^2L^2\log(1/\delta))$
one copy at a time and $\Omega(s^2 L^2\log(1/\delta)/B)$ in batches.

\paragraph{Locating a single signal.}
Recovering a set paid for $\log(s/\delta)$, and choosing a gate
for $\log(1/\delta)$. Both bounds for batches are still missing
an additive $\log(n/L)$ inside the logarithmic factor when
$L\le n$ and $2\le B<cL^2$. Take $S=\varnothing$, $t=u$, with null law $P_0$.
For nonadaptive pairs one can cancel part of the likelihood by
comparing signs~\cite[\S2.2]{CGZ24}. An adaptive learner may focus
on a promising label. We stop the comparison just before the linear
term for that label becomes informative.

Given the history $\mathcal F_{b-1}$ before group $b$, put
$h_{j,b}=\E_0[\ell_{j,b}^2\mid\mathcal F_{b-1}]$.
By \eqref{eq:linear-rest}, $\sum_j h_{j,b}=O(k^2u^2 n)$.
For each $j$, stop both the null and alternative just before the
next group would bring the sum of $h_{j,b}$ above one. Let $p'_{j,b}$
equal the likelihood increment $p_{j,b}$ while active and one
from this stop onward. Its conditional second moment satisfies
\[
 a_{j,b}=\E_0[(p'_{j,b})^2\mid\mathcal F_{b-1}]
 \le 1+C\big(\mathbf1_{\rm active}h_{j,b}
                 +k^2u^4\big).
\]
Indeed its conditional mean is one. On active steps, bound the
variance of $(\ell_{j,b}+v_{j,b})/z_j$ by \eqref{eq:linear-rest}.
The product of $(p'_{j,b})^2/a_{j,b}$ is a mean-one martingale,
and on every path the active $h_{j,b}$ sum to at most one. Thus
the stopped likelihood $R_j=\prod_b p'_{j,b}$ satisfies
\begin{equation}\label{eq:nonlinear}
 \E_0 R_j^2\le\exp\big(C(1+mku^4)\big).
\end{equation}

Let $A_j$ be the event of triggering this stop or naming $j$.
Complete the record after an extra stop using the null law.
The decision to stop precedes the next outcome, so the completed
law has density $R_j$ and $A_j$ is unchanged. Thus
$3/5\le P_{\varnothing,j}(A_j)=\E_0[R_j\mathbf1_{A_j}]$
and $(3/5)^2\le P_0(A_j)\E_0 R_j^2$. Read all $A_j$ on one null
record. At most one label
is named and each extra stop costs more than one unit on this
record. Hence $\sum_j\mathbf1_{A_j}\le1+\sum_{j,b}h_{j,b}$.
Summing over $j$ and using \eqref{eq:nonlinear} with $x=mku^4$ gives
\[
 1\lesssim e^{Cx}\big(n^{-3}+x/(n^2u^2)\big).
\]
Either the first term forces $x=\Omega(\log n)$ or the second
forces $x=\Omega(\log(1+n^2u^2))$. Since $k\le2B$ and $m=O(N)$,
both give $N=\Omega(L^4\log(n/L)/B)$. The larger of the location and recovery costs is within a factor
of two of their sum. For $L\le n$ this adds $\log(n/L)$ to
$\log(L/\delta)$ for the full list and to $\log(1/\delta)$ for one gate.
Together with the unrestricted bound this proves~\eqref{eq:block-converse}.
\end{proof}

\Needspace{39\baselineskip}
\subsection{Short circuits for the hard inputs}\label[subappendix]{app:pool-circuits}
The pure states above use random signs in an eigenbasis that could
itself be hard to prepare. We can keep every lower bound of
\cref{prop:pool-batches} with polynomial-size preparation circuits
and \emph{uniform} probabilities on the half-filled sector. The
learner still gets only copies. We put the signal in correlations
between the signs of neighboring occupation strings.

The deletion bound needs only $\log(d/\delta)$, so we can use
smaller sets. Take $q$ the largest power of two at most $\sqrt{L/48}$, set
$u=1/(2q^2)$ and use $d=\min(n,q)$ in the deletion argument.
Then $24/L\le u<96/L$, $u\le1/8$, $du\le1/4$ and
$\log(d/\delta)=\Theta(\log(s/\delta))$. Decrease the absolute
constant $c$ in the small-batch argument accordingly.

At most $d$ labels are active. The nonzero entries of each active
$G_j$ form a signed matching on the $D$ occupation strings. Give each active label a distinct
color in $[q]$. Orient each edge $xy$ from the endpoint $x$ occupying
mode zero. At each vertex draw independently a uniform color, a fair
bit and a fair sign. Select edge $xy$ if both endpoints have its
color and the bit at $x$ is one. For the challenger of weight $2u$,
omit the bit test. The selected edges form a matching. Each edge is
selected with its required probability, $u$ or $2u$, independently
on vertex-disjoint edges. Replace the sign at $y$ by the sign at $x$
times the edge sign. Use the resulting signs as phases of the uniform
superposition. Thus the occupation probabilities carry no
information about the active labels. The product of the two
phases on an edge has precisely the required mean.

Let $\rho$ be the corresponding reference or alternative.
Measure distance in the union of the active matchings \emph{before}
selecting edges. For a row of $t$ strings at pairwise distance greater
than two, the moment $V_t$ of these pure states agrees with $W_t(\rho)$
in every column. Indeed, conditional on the selected edges, the
$t$ signs in the row are independent. Each must occur exactly once
in a contributing column, at its own vertex or its matched neighbor.
This correspondence is unique because the neighborhoods are
disjoint. Averaging gives the signed edge probability per substitution
and one per unchanged vertex. Including $D^{-t}$ gives the
permutation expansion of $W_t(\rho)$.

The remaining rows have mass at most $\binom t2(1+d^2)/D$ in $V_t$,
since the maximum degree is at most $d$. By Hermiticity the difference is confined to the principal block
on those rows. Positivity and~\eqref{eq:cycle-count} give
$\trnorm{V_t-W_t(\rho)}=O(t^2(1+d^2)/D)$.
For any contraction $A=A^\dagger$, setting $t=1,2$ gives ensemble
mean $\Tr(\rho A)$ and variance $O((1+d^2)/D)$ for $\langle A\rangle$,
since
$\Tr(\rho A\rho A)\le\opnorm\rho$.
Thus the bad-draw probability is $O(n^4L^2(1+d^2)/D)$.
For $t=m$ the transcript comparison of \cref{lem:sym-transfer}
costs $O(m^2(1+d^2)/D)$. Both errors are exponentially small in $n$, even for polynomial $L$ and $1/\delta$.

Fix $m_*=\lceil200n^2L^2\log(n/\delta)\rceil$. We need only
consider protocols with $N\le m_*/200$, so $m\le m_*$.
A moment entry through order $m_*$ uses the records in the closed
neighborhoods of at most $2m_*$ strings, hence at most $2m_*(d+1)$
records. Use this order of independence as in \cref{app:reflection},
taking $\log_2 q+2$ bits per value over $\mathbb F_{2^n}$.
The seed and the active labels have polynomial length.

To prepare the state, first make the uniform superposition. For
$a$ particles left in $b$ modes, use a real rotation with amplitudes
$\sqrt{1-a/b}$ and $\sqrt{a/b}$ and update the count reversibly.
Alternatively, take $\lceil\log_2D\rceil$ Hadamards, measure only
whether the index is below $D$ and repeat until it is (probability
above $1/2$). Convert the index reversibly to the corresponding
occupation string using binomial counts. In either case compute
the sign from the local neighborhood, including the fermionic
parities, apply the phase and uncompute all auxiliary registers. The first circuit uses efficiently specified rotations. The second
uses a finite gate set and takes polynomial time in expectation.

%% file: app_extensions.tex
\Needspace{40\baselineskip}
\section{Gradients with coherent access to the trial state}\label[appendix]{app:extensions}

Suppose we can call a black box $U$ preparing $\ket\psi=U\ket{0^n}$
and its inverse. Count each call as one query. The largest possible
derivative in a direction of norm at most one has a simple meaning.
Drop the scalar in $H$. For every Hermitian contraction $D$,
\eqref{eq:grad-swap} gives
\[
 \ket z=(H-\langle H\rangle_\psi I)\ket\psi,\qquad
 g(D)=-\operatorname{Im}\bra\psi D\ket z,\qquad
 |g(D)|\le\|\ket z\|=\DelH=\sqrt{\Var_\psi(H)} .
\]
If $\DelH=0$ all derivatives vanish. For $\DelH>0$, let $\ket v=\ket z/\DelH$. Then
$D=\mathrm i(\ket v\bra\psi-\ket\psi\bra v)$ attains the bound since
$\langle\psi|v\rangle=0$. We can amplify this residual without knowing the
mean or variance of $H$. For $m,\beta$ as in \cref{sec:applications}, put $A=\beta L>1$ and
$x=\max\{1,\beta\DelH/\varepsilon\}$. With probability at least
$1-\delta$ all derivatives have error at most $\varepsilon$ and
the following query bounds hold. Pauli directions take
$O(Ax^3\log m\log(m/\delta))$ calls using pairs of prepared states.
General directions take $O(Ax\log^4 m\log(m/\delta))$ calls
retaining $O(x^2\log^4 m)$ such states.

Applying~\cite{Huggins22} directly to the $m$ contractions
$\mathrm i[D,H]/(2\lamH)$ takes $\Ot(A\sqrt m)$ queries at constant
confidence, counting controlled evolutions under the known contractions
separately. We can replace this dependence on $\sqrt m$ by a dependence on
the standard deviation. The idea is to amplify the component
of $H\ket\psi$ orthogonal to $\ket\psi$ once for all directions.

Encode $H/\lamH$ by $B$ using $a$ work qubits.
Prepare amplitudes $\sqrt{|h_\ell|/\lamH}$, select the signed Pauli
and undo the preparation. For $\ket u=\ket\psi\ket{0^a}$,
$\ket w=B\ket u$ and $P=I\otimes\proj{0^a}$ put
\[
 \Pi=P-\proj u,\qquad \Pi\ket w=\ket z\ket{0^a}/\lamH,\qquad
 G=(2\proj w-I)(I-2\Pi).
\]
For odd $k\ge1$ interfere the two branches as in~\cite[App.~D.1]{Abbas23}.
Prepare $(\ket0\ket u+\ket1G^{(k-1)/2}\ket w)/\sqrt2$ and discard work.
Control the known signed selection in $B$. Since
$I-2\Pi=(I-2P)(I-2\proj u)$, controlled reflections use
controlled zero tests conjugated by unconditional preparations
and their inverses. A $Z$ on the control supplies the sign in $2\proj w-I$.
No call to $U$ needs a control.

Write $\sin(\pi t)=\DelH/\lamH$ for $0\le t\le1/2$.
Amplitude amplification~\cite[Eq.~(8)]{BHMT02} gives the amplitude along the
normalized residual as $\sin(\pi kt)$. The rest of the clean block
is a real multiple of $\ket u$, so contributes no imaginary part.
Thus for $\DelH>0$ the flag gives
\[
 \mu_D=\langle-Y\otimes D\rangle
 =-\operatorname{Im}\bra u(D\otimes I)G^{(k-1)/2}\ket w
 =\frac{g(D)}{\DelH}\sin(\pi kt).
\]

Larger $k$ amplifies the signal only until the sine turns over.
To choose one power for all directions, observe that the eigenphases
of $G$ seen by $\ket w$ are among $\pm t$ in turns.
Median repetition of phase estimation, taking distance to zero
modulo one~\cite[Thm.~11]{BHMT02}, gives
$|\hat t-t|\le1/(64A)$ with $O(A\log(1/\delta))$ queries.
Allow failure $\delta/4$ here and in tomography.
If $8A\hat t\le1$ report zero, since $\beta\DelH\le9\pi\varepsilon/64$.
Otherwise take the largest odd $k$ with $k\hat t\le1/2$.
Then $1/6<k\hat t\le1/2$ and $\hat t=\Theta(t)=\Theta(x/A)$,
so $k=\Theta(A/x)$ and $k<4A$.
Set $r=\sin(\pi\hat t)/\sin(\pi k\hat t)$. Concavity gives
$kr\le\pi/2$, and hence
\[
 |r\mu_D-g(D)/\lamH|
 \le\pi(1+kr)|\hat t-t|<1/(4A).
\]
Estimate each $\mu_D$ to $k/(8A)$, clip to $[-1,1]$, multiply by $\lamH r$ and
combine components. The added normalized error is at most
$\pi/(16A)$, leaving room for rounding. Each state costs $O(k)$
queries, giving the bounds by \cref{thm:main-pauli,thm:main-general}.
For finite precision round $A$ up to a power of two. Even a failed calibration uses
$k=O(A)$. A polynomial gate bound thus suffices to budget
the remaining $\delta/2$ for synthesis as in
\cref{subsec:common-gradient}.

%% file: refs.bib
@article{Aar07,
  author = {Scott Aaronson},
  title = {The learnability of quantum states},
  journal = {Proceedings of the Royal Society A},
  volume = {463},
  number = {2088},
  pages = {3089--3114},
  year = {2007},
  archivePrefix = {arXiv},
  eprint = {quant-ph/0608142},
  note = {\href{https://arxiv.org/abs/quant-ph/0608142}{arXiv:quant-ph/0608142}}
}

@article{Crawford21,
  author = {Ophelia Crawford and Barnaby van Straaten and Daochen Wang and Thomas Parks and Earl Campbell and Stephen Brierley},
  title = {Efficient quantum measurement of {Pauli} operators in the presence of finite sampling error},
  journal = {\href{https://doi.org/10.22331/q-2021-01-20-385}{Quantum}},
  volume = {5},
  pages = {385},
  year = {2021},
  doi = {10.22331/q-2021-01-20-385},
  archivePrefix = {arXiv},
  eprint = {1908.06942},
  note = {\href{https://arxiv.org/abs/1908.06942}{arXiv:1908.06942}}
}

@inproceedings{Aar18,
  author = {Scott Aaronson},
  title = {Shadow tomography of quantum states},
  booktitle = {Proc. STOC},
  pages = {325--338},
  year = {2018},
  archivePrefix = {arXiv},
  eprint = {1711.01053},
  note = {\href{https://arxiv.org/abs/1711.01053}{arXiv:1711.01053}}
}

@article{HKP20,
  author = {Hsin-Yuan Huang and Richard Kueng and John Preskill},
  title = {Predicting many properties of a quantum system from very few measurements},
  journal = {Nature Physics},
  volume = {16},
  number = {10},
  pages = {1050--1057},
  year = {2020},
  archivePrefix = {arXiv},
  eprint = {2002.08953},
  note = {\href{https://arxiv.org/abs/2002.08953}{arXiv:2002.08953}}
}

@inproceedings{CCHL22,
  author = {Sitan Chen and Jordan Cotler and Hsin-Yuan Huang and Jerry Li},
  title = {Exponential separations between learning with and without quantum memory},
  booktitle = {Proc. FOCS},
  pages = {574--585},
  year = {2022},
  archivePrefix = {arXiv},
  eprint = {2111.05881},
  note = {\href{https://arxiv.org/abs/2111.05881}{arXiv:2111.05881}}
}

@inproceedings{CGY24,
  author = {Sitan Chen and Weiyuan Gong and Qi Ye},
  title = {Optimal tradeoffs for estimating {Pauli} observables},
  booktitle = {Proc. FOCS},
  pages = {1086--1105},
  year = {2024},
  archivePrefix = {arXiv},
  eprint = {2404.19105},
  note = {\href{https://arxiv.org/abs/2404.19105}{arXiv:2404.19105}}
}

@article{KGKB24,
  author = {Robbie King and David Gosset and Robin Kothari and Ryan Babbush},
  title = {Triply efficient shadow tomography},
  journal = {PRX Quantum},
  volume = {6},
  pages = {010336},
  year = {2025},
  archivePrefix = {arXiv},
  eprint = {2404.19211},
  note = {\href{https://arxiv.org/abs/2404.19211}{arXiv:2404.19211}}
}

@inproceedings{AR19,
  author = {Scott Aaronson and Guy N. Rothblum},
  title = {Gentle measurement of quantum states and differential privacy},
  booktitle = {Proc. STOC},
  pages = {322--333},
  year = {2019},
  archivePrefix = {arXiv},
  eprint = {1904.08747},
  note = {\href{https://arxiv.org/abs/1904.08747}{arXiv:1904.08747}}
}

@inproceedings{Sin25,
  author = {Pulkit Sinha},
  title = {Dimension independent and computationally efficient shadow tomography},
  booktitle = {Proc. STOC},
  pages = {1242--1253},
  year = {2025},
  archivePrefix = {arXiv},
  eprint = {2411.01420},
  note = {\href{https://arxiv.org/abs/2411.01420}{arXiv:2411.01420}}
}

@article{WW08,
  author = {Stephanie Wehner and Andreas Winter},
  title = {Higher entropic uncertainty relations for anti-commuting observables},
  journal = {Journal of Mathematical Physics},
  volume = {49},
  pages = {062105},
  year = {2008},
  doi = {10.1063/1.2943685},
  archivePrefix = {arXiv},
  eprint = {0710.1185},
  note = {\href{https://arxiv.org/abs/0710.1185}{arXiv:0710.1185}}
}

@article{HKP21,
  author = {Hsin-Yuan Huang and Richard Kueng and John Preskill},
  title = {Information-theoretic bounds on quantum advantage in machine learning},
  journal = {Physical Review Letters},
  volume = {126},
  number = {19},
  pages = {190505},
  year = {2021},
  archivePrefix = {arXiv},
  eprint = {2101.02464},
  note = {\href{https://arxiv.org/abs/2101.02464}{arXiv:2101.02464}}
}

@misc{SLH26,
  author = {J{\k{e}}drzej Stempin and Santiago Llorens and Felix Huber},
  title = {Counterexamples to the fractional coloring conjecture for triply efficient shadow tomography},
  year = {2026},
  archivePrefix = {arXiv},
  eprint = {2608.20113},
  note = {\href{https://arxiv.org/abs/2608.20113}{arXiv:2608.20113}}
}

@misc{NTGK25,
  author = {Jan N{\"o}ller and Viet T. Tran and Mariami Gachechiladze and Richard Kueng},
  title = {An Infinite Hierarchy of Multi-Copy Quantum Learning Tasks},
  year = {2025},
  archivePrefix = {arXiv},
  eprint = {2510.08070v2},
  note = {\href{https://arxiv.org/abs/2510.08070v2}{arXiv:2510.08070v2} (2026)}
}

@misc{JHL26,
  author = {Fernando Granha Jeronimo and Qizhao Huang and Lenny Liu},
  title = {Dimension-Free Polylogarithmic Quantum Shadow Tomography},
  year = {2026},
  archivePrefix = {arXiv},
  eprint = {2608.06345v3},
  note = {\href{https://arxiv.org/abs/2608.06345v3}{arXiv:2608.06345v3}}
}

@misc{GPSTW26,
  author = {Sabee Grewal and Angelos Pelecanos and Jack Spilecki and Ewin Tang and John Wright},
  title = {Pretty Good Shadow Tomography},
  year = {2026},
  archivePrefix = {arXiv},
  eprint = {2610.06781v1},
  note = {\href{https://arxiv.org/abs/2610.06781v1}{arXiv:2610.06781v1}}
}

@misc{COPW26,
  author = {Sitan Chen and Ryan O'Donnell and Angelos Pelecanos and John Wright},
  title = {Online Shadow Tomography Matching the Classical Bounds},
  year = {2026},
  archivePrefix = {arXiv},
  eprint = {2607.29686v2},
  note = {\href{https://arxiv.org/abs/2607.29686v2}{arXiv:2607.29686v2}}
}

@inproceedings{GSLW19,
  author = {Andr{\'a}s Gily{\'e}n and Yuan Su and Guang Hao Low and Nathan Wiebe},
  title = {Quantum singular value transformation and beyond: exponential improvements for quantum matrix arithmetics},
  booktitle = {Proc. STOC},
  pages = {193--204},
  year = {2019},
  doi = {10.1145/3313276.3316366},
  archivePrefix = {arXiv},
  eprint = {1806.01838},
  note = {\href{https://arxiv.org/abs/1806.01838}{arXiv:1806.01838}}
}

@inproceedings{vAG19,
  author = {Joran van Apeldoorn and Andr{\'a}s Gily{\'e}n},
  title = {Improvements in quantum {SDP}-solving with applications},
  booktitle = {Proc. ICALP},
  pages = {99:1--99:15},
  year = {2019},
  archivePrefix = {arXiv},
  eprint = {1804.05058},
  note = {\href{https://arxiv.org/abs/1804.05058}{arXiv:1804.05058}}
}

@inproceedings{Abbas23,
  author = {Amira Abbas and Robbie King and Hsin-Yuan Huang and William J. Huggins and Ramis Movassagh and Dar Gilboa and Jarrod R. McClean},
  title = {On quantum backpropagation, information reuse, and cheating measurement collapse},
  booktitle = {NeurIPS},
  volume = {36},
  year = {2023},
  archivePrefix = {arXiv},
  eprint = {2305.13362},
  note = {\href{https://arxiv.org/abs/2305.13362}{arXiv:2305.13362}}
}

@inproceedings{Li25FHT,
  author = {Dantong Li and Dikshant Dulal and Mykhailo Ohorodnikov and Hanrui Wang and Yongshan Ding},
  title = {Efficient quantum gradient and higher-order derivative estimation via generalized {Hadamard} test},
  booktitle = {QCE},
  year = {2025},
  archivePrefix = {arXiv},
  eprint = {2408.05406},
  note = {\href{https://arxiv.org/abs/2408.05406}{arXiv:2408.05406}}
}

@article{Grimsley19,
  author = {Harper R. Grimsley and Sophia E. Economou and Edwin Barnes and Nicholas J. Mayhall},
  title = {An adaptive variational algorithm for exact molecular simulations on a quantum computer},
  journal = {Nature Communications},
  volume = {10},
  pages = {3007},
  year = {2019},
  archivePrefix = {arXiv},
  eprint = {1812.11173},
  note = {\href{https://arxiv.org/abs/1812.11173}{arXiv:1812.11173}}
}

@article{LLY21,
  author = {Jie Liu and Zhenyu Li and Jinlong Yang},
  title = {An efficient adaptive variational quantum solver of the {Schr{\"o}dinger} equation based on reduced density matrices},
  journal = {The Journal of Chemical Physics},
  volume = {154},
  pages = {244112},
  year = {2021},
  doi = {10.1063/5.0054822},
  archivePrefix = {arXiv},
  eprint = {2012.07047},
  note = {\href{https://arxiv.org/abs/2012.07047}{arXiv:2012.07047}}
}

@article{KHF14,
  author = {Ravi Kunjwal and Chris Heunen and Tobias Fritz},
  title = {Quantum realization of arbitrary joint measurability structures},
  journal = {Physical Review A},
  volume = {89},
  pages = {052126},
  year = {2014},
  archivePrefix = {arXiv},
  eprint = {1311.5948},
  note = {\href{https://arxiv.org/abs/1311.5948}{arXiv:1311.5948}}
}

@inproceedings{ABH11,
  author = {Jacob Abernethy and Peter L. Bartlett and Elad Hazan},
  title = {{Blackwell} approachability and no-regret learning are equivalent},
  booktitle = {\href{https://proceedings.mlr.press/v19/abernethy11b.html}{Proc. COLT}},
  series = {Proceedings of Machine Learning Research},
  volume = {19},
  pages = {27--46},
  year = {2011}
}

@article{Nyk25,
  author = {Anton Nyk{\"a}nen and Matteo A. C. Rossi and Elsi-Mari Borrelli and Sabrina Maniscalco and Guillermo Garc{\'i}a-P{\'e}rez and Adam Glos},
  title = {Mitigating the measurement overhead of {ADAPT-VQE} with optimized informationally complete generalized measurements},
  journal = {\href{https://doi.org/10.1103/t1hr-y7c8}{Physical Review Research}},
  volume = {7},
  pages = {043114},
  year = {2025},
  doi = {10.1103/t1hr-y7c8},
  archivePrefix = {arXiv},
  eprint = {2212.09719},
  note = {\href{https://arxiv.org/abs/2212.09719}{arXiv:2212.09719}}
}

@misc{EK26,
  author = {Jona Erle and B{\'a}lint Koczor},
  title = {A shadow enhanced greedy quantum eigensolver},
  year = {2026},
  archivePrefix = {arXiv},
  eprint = {2602.17615},
  note = {\href{https://arxiv.org/abs/2602.17615}{arXiv:2602.17615}}
}

@misc{Anastasiou23,
  author = {Panagiotis G. Anastasiou and Nicholas J. Mayhall and Edwin Barnes and Sophia E. Economou},
  title = {How to really measure operator gradients in {ADAPT-VQE}},
  year = {2023},
  archivePrefix = {arXiv},
  eprint = {2306.03227v3},
  note = {\href{https://arxiv.org/abs/2306.03227v3}{arXiv:2306.03227v3} (2026)}
}

@article{JJSW25,
  author = {Barnab{\'a}s Janzer and Zhihan Jin and Benny Sudakov and Kewen Wu},
  title = {Sunflowers and {Ramsey} problems for restricted intersections},
  journal = {Combinatorica},
  volume = {46},
  pages = {29},
  year = {2026},
  doi = {10.1007/s00493-026-00222-1},
  archivePrefix = {arXiv},
  eprint = {2504.15264v2},
  note = {\href{https://arxiv.org/abs/2504.15264v2}{arXiv:2504.15264v2}}
}

@inproceedings{PSW26,
  author = {Angelos Pelecanos and Jack Spilecki and John Wright},
  title = {The debiased {Keyl}'s algorithm: A new unbiased estimator for full state tomography},
  booktitle = {\href{https://people.eecs.berkeley.edu/~jswright/papers/debiased-keyl.pdf}{Proc. STOC}},
  pages = {1266--1277},
  year = {2026},
  doi = {10.1145/3798129.3800837},
  archivePrefix = {arXiv},
  eprint = {2510.07788},
  note = {\href{https://arxiv.org/abs/2510.07788}{arXiv:2510.07788}}
}

@misc{CLL24,
  author = {Sitan Chen and Jerry Li and Allen Liu},
  title = {Optimal High-Precision Shadow Estimation},
  year = {2024},
  archivePrefix = {arXiv},
  eprint = {2407.13874},
  note = {\href{https://arxiv.org/abs/2407.13874}{arXiv:2407.13874}}
}

@article{Romero19,
  author = {Jonathan Romero and Ryan Babbush and Jarrod R. McClean and Cornelius Hempel and Peter J. Love and Al{\'a}n Aspuru-Guzik},
  title = {Strategies for quantum computing molecular energies using the unitary coupled cluster ansatz},
  journal = {\href{https://doi.org/10.1088/2058-9565/aad3e4}{Quantum Science and Technology}},
  volume = {4},
  pages = {014008},
  year = {2019},
  doi = {10.1088/2058-9565/aad3e4},
  archivePrefix = {arXiv},
  eprint = {1701.02691},
  note = {\href{https://arxiv.org/abs/1701.02691}{arXiv:1701.02691}}
}

@article{BC21shift,
  author = {Leonardo Banchi and Gavin E. Crooks},
  title = {Measuring analytic gradients of general quantum evolution with the stochastic parameter shift rule},
  journal = {Quantum},
  volume = {5},
  pages = {386},
  year = {2021},
  archivePrefix = {arXiv},
  eprint = {2005.10299},
  note = {\href{https://arxiv.org/abs/2005.10299}{arXiv:2005.10299}}
}

@article{SDW17,
  author = {Ren{\'e} Schwonnek and Lars Dammeier and Reinhard F. Werner},
  title = {State-independent uncertainty relations and entanglement detection in noisy systems},
  journal = {Physical Review Letters},
  volume = {119},
  pages = {170404},
  year = {2017},
  doi = {10.1103/PhysRevLett.119.170404},
  archivePrefix = {arXiv},
  eprint = {1705.10679},
  note = {\href{https://arxiv.org/abs/1705.10679}{arXiv:1705.10679}}
}

@article{GMR19,
  author = {Paolo Giorda and Lorenzo Maccone and Alberto Riccardi},
  title = {State-independent uncertainty relations from eigenvalue minimization},
  journal = {Physical Review A},
  volume = {99},
  pages = {052121},
  year = {2019},
  doi = {10.1103/PhysRevA.99.052121},
  archivePrefix = {arXiv},
  eprint = {1810.09775},
  note = {\href{https://arxiv.org/abs/1810.09775}{arXiv:1810.09775}}
}

@misc{JWX26,
  author = {Fernando Granha Jeronimo and Pei Wu and Haochen Xu},
  title = {Optimal Quantum de {Finetti} Theorems via Argmax Rounding},
  year = {2026},
  archivePrefix = {arXiv},
  eprint = {2608.02590},
  note = {\href{https://arxiv.org/abs/2608.02590}{arXiv:2608.02590}}
}

@article{Toth07,
  author = {G{\'e}za T{\'o}th},
  title = {Detection of multipartite entanglement in the vicinity of symmetric {Dicke} states},
  journal = {Journal of the Optical Society of America B},
  volume = {24},
  pages = {275},
  year = {2007},
  doi = {10.1364/JOSAB.24.000275},
  archivePrefix = {arXiv},
  eprint = {quant-ph/0511237},
  note = {\href{https://arxiv.org/abs/quant-ph/0511237}{arXiv:quant-ph/0511237}}
}

@inproceedings{DFHPRR15,
  author = {Cynthia Dwork and Vitaly Feldman and Moritz Hardt and Toniann Pitassi and Omer Reingold and Aaron Roth},
  title = {Preserving statistical validity in adaptive data analysis},
  booktitle = {Proc. STOC},
  pages = {117--126},
  year = {2015},
  archivePrefix = {arXiv},
  eprint = {1411.2664},
  note = {\href{https://arxiv.org/abs/1411.2664}{arXiv:1411.2664}}
}

@inproceedings{BNSSSU16,
  author = {Raef Bassily and Kobbi Nissim and Adam Smith and Thomas Steinke and Uri Stemmer and Jonathan Ullman},
  title = {Algorithmic stability for adaptive data analysis},
  booktitle = {Proc. STOC},
  pages = {1046--1059},
  year = {2016},
  archivePrefix = {arXiv},
  eprint = {1511.02513},
  note = {\href{https://arxiv.org/abs/1511.02513}{arXiv:1511.02513}}
}

@inproceedings{RZ16,
  author = {Daniel Russo and James Zou},
  title = {Controlling bias in adaptive data analysis using information theory},
  booktitle = {\href{https://proceedings.mlr.press/v51/russo16.html}{Proc. AISTATS}},
  pages = {1232--1240},
  year = {2016}
}

@inproceedings{XR17,
  author = {Aolin Xu and Maxim Raginsky},
  title = {Information-theoretic analysis of generalization capability of learning algorithms},
  booktitle = {NeurIPS},
  pages = {2524--2533},
  year = {2017},
  archivePrefix = {arXiv},
  eprint = {1705.07809},
  note = {\href{https://arxiv.org/abs/1705.07809}{arXiv:1705.07809}}
}

@misc{ZYS26,
  author = {Jianchao Zhang and Koichi Yamagata and Jun Suzuki},
  title = {Bayesian Monotone Metrics for Multiparameter Quantum Estimation},
  year = {2026},
  archivePrefix = {arXiv},
  eprint = {2607.01685},
  note = {\href{https://arxiv.org/abs/2607.01685}{arXiv:2607.01685}}
}

@article{Tsang23,
  author = {Mankei Tsang},
  title = {Operational meanings of a generalized conditional expectation in quantum metrology},
  journal = {Quantum},
  volume = {7},
  pages = {1162},
  year = {2023},
  doi = {10.22331/q-2023-11-03-1162},
  archivePrefix = {arXiv},
  eprint = {2212.13162},
  note = {\href{https://arxiv.org/abs/2212.13162}{arXiv:2212.13162}}
}

@article{GSV05,
  author = {Dongning Guo and Shlomo Shamai and Sergio Verd{\'u}},
  title = {Mutual information and minimum mean-square error in {Gaussian} channels},
  journal = {IEEE Transactions on Information Theory},
  volume = {51},
  number = {4},
  pages = {1261--1282},
  year = {2005},
  doi = {10.1109/TIT.2005.844072},
  archivePrefix = {arXiv},
  eprint = {cs/0412108},
  note = {\href{https://arxiv.org/abs/cs/0412108}{arXiv:cs/0412108}}
}

@misc{Mon17,
  author = {Ashley Montanaro},
  title = {Learning Stabilizer States by {Bell} Sampling},
  year = {2017},
  archivePrefix = {arXiv},
  eprint = {1707.04012},
  note = {\href{https://arxiv.org/abs/1707.04012}{arXiv:1707.04012}}
}

@misc{CGZ26,
  author = {Senrui Chen and Weiyuan Gong and Sisi Zhou},
  title = {Instance-optimal high-precision shadow tomography with few-copy measurements: A metrological approach},
  year = {2026},
  archivePrefix = {arXiv},
  eprint = {2602.04952v3},
  note = {\href{https://arxiv.org/abs/2602.04952v3}{arXiv:2602.04952v3}}
}

@article{AHK12,
  author = {Sanjeev Arora and Elad Hazan and Satyen Kale},
  title = {The multiplicative weights update method: A meta-algorithm and applications},
  journal = {\href{https://theoryofcomputing.org/articles/v008a006/}{Theory of Computing}},
  volume = {8},
  pages = {121--164},
  year = {2012}
}

@inproceedings{CCFC02,
  author = {Moses Charikar and Kevin Chen and Martin Farach-Colton},
  title = {Finding frequent items in data streams},
  booktitle = {\href{https://link.springer.com/chapter/10.1007/3-540-45465-9_59}{Proc. ICALP}},
  pages = {693--703},
  year = {2002},
  doi = {10.1007/3-540-45465-9_59}
}

@article{vMW12,
  author = {Dieter van Melkebeek and Thomas Watson},
  title = {Time-space efficient simulations of quantum computations},
  journal = {\href{https://theoryofcomputing.org/articles/v008a001/}{Theory of Computing}},
  volume = {8},
  number = {1},
  pages = {1--51},
  year = {2012},
  doi = {10.4086/toc.2012.v008a001}
}

@inproceedings{BO21,
  author = {Costin B{\u{a}}descu and Ryan O'Donnell},
  title = {Improved quantum data analysis},
  booktitle = {Proc. STOC},
  pages = {1398--1411},
  year = {2021},
  archivePrefix = {arXiv},
  eprint = {2011.10908},
  note = {\href{https://arxiv.org/abs/2011.10908}{arXiv:2011.10908}}
}

@article{BCCKS15,
  author = {Dominic W. Berry and Andrew M. Childs and Richard Cleve and Robin Kothari and Rolando D. Somma},
  title = {Simulating {Hamiltonian} dynamics with a truncated {Taylor} series},
  journal = {Physical Review Letters},
  volume = {114},
  number = {9},
  pages = {090502},
  year = {2015},
  archivePrefix = {arXiv},
  eprint = {1412.4687},
  note = {\href{https://arxiv.org/abs/1412.4687}{arXiv:1412.4687}}
}

@article{OS25window,
  author = {Oliver O'Brien and Christoph S{\"u}nderhauf},
  title = {Quantum state preparation via piecewise {QSVT}},
  journal = {Quantum},
  volume = {9},
  pages = {1786},
  year = {2025},
  doi = {10.22331/q-2025-07-03-1786},
  archivePrefix = {arXiv},
  eprint = {2409.07332},
  note = {\href{https://arxiv.org/abs/2409.07332}{arXiv:2409.07332}}
}

@misc{TS26,
  author = {Ye Tao and Hong Shen},
  title = {Quantum Memory {Fano}: Many-Observable Lower Bounds for Quantum Property Estimation with Persistent Memory},
  year = {2026},
  archivePrefix = {arXiv},
  eprint = {2612.21355},
  note = {\href{https://arxiv.org/abs/2612.21355}{arXiv:2612.21355}}
}

@misc{WLWY26,
  author = {Luofei Wang and Boyu Liu and Zihe Wang and Zhangqi Yin},
  title = {Finite-Size Limits of Adaptive {Pauli} Prediction},
  year = {2026},
  archivePrefix = {arXiv},
  eprint = {2610.13652v2},
  note = {\href{https://arxiv.org/abs/2610.13652v2}{arXiv:2610.13652v2}}
}

@misc{CGZ24,
  author = {Sitan Chen and Weiyuan Gong and Zhihan Zhang},
  title = {Adaptivity Can Help Exponentially for Shadow Tomography},
  year = {2024},
  archivePrefix = {arXiv},
  eprint = {2412.19022},
  note = {\href{https://arxiv.org/abs/2412.19022}{arXiv:2412.19022}}
}

@misc{BS19,
  author = {Brakerski, Zvika and Shmueli, Omri},
  title = {(Pseudo) Random Quantum States with Binary Phase},
  year = {2019},
  archivePrefix = {arXiv},
  eprint = {1906.10611},
  note = {\href{https://arxiv.org/abs/1906.10611}{arXiv:1906.10611}}
}

@article{Vad12,
  author = {Salil P. Vadhan},
  title = {Pseudorandomness},
  journal = {\href{https://people.seas.harvard.edu/~salil/pseudorandomness/}{Foundations and Trends in Theoretical Computer Science}},
  volume = {7},
  pages = {1--336},
  year = {2012},
  doi = {10.1561/0400000010}
}

@article{Tro12,
  author = {Joel A. Tropp},
  title = {User-friendly tail bounds for sums of random matrices},
  journal = {Foundations of Computational Mathematics},
  volume = {12},
  number = {4},
  pages = {389--434},
  year = {2012},
  archivePrefix = {arXiv},
  eprint = {1004.4389},
  note = {\href{https://arxiv.org/abs/1004.4389}{arXiv:1004.4389}}
}

@inproceedings{HMS25,
  author = {Mohsen Heidari and Masih Mozakka and Wojciech Szpankowski},
  title = {Hadamard test is sufficient for efficient quantum gradient estimation with {Lie} algebraic symmetries},
  booktitle = {\href{https://proceedings.neurips.cc/paper_files/paper/2025/hash/b73a656e75c69c7f7592c7b3c6dc739e-Abstract-Conference.html}{NeurIPS}},
  volume = {38},
  year = {2025}
}

@misc{Senge26,
  author = {Senge, Sebastian},
  title = {{LAIF}: Autoresearch for the Rest of Us. {A} Framework for Open Computational Problems, with its Results of {October} and {November} 2026},
  year = {2026},
  archivePrefix = {arXiv},
  eprint = {2612.01141},
  note = {\href{https://arxiv.org/abs/2612.01141}{arXiv:2612.01141}}
}

@article{ZRM21,
  author = {Andrew Zhao and Nicholas C. Rubin and Akimasa Miyake},
  title = {Fermionic partial tomography via classical shadows},
  journal = {Physical Review Letters},
  volume = {127},
  pages = {110504},
  year = {2021},
  doi = {10.1103/PhysRevLett.127.110504},
  archivePrefix = {arXiv},
  eprint = {2010.16094v3},
  note = {\href{https://arxiv.org/abs/2010.16094v3}{arXiv:2010.16094v3}}
}

@article{WHLB23,
  author = {Kianna Wan and William J. Huggins and Joonho Lee and Ryan Babbush},
  title = {Matchgate shadows for fermionic quantum simulation},
  journal = {Communications in Mathematical Physics},
  volume = {404},
  pages = {629--700},
  year = {2023},
  archivePrefix = {arXiv},
  eprint = {2207.13723},
  note = {\href{https://arxiv.org/abs/2207.13723}{arXiv:2207.13723}}
}

@article{SM21,
  author = {Scott E. Smart and David A. Mazziotti},
  title = {Quantum solver of contracted eigenvalue equations for scalable molecular simulations on quantum computing devices},
  journal = {\href{https://www.osti.gov/servlets/purl/1772879}{Physical Review Letters}},
  volume = {126},
  pages = {070504},
  year = {2021},
  doi = {10.1103/PhysRevLett.126.070504},
  archivePrefix = {arXiv},
  eprint = {2004.11416},
  note = {\href{https://arxiv.org/abs/2004.11416}{arXiv:2004.11416}}
}

@article{WAM25,
  author = {Yuchen Wang and Irma Avdic and David A. Mazziotti},
  title = {Shadow ansatz for the many-fermion wave function in scalable molecular simulations on quantum computing devices},
  journal = {Physical Review A},
  volume = {112},
  pages = {022432},
  year = {2025},
  doi = {10.1103/1nml-xjqw},
  archivePrefix = {arXiv},
  eprint = {2408.11026},
  note = {\href{https://arxiv.org/abs/2408.11026}{arXiv:2408.11026}}
}

@article{KHPC26,
  author = {Taehee Ko and Mancheon Han and Hyowon Park and Sangkook Choi},
  title = {Fermionic-adapted shadow tomography for dynamical correlation functions},
  journal = {npj Quantum Information},
  year = {2026},
  doi = {10.1038/s41534-026-01386-w},
  archivePrefix = {arXiv},
  eprint = {2508.03192v2},
  note = {\href{https://arxiv.org/abs/2508.03192v2}{arXiv:2508.03192v2}}
}

@misc{Stadelmann25,
  author = {Jonas Stadelmann and Julian {\"U}belher and Mafalda Ram{\^o}a and Bharath Sambasivam and Edwin Barnes and Sophia E. Economou},
  title = {Strategies for overcoming gradient troughs in the {ADAPT-VQE} algorithm},
  year = {2025},
  archivePrefix = {arXiv},
  eprint = {2512.25004},
  note = {\href{https://arxiv.org/abs/2512.25004}{arXiv:2512.25004}}
}

@article{Linz25,
  author = {William Linz},
  title = {{L}-systems and the {Lov{\'a}sz} number},
  journal = {\href{https://link.springer.com/article/10.1007/s00493-025-00136-4}{Combinatorica}},
  volume = {45},
  pages = {12},
  year = {2025},
  doi = {10.1007/s00493-025-00136-4},
  archivePrefix = {arXiv},
  eprint = {2402.05818},
  note = {\href{https://arxiv.org/abs/2402.05818}{arXiv:2402.05818}}
}

@misc{Has24,
  author = {Hastings, M. B.},
  title = {Limitations and Separations in the Quantum Sum-of-squares, and the Quantum Knapsack Problem},
  year = {2024},
  archivePrefix = {arXiv},
  eprint = {2402.14752v2},
  note = {\href{https://arxiv.org/abs/2402.14752v2}{arXiv:2402.14752v2}}
}

@article{EMM06,
  author = {Eyal Even-Dar and Shie Mannor and Yishay Mansour},
  title = {Action elimination and stopping conditions for the multi-armed bandit and reinforcement learning problems},
  journal = {\href{https://www.jmlr.org/papers/v7/evendar06a.html}{Journal of Machine Learning Research}},
  volume = {7},
  pages = {1079--1105},
  year = {2006}
}

@article{HI26,
  author = {Rick Huang and Artur F. Izmaylov},
  title = {Quantum gambling: Best-arm strategies for generator selection in adaptive variational algorithms},
  journal = {Journal of Chemical Theory and Computation},
  volume = {22},
  pages = {4475--4480},
  year = {2026},
  doi = {10.1021/acs.jctc.6c00568},
  archivePrefix = {arXiv},
  eprint = {2509.14917},
  note = {\href{https://arxiv.org/abs/2509.14917}{arXiv:2509.14917}}
}

@misc{KW26,
  author = {Koizumi, Yuki and Wada, Kaito and Takama, Toshinori P. and Yoshioka, Nobuyuki},
  title = {Provably Efficient Learning of Fermionic Correlations under Particle-Number Symmetry},
  year = {2026},
  archivePrefix = {arXiv},
  eprint = {2606.30601v2},
  note = {\href{https://arxiv.org/abs/2606.30601v2}{arXiv:2606.30601v2}}
}

@article{Huggins22,
  author = {William J. Huggins and Kianna Wan and Jarrod McClean and Thomas E. O'Brien and Nathan Wiebe and Ryan Babbush},
  title = {Nearly optimal quantum algorithm for estimating multiple expectation values},
  journal = {Physical Review Letters},
  volume = {129},
  number = {24},
  pages = {240501},
  year = {2022},
  archivePrefix = {arXiv},
  eprint = {2111.09283},
  note = {\href{https://arxiv.org/abs/2111.09283}{arXiv:2111.09283}}
}

@article{BHMT02,
  author = {Gilles Brassard and Peter H{\o}yer and Michele Mosca and Alain Tapp},
  title = {Quantum amplitude amplification and estimation},
  journal = {Contemporary Mathematics},
  volume = {305},
  pages = {53--74},
  year = {2002},
  archivePrefix = {arXiv},
  eprint = {quant-ph/0005055},
  note = {\href{https://arxiv.org/abs/quant-ph/0005055}{arXiv:quant-ph/0005055}}
}
